\documentclass[11pt,letterpaper]{article}

\usepackage[utf8]{inputenc}
\usepackage{fullpage}
\usepackage{anyfontsize}
\usepackage{microtype}
\usepackage{mathtools,mathrsfs,amsthm}   %
\usepackage{amsfonts}
\usepackage[table,svgnames]{xcolor}
\usepackage[hyperindex,breaklinks,colorlinks=true,linkcolor=black,citecolor=MidnightBlue,urlcolor=MidnightBlue]{hyperref}
\usepackage{enumitem}
\usepackage{booktabs}
\usepackage{amssymb}

\usepackage{authblk}
\usepackage[multiple,bottom]{footmisc}
\usepackage{mathtools}   %
\usepackage{thmtools}   %
\usepackage{xspace}
\usepackage{floatpag}
\usepackage{tikz}
\usepackage{comment}
\usetikzlibrary{arrows.meta,decorations.pathmorphing,positioning,shapes.symbols,backgrounds,bending,decorations.pathreplacing,calc}

\usepackage{graphicx} %
\usepackage[ruled,linesnumbered,noend]{algorithm2e}
\DontPrintSemicolon
\SetKw{KwOr}{or}
\SetKw{KwAnd}{and}
\SetKw{KwBreak}{break}
\SetKw{KwWaitUntil}{wait until}
\SetKwFor{Repeat}{repeat}{}{end}
\SetKwFor{RepeatTimes}{repeat}{times}{end}
\SetKwSwitch{WaitEvents}{Event}{Other}{wait until one of the following events:}{}{event}{otherwise}{}{}
\SetKwSwitch{RelayTillEvent}{Event}{Other}{keep relaying until one of the following events:}{}{event}{otherwise}{}{}
\SetKw{KwOutput}{output}
\SetKw{KwTerminate}{terminate}
\SetKw{KwJoin}{join}
\SetKwFor{For}{for}{:}{end}%
\SetKwFor{Case}{case}{}{end}%
\SetKwFor{While}{while}{:}{end}%
\SetKwIF{If}{ElseIf}{Else}{if}{:}{else if}{else:}{endif}

\newenvironment{program}[1][htbp]{%
  \begin{algorithm}[#1]%
}{%
  \end{algorithm}%
}%

\newcommand{\tikzmark}[1]{\tikz[overlay,remember picture] \node (#1) {};}
\newcommand{\rangemark}[1]{\tikzmark{#1}}

\newcommand{\PartBracket}[4]{%
  \begin{tikzpicture}[overlay,remember picture]
    \coordinate (pbTop) at ($(#2 -| #1)+(0em,0.75em)$);
    \coordinate (pbBot) at ($(#3 -| #1)+(0em,-0.25em)$);
    \draw[thick,line cap=round,line join=round]
      ($(pbTop)+(-0.8em,0)$) -- (pbTop) -- (pbBot) -- ($(pbBot)+(-0.8em,0)$);
    \node[anchor=west,inner sep=0pt]
      at ($(pbTop)!0.5!(pbBot)+(0.45em,0)$) {{#4}};
  \end{tikzpicture}%
}
\newcommand{\MainRightMark}{%
  \makebox[0pt][l]{%
    \hspace{\dimexpr\linewidth-6.5em\relax}%
    \tikzmark{mainRight}%
  }%
}

\newcommand{\SyncCountName}{SynchronizedCount}
\newcommand{\CHKName}{CheckIfLeader}
\newcommand{\CLLName}{CheckIfLocalLeader}
\newcommand{\CGLName}{CheckIfGlobalLeader}
\newcommand{\SyncRelayName}{SynchronizedRelay}
\newcommand{\ORName}{ComputeORWitness\textsubscript{participant}}
\newcommand{\ORNameL}{ComputeORWitness\textsubscript{initiator}}
\newcommand{\SwapName}{Splice}
\SetKwFunction{SyncCount}{\SyncCountName}
\SetKwFunction{CHK}{\CHKName}
\SetKwFunction{CLL}{\CLLName}
\SetKwFunction{CGL}{\CGLName}
\SetKwFunction{SyncRelay}{\SyncRelayName}
\SetKwFunction{OrProtocol}{\ORName}
\SetKwFunction{OrProtocolL}{\ORNameL}
\SetKwFunction{SwapPorts}{\SwapName}

\usepackage[capitalize,nameinlink]{cleveref} %
\crefname{program}{program}{programs}
\Crefname{program}{Program}{Programs}
\makeatletter
\AddToHook{cmd/appendix/before}{\def\cref@section@alias{appendix}}
\makeatother

\newtheorem{theorem}{Theorem}%
\newtheorem{lemma}[theorem]{Lemma}
\newtheorem{observation}[theorem]{Observation}

\newtheorem{corollary}[theorem]{Corollary}

\newtheorem{example}{Example}

\newtheorem{definition}{Definition}

\newcommand{\ID}[1]{\ensuremath{\mathsf{ID}_{#1}}}
\newcommand{\Port}[1]{\ensuremath{{#1}}}
\newcommand{\maxID}{\ensuremath{\ID{\max}}\xspace}
\newcommand{\minID}{\ensuremath{\ID{\min}}\xspace}

\newcommand{\rndsend}{\tilde\sigma}
\newcommand{\rndrecv}{\tilde\rho}

\newcommand{\SRDir}[3]{{{{#1}({#2},~\ensuremath{#3})}}}
\newcommand{\SendPort}[2]{\SRDir{\FuncSty{Send}}{\Port{#1}}{#2}}
\newcommand{\RecvPort}[2]{\SRDir{\FuncSty{BlockingRecv}}{\Port{#1}}{#2}}

\newcommand{\cw}{\FuncSty{CW}}

\newcommand{\SendCW}[1]{\SRDir{\FuncSty{Send}}{CW}{#1}}
\newcommand{\SendCCW}[1]{\SRDir{\FuncSty{Send}}{CCW}{#1}}

\newcommand{\BRecvCW}[1]{\SRDir{\FuncSty{BlockingRecv}}{CW}{#1}}

\newcommand{\BRecvCCW}[1]{\SRDir{\FuncSty{BlockingRecv}}{CCW}{#1}}

\newcommand{\result}{\ensuremath{\mathsf{result}}}

\newcommand{\partner}[1]{{\ensuremath{\overline{#1}}}}
\newcommand{\pairing}{\ensuremath{\pi}}

\newcommand{\leader}{\textsf{Leader}\xspace}
\newcommand{\nonleader}{\textsf{Non-Leader}\xspace}
\newcommand{\initchunk}{\textsf{Init}\xspace}
\newcommand{\cll}{\textsf{Check}\xspace}
\newcommand{\counting}{\textsf{Counting}\xspace}
\newcommand{\relay}{\textsf{Relay}\xspace}

\newcommand{\outw}{\ensuremath{(1,\textup{witness})}\xspace}
\newcommand{\outnw}{\ensuremath{(1,\textup{non-witness})}\xspace}

\renewcommand{\AA}{{\ensuremath{\mathcal{A}}}}
\newcommand{\BB}{{\ensuremath{\mathcal{B}}}}
\newcommand{\CC}{{\ensuremath{\mathcal{C}}}}
\newcommand{\XX}{{\ensuremath{\mathcal{X}}}}

\hypersetup{pdftitle={Composable Content-Oblivious Leader Election on Eulerian Graphs},
  pdfauthor={Fabian Frei, Ran Gelles, Ahmed Ghazy, Alexandre Nolin}}

\begin{document}
\pagenumbering{roman}

\widowpenalty=7000
\clubpenalty=7000
\interfootnotelinepenalty=10000
\linepenalty=5000

\title{Composable Content-Oblivious Leader Election on Eulerian Graphs}

\author[1]{Fabian Frei\thanks{Part of this work was done at the CISPA Helmholtz Center for Information Security.}\textsuperscript{,}}
\affil[1]{\small MIT, USA}
\author[2]{Ran Gelles}
\affil[2]{\small Bar-Ilan University, Israel}
\author[3]{Ahmed Ghazy}
\affil[3]{\small CISPA Helmholtz Center for Information Security, Germany}
\author[4]{Alexandre Nolin}
\affil[4]{\small T{\'e}l{\'e}com SudParis, Inria, Institut Polytechnique de Paris, France}
\date{\vspace{0cm}}
\maketitle

\begin{abstract}
In content-oblivious computation, nodes communicate over an asynchronous
network by sending \emph{pulses}, i.e., messages without content.
Despite this extremely restrictive communication model,
Censor-Hillel, Cohen, Gelles, and Sela (Dist.\@ Comp., 2023) showed that any computation can
be simulated on 2-edge-connected graphs, assuming a designated leader.

Subsequent work challenged the necessity of the
assumption of a
designated leader by
designing content-oblivious algorithms for leader election.
Despite substantial progress on trees, rings, and under the
non-uniformity assumption, the question of content-oblivious leader
election in general 2-edge-connected networks without further assumptions
remains open.

In this paper, we make a substantial step toward solving this general
question by designing a
uniform deterministic
content-oblivious leader-election algorithm for \emph{Eulerian graphs}.
Our algorithm communicates $4|E|(\maxID+1)$ pulses on any
Eulerian graph with $|E|$ edges, where $\maxID$ is the
largest identifier in the network.
We also show that any leader-election algorithm must communicate
$\Omega(|E| \log M)$ pulses in the worst case for identifiers drawn from $[M]=\{1,\ldots,M\}$.

\medskip

A key technique we develop
is a simple sufficient condition for verifying the \emph{composability} of content-oblivious algorithms.
Unlike the case of standard algorithms, composition in content-oblivious settings is challenging because
pulses from one algorithm may be confused with those of another.
We give a \emph{local} criterion,
based on a node's per-port pulse counts, that guarantees composability for any terminating algorithm.
This allows us to break complex algorithms into simpler building blocks and analyze each independently, greatly simplifying the analysis and facilitating the design of new algorithms by composing these blocks.

\end{abstract}

\clearpage
\tableofcontents
\clearpage
\pagenumbering{arabic}

\section{Introduction}
\label{sec:intro}

Distributed computing studies how a collection of processors connected by a communication network can coordinate together in order to solve various tasks.
A long line of research has investigated which
tasks can be solved under increasingly weak assumptions on the network, on the nodes, and on the communication channels themselves.
A particularly extreme model in this spectrum was introduced by Censor-Hillel, Cohen, Gelles, and Sela~\cite{ccgs23}: that of  \emph{content-oblivious} asynchronous networks.
In this model, every message sent on a channel may be arbitrarily corrupted, so that its content carries no reliable information; what remains is solely the presence or absence of the message itself. Communication is therefore reduced to the exchange of \emph{pulses} (content-less messages), and an algorithm's behavior at a node must depend only on the sequence of ports at which pulses are delivered.

A surprising result~\cite{ccgs23} shows that, despite this severe
restriction on communication, any asynchronous algorithm designed for
reliable networks can be simulated using only pulses on any
2-edge-connected network.
However, this result relies on the assumption that a distinguished node,
called a \emph{leader}, is designated to initiate the simulation.
The 2-edge-connectivity assumption is necessary: in any
network containing a bridge, the
computation of any non-constant function of the input of the nodes is provably impossible in the content-oblivious
setting~\cite{ccgs23}.
However, it is currently unclear whether the assumption of a predetermined leader is also necessary in order to enable general computation on any 2-edge-connected network, or whether this assumption can actually be removed.

In a recent work,
Frei, Gelles, Ghazy, and Nolin~\cite{FGGN24,FGGN26} studied the necessity of a predetermined leader for a certain class of 2-edge-connected networks and showed that this assumption can be removed for the class of rings.
In particular, they designed a content-oblivious leader-election algorithm
on oriented rings; this algorithm runs as a first step, elects a leader, which then initiates the next step of the computation, e.g., by executing the simulator of~\cite{ccgs23}.
Their leader-election algorithm sends $O(n\cdot\maxID)$ pulses, where $n$ is the number of nodes and $\maxID$ is the largest identifier in the network.
They also proved a lower bound of
$\Omega(n\log M)$ pulses for content-oblivious leader election with identifiers drawn from $[M]=\{1,\ldots,M\}$, demonstrating that the dependence on $M$ is inherent~\cite{FGGN26}.
Later on, Chalopin, Chang, Chen, Di~Luna, and Zhou~\cite{CCCDZ25} extended this line of work in two directions: they gave a content-oblivious leader-election algorithm on \emph{unoriented} rings matching the $O(n\cdot\maxID)$ bound, and a  \emph{non-uniform} content-oblivious algorithm for arbitrary 2-edge-connected
networks that requires a known upper bound $N\ge n$ on the number of nodes, achieving pulse complexity $O(|E|\cdot N\cdot \minID)$,
where $E$ is the edge set of the network and $\minID$ is the smallest identifier in the network.
However, the original question about \emph{uniform} content-oblivious leader election on general 2-edge-connected networks remains open.

\subsection{Results and Techniques}
\label{sec:intro:results}
In this paper, we make a substantial step forward by enabling uniform content-oblivious leader election on
\emph{Eulerian} networks,
a natural subclass of 2-edge-connected graphs. %
We design a deterministic content-oblivious algorithm that elects a unique
leader on any Eulerian graph with unique identifiers without assuming any prior
knowledge of $n$ or other properties of the network (besides it being Eulerian).
Our main result is the following.
\begin{theorem}[Main]
\label{thm:upper}
There is a deterministic uniform content-oblivious leader-election algorithm that, on every
Eulerian network $G=(V,E)$ with unique identifiers, elects a unique
leader and sends $4|E|(\maxID+1)$ pulses,  where $\maxID$ is the largest
identifier in~$G$.
The algorithm quiescently terminates and the elected leader is the last node to terminate.
\end{theorem}
As mentioned in the theorem, the algorithm quiescently terminates,\footnote{That is, all nodes complete the algorithm, and every pulse is consumed before its destination node has terminated.} and the elected
leader is the last node to complete it;
these properties allow composing the leader-election algorithm
with the known simulation~\cite{ccgs23} to obtain content-oblivious computation of arbitrary tasks on arbitrary Eulerian networks without any pre-elected node.

Our algorithm is based on the structural properties of \emph{Eulerian}
graphs, in which every node has even degree.
At each node, a \emph{port pairing} partitions the ports into pairs.
Following each edge into a node and leaving through the paired port
decomposes the graph into edge-disjoint \emph{circuits}, closed walks that
never repeat an edge.
In a preliminary brief announcement~\cite{FGGN26BA}, this property
was leveraged to obtain a leader-election algorithm.
First, a leader is elected independently on each circuit in the
decomposition, and then the general compiler~\cite{ccgs23} is used to
establish communication within each circuit.
We can then construct a dual graph in which each circuit corresponds
to a dual node, and two dual nodes are connected by an edge if their
corresponding circuits share a node.
The elected leaders can then perform computations on the dual graph
to elect one of them as the global leader, e.g., by using a simple variant
of the well-known GHS algorithm~\cite{GHS83}.
This approach (which we outlined in our brief announcement) yields a
leader-election algorithm for Eulerian graphs with pulse complexity of
$4|E|\left(\maxID + O(\log\maxID\log n)\right)$.
In this paper, we further strengthen the above result by replacing
the GHS method with a carefully designed circuit-merging technique
tailored to our setting.
This ultimately reduces the pulse complexity to exactly
$4|E|(\maxID+1)$ pulses.

The algorithm begins with each node pairing its ports according to some fixed perfect matching. This pairing induces a decomposition of the graph into edge-disjoint circuits~\cite{Kotzig68} (a circuit may visit the same node multiple times).
Using a variant of the counting method of~\cite{CCCDZ25}, each node~$v$
\emph{counts} in a synchronized manner from~$1$
up to twice its own
identifier~$\ID{v}$.
Counting proceeds in iterations of two pulses per port. As in~\cite{CCCDZ25}, each pulse is sent only after the previous pulse
on that port has been consumed.
However, while in~\cite{CCCDZ25} the counter advances after one pulse
has been received on every port, here, for technical reasons that we omit in this introduction, the counter advances by \emph{two} only after two pulses have been sent and consumed on every port.

Once $v$'s count reaches~$2\ID{v}$, our algorithm proceeds to the next step: checking whether $v$ holds the largest identifier in each circuit of the decomposition that passes through it.
To this end, $v$ probes its ports one at a time, by sending out two pulses from it. If $v$ does not hold the largest identifier in the corresponding circuit, then some other node along the circuit is still counting and thus reflects one pulse back to~$v$'s probing port; this way $v$ learns that it cannot be the leader of this circuit and becomes a \emph{relay node}, that is, a node that effectively acts as a link, forwarding pulses between its paired ports in a manner described shortly.
If, on the other hand, $v$ is indeed the node with the largest identifier on that circuit, then all other nodes on the circuit have already become relay nodes, and the two pulses traverse the entire circuit and return to~$v$.%

If $v$ has not become a relay node during this step, it knows that it holds the largest identifier in every circuit incident to it. The node~$v$ can then perform a local operation by altering its port pairing such that all its incident circuits merge into a single circuit.
However, while $v$ has the largest identifier within its incident circuits, $v$ does not necessarily hold the largest identifier in the entire network: there may exist another circuit, not incident to~$v$, that contains a node that is still counting and hence has a larger identifier.
To distinguish these two cases, $v$ initiates an OR algorithm along the (merged) circuit incident to it.

The OR algorithm (described in detail in Appendix~\ref{app:OR-RING}, first for the simpler case of a ring and then for circuits; cf.~\cite{CCDZ26,FGGN26BA})
operates on an oriented circuit that has one designated node (an initiator).
The algorithm computes the bitwise~OR of the input bits of all the nodes on the circuit.
When $v$ initiates the OR algorithm, all other nodes on its circuit are relay nodes; their input bit is~$1$ if they lie on a circuit with a node that is still counting, and~$0$ otherwise.\footnote{Our analysis proves that circuits that contain only relay nodes cannot exist. Hence, if a counting node exists, some relay node on the circuit incident to~$v$ must be aware of this fact.}
The output of the OR algorithm therefore tells~$v$ whether
a node that is still counting exists.
If not, then $v$ is the global leader, and it completes after sending a termination pulse that traverses the circuit and makes every relay node along it complete.
Otherwise, $v$ becomes a relay node. A side effect of the OR algorithm is that the relay node sitting between $v$'s circuit and the circuit with a counting node detects this case, and locally merges the two circuits by altering its port pairing.

It remains to explain how a relay node operates.
The relay has two main roles: synchronizing the progress of its incident circuits and merging them into larger circuits.
For merging, the relay classifies its port pairs according to whether their respective circuits are still counting or have advanced to the probing phase.
Based on this classification and the OR output, the relay may change its port pairing to merge a circuit on which it ran the OR algorithm with one that is still counting.
For this mechanism to work, the circuits must progress at a coordinated pace, so that no two different circuits  perform the OR algorithm at the same time.
To this end, the relay synchronizes pulse forwarding across its incident circuits, delaying certain circuits until the others have sufficiently advanced.
In particular, it ensures that every port pair of each of its incident circuits completes four pulse interactions before allowing the forwarding of any subsequent pulse.
Together, these mechanisms progressively merge circuits in increasing order of their largest identifiers.
Eventually, a single Eulerian circuit remains, on which the node with the largest identifier in the network successfully completes the final probing, declares itself the leader, and triggers the termination of all remaining nodes.

We refer the reader to Section~\ref{sec:overview} for a detailed overview of the algorithm.

\paragraph{A lower bound.}
Our algorithm on Eulerian graphs communicates $O(|E|\cdot\maxID)$ pulses.
This should be contrasted with the state-of-the-art leader election algorithm on rings, which communicates $O(n\cdot\maxID)$ pulses.
This gap raises a natural question: should the pulse complexity scale with the number of nodes~$n$ or with the number of edges~$|E|$? In particular, can leader election on general graphs be achieved with, say, $O(n\cdot\maxID)$ pulses?

We answer this question in the negative by establishing a lower bound
of $\Omega(|E|\log M)$ pulses for any uniform content-oblivious leader election algorithm with identifiers drawn from $[M]=\{1,\ldots,M\}$, implying the lower bound~$\Omega(|E|\log \maxID)$.
\begin{theorem}[Lower bound]
\label{thm:lower}
Any content-oblivious leader-election
algorithm exchanges $\Omega(|E|\log M)$ pulses in the worst case on any 2-edge-connected network
$G=(V,E)$ with unique identifiers drawn from~$[M]$.
\end{theorem}

\Cref{thm:lower} reveals that the previous lower bound of $\Omega(n\log M)$~\cite{FGGN24,FGGN26} is an artifact of the ring topology, in which $|E|=n$.
Closing the gap between our lower bound of $\Omega(|E|\log \maxID)$ and the algorithmic upper bound of $O(|E|\cdot\maxID)$ remains an interesting open question.

The lower-bound argument rests on the following observation.
Consider any two graphs $G_1=(V_1,E_1)$ and $G_2=(V_2,E_2)$ with
disjoint identifier sets, i.e., $\ID{}(V_1)\cap\ID{}(V_2)=\emptyset$.
Then, in any two executions of a leader-election algorithm on these
graphs, the \emph{pulse patterns} observed on any edges $e_1\in E_1$
and $e_2\in E_2$ must differ.
Here, the pulse pattern of an edge~$e$ is a binary string recording
the direction of each pulse delivered over~$e$ throughout the execution.
Indeed, suppose two such edges $e_1=(u_1,v_1)\in E_1$ and $e_2=(u_2,v_2)\in E_2$ exhibited the same pattern.
Then we can construct a new graph~$G^\cup$ with nodes $V_1\cup V_2$ and edges $E_1\cup E_2$, except that $e_1$ and $e_2$ are removed and replaced by~$(u_1,v_2)$ and~$(u_2,v_1)$.
Since the patterns of $e_1$ and $e_2$ coincide,
there exists some execution on~$G^\cup$ that delivers the same sequence of pulses, in the same order, to all the nodes in~$G^\cup$ (compared to the respective executions on $G_1$ and $G_2$, respectively).
Hence, the view of each node in~$G^\cup$ is identical to its view in $G_1$ or in $G_2$, respectively.
But then the algorithm elects \emph{two} leaders in~$G^\cup$, one in~$V_1$ and one in~$V_2$, which is a contradiction.
The lower bound follows from a coloring argument on the Kneser graph $\text{KG}(M,n)$~\cite{Kneser56}, in which each $n$-subset $S\subseteq[M]$ is a node and two nodes $S,S'$ are neighbors  if and only if $S\cap S'=\emptyset$.
Each $S\subseteq[M]$
gives rise to a graph~$G_S$ that we label with the pattern of one of its edges (say, the one with  fewest pulses communicated in some fixed execution).
The patterns of edges in graphs with disjoint identifier sets must differ, so these labels form a proper coloring of the nodes of $\text{KG}(M,n)$.
Combining this with Lov\'asz's celebrated theorem on the chromatic number of Kneser graphs~\cite{LOVASZ78} forces a lower bound on the number of distinct labels, and hence on the length of the patterns themselves.
This immediately yields the desired lower bound on the pulse complexity, since we have lower-bounded the number of pulses on the least-communicating edge of some~$G_S$.
We refer the reader to Section~\ref{sec:lowerbound} for the full proof.

\paragraph{Composability.}
A main hurdle in designing content-oblivious algorithms is their
\emph{composability}.
In standard message-passing algorithms, composing two algorithms
back-to-back is rather straightforward: it is easy to design them so that
messages from one algorithm are never confused with messages belonging to
the other, e.g., by adding to each message a metadata tag indicating the
algorithm to which it belongs.
This is not the case for content-oblivious algorithms.
All pulses look the same, and if the algorithms are not carefully
designed and nodes switch to the second algorithm prematurely, pulses of
the first algorithm may be interpreted by some nodes as pulses of the
second, or vice versa.

Frei, Gelles, Ghazy, and Nolin~\cite{FGGN24,FGGN26} defined composability of
content-oblivious algorithms as the property that avoids the issue
described above.
However, they did not explain or define sufficient conditions for
satisfying their composability requirement.

A major technical contribution of this paper is identifying simple,
locally verifiable conditions that guarantee the composability of
content-oblivious algorithms.
The formal statement appears in
\Cref{thm:local-conditions} in Section~\ref{sec:composability}.
Somewhat informally, the conditions are as follows.
We first establish a sufficient condition for quiescent termination:
when a node terminates, the total number of pulses it has sent equals
the number it has consumed.
We then show that a quiescently terminating algorithm~$\AA$
can be composed with \emph{any} subsequent algorithm~$\BB$,
provided that two additional local conditions hold.
First, $\AA$ never acts upon a queued pulse without eventually
consuming it.
Second, there exists an integer $d\in\mathbb{N}$ such that
each node~$v$ turns off each port~$i$ once it has sent and
consumed exactly~$d$ pulses through that port.
Once a port is turned off, $\AA$ never examines its incoming
queue, and the node terminates once all its ports are turned off.
In other words, if each node sends and consumes exactly $d$ pulses per port, once all ports are done, it is safe for the node to move on to the next algorithm (or terminate).
Neither of the two conditions may be dropped.
In Appendix~\ref{app:counterexamples}, we give two simple examples of non-composable algorithms, each violating one of the conditions.

\smallskip
This definition has a significant effect on our analysis technique.
We show that the execution of our leader-election algorithm can be divided into ``rounds'' in
which every node sends and consumes exactly four pulses in total on each of its ports.
Our composability theorem proves that
these rounds can be composed one after another. We can then analyze the algorithm round by round.
This greatly simplifies the analysis, since we no longer need to exhaustively consider all possible states that nodes could reach due to the asynchronous scheduling of pulses.
We believe that our easy-to-verify composability criteria will be useful in the design and analysis of a multitude of composable content-oblivious building-blocks  that could  be used to design and analyze a large class of content-oblivious algorithms for various tasks.

We also mention that a recent result by Chalopin, Chang, Di~Luna, and Zhou~\cite{CCDZ26} defines composability conditions in \emph{rings}. In their definition, for an algorithm to be composable,
it must be quiescently terminating, and further,
there must be a terminating node, and a wave of  termination-pulses that goes along the ring and ends at the terminating node.
Our definition, on the other hand, is local and can be verified by the behavior of each node.
As such it is completely independent of the one in~\cite{CCDZ26}.

\subsection{Related Work}
\label{sec:related}

The content-oblivious  model, as mentioned above,
was introduced by
Censor-Hillel, Cohen, Gelles, and Sela~\cite{CCGS22,ccgs23}, giving positive and negative results regarding general computation in 2-edge-connected networks.
Prior work by Censor-Hillel, Gelles, and Haeupler~\cite{CGH19} gave a content-oblivious breadth-first search (BFS) algorithm;
similar to \cite{ccgs23}, it assumes that the BFS starts at a predesignated leader node. A content-oblivious depth-first search construction appeared as a primitive of the general compiler in~\cite{ccgs23}.
Frei, Gelles, Ghazy, and Nolin~\cite{FGGN24,FGGN26} considered (terminating) leader-election algorithms  for oriented rings  (and stabilizing algorithms for unoriented rings), which was then extended by
Chalopin, Chang, Chen, Di~Luna, and Zhou~\cite{CCCDZ25} in two directions: they showed a uniform quiescently terminating algorithm for unoriented rings and a \emph{non-uniform}
algorithm for arbitrary 2-edge-connected networks.
Another work by the same authors~\cite{CCCDZ26} addresses
the non-uniform setting on oriented asynchronous rings, with optimized pulse complexity.
Chang, Chen, and Zhou~\cite{CCZ26} consider non-2-edge-connected networks in which nodes have exact knowledge of the topology; they show the impossibility of terminating leader election on graphs that are symmetric about an edge, and they design a quiescently terminating algorithm for asymmetric trees.
A recent  work of Chalopin, Chang, Di~Luna, and Zhou~\cite{CCDZ26} develops more
efficient counting and simulation primitives in content-oblivious rings, effectively optimizing the pulse complexity of the general compiler of~\cite{ccgs23}.

Distributed leader election has been studied extensively since the late 1970s.
For asynchronous rings, the early algorithms of Le~Lann~\cite{LeLann77} and
Chang and Roberts~\cite{ChangR79} use $O(n^2)$ messages, while
Hirschberg and Sinclair~\cite{HS80}, Dolev, Klawe, and Rodeh~\cite{DKR82}, and
Peterson~\cite{Peterson82} reduce this to $O(n\log n)$ messages.
This complexity is asymptotically tight in asynchronous
rings~\cite{Burnes80,FredericksonL87}, while $O(n)$ messages suffice in synchronous rings
under various models~\cite{FredericksonL87}.
For anonymous rings, Angluin~\cite{Angluin80} showed that
leader election is impossible in the deterministic setting due to symmetry.

Although content-oblivious computation studies a particularly extreme form of
communication restriction, the broader theme of computing under severely limited
communication primitives is well established.
The synchronous \emph{beeping} model,
introduced by Cornejo and Kuhn~\cite{CK_disc10}, is one example of a closely related setting.
Here, a node can only distinguish whether at least one neighbor signaled in the current
round or not. Leader election in beeping networks has been studied by F\"orster, Seidel, and
Wattenhofer~\cite{FSW_disc14} and by Dufoulon, Burman, and
Beauquier~\cite{DBB_disc18}, among others.
Noisy variants of the beeping model have also been investigated, e.g., by
Ashkenazi, Gelles and  Leshem~\cite{AGL_iandc22} and by Davies-Peck~\cite{Davies25}.

\section{Preliminaries and Notation}
\label{sec:prelim}

\paragraph{Notation.}
For an integer $k\ge1$, we let $[k]$ denote the set $\{1,\ldots,k\}$. All logarithms are taken to base~2 unless otherwise mentioned.

\paragraph{Network.}
The network is a finite connected undirected Eulerian graph $G=(V,E)$ with $n=|V|$ nodes.
Throughout, we assume $|E|\geq1$. %
Every node~$u$ starts with a nonnegative integer identifier~$\ID{u}$, and all identifiers are distinct.
We write $\maxID$ for the largest identifier.
Every node~$u$ has even degree, and its ports are numbered $1,2,\ldots,\deg(u)$. A \emph{port pairing} $\pairing$ is a perfect matching on $[\deg(u)]$. If ports $i$ and $j$ are matched, then each is the other's \emph{partner}, which we denote by a bar,  $\partner{i}=j$ and $\partner{j}=i$, and we say that $(i,\partner{i})$
is a \emph{port pair} of~$u$.
We store each port pair as an ordered pair; membership $(i,j)\in\pairing$ refers to this stored order.
The initial pairing $\pairing$ adheres to an  odd/even rule: $\partner{i} = i+1$ if $i$ is odd and $\partner{i} = i-1$ if $i$ is even. The pairing $\pairing$ may change throughout the algorithm.

\paragraph{Circuit Decomposition.}
A \emph{trail of length~$k\geq1$} is an alternating sequence
$(u_0,e_1,u_1,\ldots,e_k,u_k)$ in which $e_h$ joins $u_{h-1}$ to $u_h$
for each $h\in[k]$, and the edges $e_1,\ldots,e_k$ are distinct. If it
leaves $u_0$ through port~$p$ and enters $u_k$ through port~$q$, we also
call it a trail from~$p$ to~$q$.
A \emph{circuit} is a closed trail, so $u_0=u_k$.
A trail may visit a node
several times; if no node repeats except that $u_0=u_k$, the circuit is called a \emph{cycle}.

In Eulerian graphs, a choice of a port pairing at every node induces a unique circuit decomposition of the graph~\cite[Lemma~4]{Kotzig68}, which immediately yields the following corollary.
\begin{corollary}%
\label{cor:decomposition}
If every node fixes a port pairing, these pairings determine a unique circuit decomposition of the network.
\end{corollary}
Note that  fixing a pairing per node is local and requires no communication.
To see the decomposition, start at a port whose edge lies on no circuit
constructed so far, and cross that edge. At the port at the other end of that edge, continue through its partner and cross the next
edge. In the multigraph on all ports in which the two ports of each edge
and the two ports of each port pair are adjacent, every port has degree
two, so its components are cycles that alternate between edges and port
pairs; hence this traversal returns to its starting port without
repeating an edge. Remove the edges of the resulting circuit and repeat
on the remaining edges.

From now on, every circuit we consider is a circuit of the decomposition
determined by a port pairing at every node. Such a circuit enters a node
through one port of a port pair and leaves it through the other; we say
that this pair and its two ports are on the circuit. Viewing each port pair on a
circuit as a separate degree-two \emph{virtual node} turns the circuit into
a ring.
Each of the two traversal directions of a circuit is an \emph{orientation}
of it; a circuit with a fixed orientation is \emph{oriented}. For an oriented
circuit, we call its orientation
\emph{clockwise} (CW) and the other one \emph{counterclockwise} (CCW). A
port on the circuit is \emph{outgoing CW} if the CW traversal leaves the
port's node through it, and \emph{incoming CW} otherwise; the same holds for the CCW direction, so
an incoming CW port is thus an outgoing CCW port, etc.
A circuit may visit a node several times, but every port pair on it has exactly one outgoing CW port and one incoming CW port.

A \emph{splice} of two port pairs $(i,\partner{i}),(j,\partner{j})\in\pairing$ of
some node changes this node's pairing~$\pairing$ by replacing these two pairs with  $(i,\partner{j})$ and $(j,\partner{i})$. The
following lemma describes the effect of a splice on the circuit
decomposition.

\begin{lemma}\label{lem:merge_invariant}
    Let $(i,\partner{i}),(j,\partner{j})\in\pairing$ be two port pairs of some node that lie on distinct circuits $C_1$ and~$C_2$.
    Then splicing these
    two pairs merges $C_1$ and $C_2$ into a single
    circuit with edge set $E(C_1)\cup E(C_2)$ and leaves all other circuits
    unchanged. If $C_1$ and $C_2$ are oriented and $\partner{i}$ and
    $\partner{j}$ are outgoing CW ports, then the
    new circuit is oriented and its orientation traverses the edges of $C_1$ and of
    $C_2$ in their CW directions.
\end{lemma}
\begin{proof}
    Removing the two pairs cuts $C_1$ into a trail from $\partner{i}$ to $i$
    and $C_2$ into a trail from $\partner{j}$ to $j$; these trails are
    edge-disjoint. The new pairs $(i,\partner{j})$ and $(j,\partner{i})$ join
    them into one closed trail, and no other pair changes. If $\partner{i}$
    and $\partner{j}$ are outgoing CW ports, both trails are traversed in
    their CW directions.
\end{proof}

\paragraph{Pulse Communication.}
Nodes communicate by sending pulses through their ports. A delivered pulse
waits, or is queued, in the input queue of its destination port until the node
\emph{consumes} it, that is, removes it from the queue. Pulses carry no
information other than the port at which they are delivered.

A \emph{program} is the node-level list of instructions; a \emph{(distributed) algorithm} assigns a program to every node, not necessarily the same one.
A node's program is event-driven, triggered by pulse delivery to one of the node's ports, as we shortly explain.
The program
can have multiple \emph{branches} whose executions happen in parallel, and each one is a separate event-driven (sub-)program.
In particular, we will have loops marked
``concurrently for each port''; in this case, the iteration is executed once per port in parallel.
Such loops usually end with a
\emph{join} instruction
that waits until all its branches have completed; we say that the node joins its branches when this event happens.

In our algorithm, we use the following instructions to send and consume pulses, which also determine the event-driven execution of the program.
When node $u$ executes $\SendPort{i}{x}$ with port $i\in[\deg(u)]$ and an
integer $x\geq0$, it immediately sends $x$ pulses through port~$i$.
When $u$ executes $\RecvPort{i}{x}$, the invoking branch is \emph{blocked}
until $x$ pulses are waiting at port~$i$; other concurrent branches continue
to execute. The call then consumes these $x$ pulses and returns.
A node can also consume \emph{a pulse at one of several ports}: the branch is
blocked until a pulse is waiting at one of them, and then consumes the first
pulse queued at one such port.
A node can also perform a \emph{queue test}: it tests whether at least $k$
pulses are waiting at some port of a given set, for a fixed $k\geq1$, without consuming them.
A \textbf{wait until} instruction on queued pulses blocks the branch that executes it until its queue test succeeds.
Thus a branch can be blocked only by a call
$\RecvPort{i}{x}$ with $x\geq1$, a \textbf{wait until} instruction, a \emph{join} instruction,
or a consumption of a pulse at one of several ports.
We restrict our focus to deterministic algorithms; consequently, the outcome and execution of an algorithm are uniquely determined by its input and the scheduler.

For an algorithm that a node~$u$ executes, the counters $\sigma_i$ and
$\rho_i$ record, for each port~$i$, how many pulses this algorithm has sent
through and consumed at that port, counted from zero when $u$ starts the
algorithm. When the node is not clear from context, we
write $\sigma_i[u]$ and $\rho_i[u]$.
An \emph{operation on port~$i$} is a send through it, a consumption at it,
or an inspection of its input queue. A queue test inspects the input
queue of every port in its set, and so does a consumption of a pulse at one
of several ports. A send or a consumption is a \emph{pulse
interaction}.
A batched send or consumption of $x$ pulses counts as $x$ consecutive
single-pulse operations, so $\sigma_i+\rho_i$ increases one pulse at a time.

For a port pair $(i,\partner{i})$, \emph{forwarding} a pulse from~$i$ means
consuming it at~$i$ and then sending one pulse through~$\partner{i}$; we
regard the sent pulse as the consumed pulse, forwarded through~$\partner{i}$.
\emph{Reflecting} a pulse at~$i$ means consuming it at~$i$ and then sending one pulse back through~$i$.

A node \emph{observes} pulses through its queue tests and its consumptions.
A queue test observes some of the pulses in the queues it inspects, as
follows. A successful test for at least $k$ pulses at a port observes
the first $k$ pulses queued there; an unsuccessful test observes none.
A successful test for at least $k$ pulses at a set of ports \emph{selects}
the smallest port of the set at which at least $k$ pulses are waiting and observes
the first $k$ pulses there.
Consuming a pulse observes it as well;
merely having a pulse delivered to an input queue does not.

\paragraph{Executions.}
An execution of an algorithm on some network is defined by a \emph{scheduler}.
A scheduler generates two kinds of events: a \textsc{WakeUp} event for each
node, which starts the node's program, and a \textsc{PulseDeliver} event for
each sent pulse.
A delivery places the pulse in its destination port's queue, which may let a blocked branch resume.
A pulse delivered before its destination node wakes up remains queued at its destination port until the node can consume it.
Each of these events occurs after finitely many others, so every node eventually wakes up and every sent pulse is eventually delivered.
Local computation takes no time and is deterministic: between two instructions that can block a branch, a node performs finitely many operations and local computations.
A node \emph{completes} an algorithm when its program returns or executes
\KwTerminate; we then also say that its program completes. A \emph{standalone} execution is an execution of the algorithm
alone under a scheduler, starting with no pulse in transit
and empty queues. An algorithm \emph{terminates} on an input if every node eventually
completes it in every standalone execution on that input. It
\emph{terminates quiescently} if, moreover, in every such execution every
pulse sent to a node is consumed before that node completes the algorithm.

Since pulses are indistinguishable, we assume throughout the analysis
without loss of generality that channels are \emph{FIFO}: pulses sent
through the same port are delivered in send order.
At each port, queued pulses are consumed in delivery order.

The \emph{local state} of a node contains its input, its identifier, its program position and variables, and a record of the ports at which it has observed pulses;
the counters $\sigma_i$ and $\rho_i$ are part of it.
It \emph{does not} include the contents of the node's input queues, which the node can access only through queue tests and consumptions.

\section{Composability from Local Conditions}
\label{sec:composability}
In this section we define composability and show that it lets us analyze
each algorithm of a composition as if it were executed alone.
We then give local conditions, verifiable on each node's program, under which a content-oblivious algorithm
can be composed, namely, followed by any other algorithm without interference
(\Cref{thm:local-conditions}).

\subsection{Composability}

For algorithms $\AA$ and $\BB$, their \emph{composition} $(\AA,\BB)$ is the
algorithm in which every node first executes~$\AA$ and, as soon as it
completes~$\AA$, starts executing~$\BB$.
We call $\AA$ and $\BB$ the \emph{phases} of the composition.
A pulse
sent by a node while it executes~$\AA$ is called an \emph{$\AA$-pulse};
$\BB$-pulses are defined in the same way.
These phase
labels are for analysis only and are not accessible to the nodes.

An input of an algorithm is
a tuple of the nodes' inputs and its
output is the tuple of the nodes' outputs.
We denote by~$\mathcal I$ the class of inputs for~$\AA$ and by~$\mathcal J$ the class of inputs for~$\BB$. We will assume that, in such compositions, the output of~$\AA$ is the input of~$\BB$.

Pulses carry no content, so a node cannot tell a pulse of one phase from a pulse of the other. %
Thus, a node may complete~$\AA$
while an $\AA$-pulse to it is still in transit; once delivered, that pulse
may be consumed by~$\BB$. Conversely, a neighbor may complete~$\AA$ early and
send $\BB$-pulses to a node that still executes~$\AA$, which may then incorrectly react to them.
In light of the above, Frei, Gelles, Ghazy, and Nolin~\cite{FGGN26} formulated the requirements needed from composed algorithms, so that their behavior will not be affected by the composition itself:
First, $\AA$ must terminate, so that every node has a well-defined moment at which it switches to~$\BB$;
and second, a node executing either phase may consume only pulses that belong to that phase.
We follow the same rules with two changes:
we forbid even \emph{observing} a
pulse of the other phase. That is, if the node performs a queue test of one of its ports, it cannot react differently due to pulses that belong to the next phase and already reside in the queue.
Further, we make composability a property of~$\AA$ alone, by quantifying over every algorithm that may follow it (assuming correct output-input relations).

\begin{definition}[Composability]
\label{def:composability}
Let $\AA$ be an algorithm that terminates on every input in a
class~$\mathcal I$. Then $\AA$ is \emph{composable on~$\mathcal I$} if, for
every algorithm~$\BB$ and every standalone execution of $(\AA,\BB)$ on an
input in~$\mathcal I$,
\begin{enumerate}[itemsep=0pt]
    \item no node observes an $\AA$-pulse while it executes~$\BB$, and
    \item no node observes a $\BB$-pulse while it executes~$\AA$.
\end{enumerate}
\end{definition}
We omit ``on~$\mathcal I$'' when the class is clear from the context.
All termination and composability statements are relative to a class of
inputs; an algorithm may be composable on one class of inputs without
terminating on all inputs.

Composability is a stronger requirement than quiescent termination:
an $\AA$-pulse that is still unconsumed when its destination completes~$\AA$
would be observed by a following algorithm that consumes every pulse
delivered to it.

\begin{observation}\label{obs:comp-qt}
Every composable algorithm is quiescently terminating.
\end{observation}

For an algorithm~$\XX$ that every node completes in the standalone
execution on input~$I$ under scheduler~$S$,
let $\XX(I,S)$ denote the tuple
of the nodes' outputs; the output of a composition is that of its last phase.
\Cref{lem:key:decrease-and-conquer} gives the analogue of function
composition: for a composable~$\AA$, the composition $(\AA,\BB)$ is equivalent to executing~$\AA$ and then executing ~$\BB$ on the output.
Composability makes this possible even though pulses cannot be tagged by phase.

\begin{restatable}%
{lemma}{lemphasesalone}
\label{lem:key:decrease-and-conquer}
Let $\AA$ be composable on an input $I$ and let $\BB$ be any algorithm.
Let $S$ be a scheduler of $(\AA,\BB)$ on $I$.
There are schedulers $S_\AA$ and $S_\BB$ of standalone executions of $\AA$ on
$I$ and of $\BB$ on $\AA(I,S_\AA)$ under which the execution is equivalent to the execution of the phases of $(\AA,\BB)$ under~$S$, respectively.

If $\BB$ terminates on $\AA(I,S_\AA)$, then
\[
    (\AA,\BB)(I,S)=\BB(\AA(I,S_\AA),S_\BB).
\]
\end{restatable}
Note that the two standalone executions under $S_\AA$ and $S_\BB$ preserve each node's
operations within each phase, not the global order of events from different phases.

Compositions can themselves be composed further. %
Let  $\AA_0,\dots,\AA_s$ be algorithms.
Their composition for $s = 1$ is simply $(\AA_0, \AA_1)$, already defined at the start of this section.
For $s = 0$, we write $(\AA_0)$ for $\AA_0$ and, for $s\geq2$, we denote by $(\AA_0,\dots,\AA_s)$ the composition $((\AA_0,\dots,\AA_{s-1}),\AA_s)$.
In the latter case we call
$\AA_0,\dots,\AA_s$ its phases (if viewed as a composition of two algorithms, the
phases are $(\AA_0,\dots,\AA_{s-1})$ and~$\AA_s$).
The next lemma states the important property that compositions of composable algorithms are composable themselves.

\begin{restatable}%
{lemma}{lemcompofcomp}
\label{lem:comp-of-comp}
If $\AA$ is composable on $\mathcal I$ with its outputs belonging to~$\mathcal J$,
and $\BB$ is composable on $\mathcal J$, then $(\AA,\BB)$ is composable on $\mathcal I$.
\end{restatable}
We prove \Cref{lem:key:decrease-and-conquer,lem:comp-of-comp} in
\Cref{app:composition-proofs}.

\subsection{Sufficient Local Conditions}

Proving termination generally requires a global argument about the interaction between nodes.
Quiescent termination also concerns every sent pulse, whether in transit or queued, and composability excludes interference between phases.
It is natural to ask whether these stronger guarantees require further global arguments.
As we show in \Cref{thm:local-conditions}, once termination is established, both follow from (local) criteria that can be directly checked on each node's program.

To state the criteria, we first define when a node no longer uses a port.

\begin{definition}[Port termination]
\label{def:port-termination}
    Let $u$ be a node executing an algorithm~$\AA$.
    At a given moment,
    $u$'s \emph{port $i$ has terminated} if
    $u$ performs no further operations on port~$i$ until it completes $\AA$.
\end{definition}

Local computation takes no time, so several operations of a node may happen at the same time.
Examples are the consumption and the send that forward a pulse, and the single-pulse operations of a batched send or consumption.
No delivery occurs between operations that a node performs at the same time.
We then consider the moment right after each of these operations separately.
Once $u$ completes~$\AA$, every port of~$u$ has terminated.

The following theorem gives sufficient conditions for composability. All
three conditions can be verified on the program of each node.

\begin{theorem}[Composability from local conditions]
\label{thm:local-conditions}
    Let $\AA$ be an algorithm that terminates on every input in a class~$\mathcal I$, and let $d\geq0$ be an integer.
    Suppose that, for every input in~$\mathcal I$ and every node~$u$, the following hold for the program of~$u$, for any arbitrary pattern of pulse deliveries to $u$'s ports.%
    \begin{enumerate}[label=(\arabic*),itemsep=0pt]
        \item When the program completes, it holds $\sum_{i}\sigma_i[u]=\sum_{i}\rho_i[u]$.

        \item For every port~$i\in[\deg(u)]$, port~$i$ has terminated
              if and only if $\sigma_i[u]+\rho_i[u]=d$.
        \item The program eventually consumes every pulse that it observes.

    \end{enumerate}
    Then $\AA$ is composable on~$\mathcal I$.
\end{theorem}

Condition~(1) yields quiescent termination (\Cref{lem:local-balance}).
Given quiescent termination,
conditions~(2) and~(3)  yield composability (\Cref{lem:composition-from-qt}).
The budget~$d$ in condition~(2) is required per port and holds at any time.
The balance in condition~(1) is per node and holds
only when the node completes.
Conditions~(2) and~(3) must hold at each node for \emph{any arbitrary} pattern of pulse deliveries, including patterns that cannot occur in a standalone execution of~$\AA$.
Note that all the conditions concern the program of a single node, and  can be verified by analyzing its pseudocode.\footnote{It is simple to design algorithms that satisfy Condition~(3):  the program  must consume any  pulse observed by a successful
queue test before the respective branch gets blocked  or completes.}

In Appendix~\ref{app:counterexamples}, we give two examples.
In each, the algorithm terminates quiescently and satisfies only one of
conditions~(2) and~(3) for any arbitrary pattern of pulse deliveries, while the  other condition holds only in  standalone executions. Each such example shows that the resulting algorithm is not composable.
Hence, neither condition may be dropped from the theorem statement,
and they cannot be verified only in standalone executions.

\medskip

We first prove that  condition~(1) is sufficient for obtaining quiescent termination.
\begin{lemma}[Quiescent termination from local balance]
\label{lem:local-balance}
    Let $\AA$ be an algorithm that terminates on every input in a
    class~$\mathcal I$. If condition~(1) of \Cref{thm:local-conditions}
    holds for every node~$u$ in every standalone execution of $\AA$
    on an input in~$\mathcal I$, then $\AA$ is quiescently
    terminating on~$\mathcal I$.
\end{lemma}
\begin{proof}
    Fix a standalone execution of $\AA$ on an input in~$\mathcal I$.
    Every node completes~$\AA$,
    and its counters do not
    change afterwards. By condition~(1), every node~$u$ then has
    $\sum_{i}\sigma_i[u]=\sum_{i}\rho_i[u]$. Summing this equation over all nodes shows
    that the total number of sent pulses equals the total number of
    consumed pulses. Since every consumption consumes a distinct earlier
    sent pulse, every sent pulse is consumed before its destination completes~$\AA$.
    This is quiescent termination.
\end{proof}

The following lemma argues that composability is obtained from conditions~(2) and~(3) along with quiescent termination, which can be obtained via \Cref{lem:local-balance} or by any other means.

\begin{lemma}%
\label{lem:composition-from-qt}
    Let $\AA$ be an algorithm that terminates quiescently on every input in a class~$\mathcal I$, and let $d\geq0$ be an integer.
    If conditions~(2) and~(3) of \Cref{thm:local-conditions} hold for every input in~$\mathcal I$ and every node~$u$, for any arbitrary pattern of pulse deliveries to $u$'s ports,
    then $\AA$ is composable on~$\mathcal I$.
\end{lemma}

\begin{proof}
Suppose, for contradiction, that some standalone
execution of $(\AA,\BB)$ violates
\Cref{def:composability}.
Let $t$ be the first operation at which a node~$u$
observes a pulse of the wrong phase, at port~$p$.
Let $q$ be the port at the other end of the edge
incident to~$p$, and let $v$ be the node owning~$q$.
We distinguish the two possible cases.

    \emph{Case 1: $u$ observes an $\AA$-pulse while
executing~$\BB$
(violating \Cref{def:composability}(1)).}
We show that the operations of~$\AA$ preceding~$t$
can be reproduced in a standalone execution
of~$\AA$.

Consider the execution up to, but excluding,
operation~$t$.
Remove all operations of~$\BB$ and all deliveries
of $\BB$-pulses, while keeping the wake-ups and
deliveries of $\AA$-pulses.
We claim that the remaining events and operations
form a prefix of a standalone execution
of~$\AA$.

To see this, observe that, by the choice of~$t$,
every operation of~$\AA$ observes only
$\AA$-pulses.
Hence, removing $\BB$-pulses does not change
the outcome of any queue test of~$\AA$:
an unsuccessful test remains unsuccessful,
and a successful test will still select the same port, since the pulses making the test pass are  all $\AA$-pulses.
Likewise, every consumption can consume the same
pulse at the same port.
Moreover, a delivery of a $\BB$-pulse cannot
cause a blocked branch of~$\AA$ to resume,
since the operation that would then resume it
would observe a $\BB$-pulse, contradicting the
choice of~$t$.
Thus, the operations of~$\AA$ remain unchanged,
and the claim that this forms a prefix of a standalone execution follows by induction over these operations.

In the resulting prefix, node~$u$ has already completed~$\AA$, since it executes~$\BB$
at operation~$t$.
However, the $\AA$-pulse observed at~$t$
was sent to~$u$ but was not consumed before
$u$ completed~$\AA$.
Extending this prefix into a complete standalone
execution of~$\AA$ will then contradict  the quiescent
termination property of~$\AA$.

\emph{Case 2: $u$ observes a $\BB$-pulse while
executing~$\AA$
(violating \Cref{def:composability}(2)).}
First, we observe by condition~(2), that for every port~$i$, throughout the execution of~$\AA$, we have $\sigma_i[u]+\rho_i[u]\le d$.
Indeed, the sum starts at zero and increases by one
with each pulse interaction. Once it reaches~$d$,
the port has terminated and performs no further
operations.

Now, since the  $\BB$-pulse that $u$~observes was sent by~$v$,
node~$v$ has already completed~$\AA$.
By condition~(2), when $v$ completed~$\AA$,
its port~$q$ had made exactly~$d$ pulse
interactions. Thus,
$\sigma_q[v]+\rho_q[v]=d$,
where the counters of~$v$ count only its
operations during~$\AA$.

Since $t$ is the first violating operation,
every pulse consumed by~$v$ at port~$q$
during~$\AA$ was an $\AA$-pulse sent by~$u$.
Hence, $\sigma_p[u]\ge\rho_q[v]$.
Consider the counters of~$u$ immediately
before operation~$t$.
Since channels are assumed to be FIFO for analysis purposes, all $\AA$-pulses
sent by~$v$ through~$q$ precede the
$\BB$-pulse observed at~$t$.
As no $\BB$-pulse was consumed by~$u$
during~$\AA$ before~$t$, at least
$\sigma_q[v]-\rho_p[u]$
unconsumed $\AA$-pulses precede the observed
$\BB$-pulse in the queue at~$p$.

By condition~(3), $u$ must eventually consume
the observed $\BB$-pulse (while executing~$\AA$).
Since queued pulses are consumed in delivery order,
this requires at least
$\sigma_q[v]-\rho_p[u]+1$
additional consumptions at~$p$:
the unconsumed $\AA$-pulses preceding it,
and the $\BB$-pulse itself.
Together with the interactions already performed,
this gives at least
$$\sigma_p[u]+\rho_p[u]
+\sigma_q[v]-\rho_p[u]+1
=\sigma_p[u]+\sigma_q[v]+1
\ge\rho_q[v]+\sigma_q[v]+1=d+1$$
pulse interactions at~$p$ during~$\AA$,
contradicting the bound
$\sigma_p[u]+\rho_p[u]\le d$ implied by condition~(2).

To sum up, neither case violating \Cref{def:composability} can occur, and thus
$\AA$ is composable.
\end{proof}

The two directions of condition~(2) play complementary roles: the ``if''
direction caps every port at $d$ pulse interactions, and the ``only if''
direction ensures that a node that has switched phases has spent
the full budget at each port, so that its $\AA$-pulses fill the remaining
budget of the port at the other end of the edge (Case~2).

The proof of \Cref{thm:local-conditions} now follows immediately by \Cref{lem:local-balance}, which first yields quiescent termination, and then by applying \Cref{lem:composition-from-qt}.

\section{Leader Election Algorithm for Eulerian Networks}
\label{sec:overview}
\label{sec:overview-sub}

In this section we give an extended overview of our content-oblivious leader-election algorithm for Eulerian graphs.
The algorithm consists of eight programs. To improve readability, we collect the pseudocode of the first six, Programs~1--6, in \Cref{sec:algs}, at the end of this section; the remaining two are the programs of the OR algorithm, which we state and analyze in \Cref{app:OR-RING}.

Recall the high-level approach of our algorithm, outlined in \Cref{sec:intro}.
Each node locally fixes a pairing~$\pi$ of its ports.
Together, these pairings induce a circuit decomposition of the network~$G$,
allowing us to consider each circuit separately.
We first recall the algorithm from the nodes' point of view, and then
briefly summarize its behavior from the circuits' point of view.

Initially, all nodes are ``counting'' (sending pulses and waiting for matching incoming pulses)
until a node counts to twice its own identifier.
At this point, the node uses a probing mechanism to check whether it
has the largest identifier on all its incident circuits.
If not, some incident circuit contains a node with a larger identifier that is
still counting, causing the probe to fail and the probing node to
become a relay.
Otherwise, the node is a \emph{local leader} and uses an OR algorithm
to check whether any adjacent circuit still contains a counting node.
If no such circuit exists, the node declares itself the global leader.
Otherwise, a relay node shared by the two circuits merges them by
changing its local port pairing.

From the circuits' point of view, all circuits initially count in a
synchronized manner until each circuit's count reaches twice its largest identifier.
If other circuits are still counting, indicating the presence of
nodes with larger identifiers, the circuit merges with one of them.
Thus, circuits are gradually merged in increasing order of their
largest identifiers, until a single Eulerian circuit remains and the node
with the largest identifier in the network is elected leader.
In our case, every node executes \Cref{alg:main} with its own identifier and ports.

\medskip

With this overview in mind, we now describe the algorithm in detail.
Our leader-election algorithm (\Cref{alg:main}) contains four main parts that each node progresses through (possibly skipping some parts) according to the pulses it consumes:
(1) Synchronized Counting (\Cref{alg:counting});
(2) CLL: Check if Local Leader (\Cref{alg:cll});
{(3) CGL: Check if Global Leader} (\Cref{alg:cgl}); and
{(4) Synchronized Relay} (\Cref{alg:relay}).
The remaining subroutines are the Splice procedure (\Cref{alg:splice}) and the two programs of the OR algorithm (\Cref{alg:or-witness-l,alg:or-witness-nl} in \Cref{app:OR-RING}).
See the synopsis in \Cref{tab:algorithm-synopsis,tab:additional-alg}.

\begin{table}[h]
\begin{minipage}[b]{0.47\linewidth}
  \footnotesize
  \centering
 \renewcommand{\arraystretch}{1.15}
  \setlength{\tabcolsep}{4pt}
  \begin{tabular}{c l c}
    \toprule
    \textbf{Part} & \textbf{Name} & \textbf{Reference} \\
    \midrule
    -- & Leader election (main) & \Cref{alg:main} \\
    1 & Synchronized Counting & \Cref{alg:counting} \\
    2 & CLL: Check if Local Leader & \Cref{alg:cll} \\
    3 & CGL: Check if Global Leader & \Cref{alg:cgl} \\
    4 & Synchronized Relay & \Cref{alg:relay} \\
    \bottomrule
  \end{tabular}
  \caption{Programs of the leader-election algorithm.}
  \label{tab:algorithm-synopsis}
\end{minipage}
\hfill
\begin{minipage}[b]{0.47\linewidth}
    \footnotesize
 \centering
    \renewcommand{\arraystretch}{1.15}
    \begin{tabular}{l c}
      \toprule
      \textbf{Name} & \textbf{Reference} \\
      \midrule
      Splice procedure & \Cref{alg:splice} \\
      OR algorithm: OR initiator
        & \Cref{alg:or-witness-l} \\
      OR algorithm: participants
        & \Cref{alg:or-witness-nl} \\
      \bottomrule
    \end{tabular}
    \caption{Additional programs.}
    \label{tab:additional-alg}
\end{minipage}
\end{table}

\goodbreak
\paragraph{Initialization.}
Every node~$v$ starts by initializing its local pairing variable~$\pi$ to the default pairing $\{(1,2), (3,4),\ldots, (\deg(v)-1,\deg(v))\}$, and initializing its output variable $\result$ to be empty
(Lines~\ref{line:main:init:start}--\ref{line:main:init:end} of \Cref{alg:main}).
From this point on, the port pairings of all nodes induce a circuit decomposition of~$G$, as stated in \Cref{cor:decomposition}.

\paragraph{Part 1: Synchronized Counting.}
Using a mechanism similar to the one for non-uniform leader election on
2-edge-connected networks~\cite[Theorem~1]{CCCDZ25}, every node
\emph{counts} up to twice its identifier in this part.
In~\cite{CCCDZ25}, \emph{counting} means that the node sends one pulse
per port and then waits until it has received a new pulse at every port; only
then does the node increment its counter and proceed to the next counting
iteration.
Here, we use a slight variant of this mechanism: for $\ID{v}$ iterations,
each port of~$v$ sends \emph{two} pulses and then waits for the other ports to
complete the iteration.
However, the two pulses are not sent simultaneously; rather, they are
sent one at a time, with the node waiting to consume a pulse at the
same port before sending the second pulse.
When all ports have sent and consumed two pulses, the counter increases
\emph{by 2}.
This mechanism provides two features that are important for the algorithm:
(1) synchronized counting in ``rounds''---in quanta of four pulse interactions per port (two
sends and two consumptions), and (2) decoupling the dependencies among
different ports \emph{within} a round.
The latter substantially simplifies the interaction between counting
nodes and nodes that have already continued beyond Part~1,
since these algorithms also operate
in four-pulse interaction ``rounds''
(cf.\@ \Cref{sec:analysis}).

Once a node's counter reaches twice its own identifier, it transitions to Part~2
and tries to determine whether it is the node with the largest identifier on the circuit(s) incident to it.

\paragraph{Part 2: Check if Local Leader (CLL).}
Once node~$v$ reaches the count of twice its identifier, it wishes to check, for each incident circuit,
whether it is the node with the largest identifier on that circuit, or alternatively,
whether there exists a counting node on that circuit.
However, the node~$v$ is unaware of the global circuit decomposition of~$G$---it only knows its own port pairing~$\pairing$. In this part, the node learns (potentially only partially) the edge-disjoint circuits incident to it and whether or not it has the largest identifier on each such circuit.

To do so, the CLL node~$v$ \emph{probes} its ports one at a
time by sending two \emph{probe pulses} and waiting to see from which port they return (Lines~\ref{line:cll:probing:start}--\ref{line:cll:probing:end} of \Cref{alg:cll}).
The \emph{relay trail} from a port of the CLL node follows the circuit through
that port until it reaches a counting node or returns to the CLL node.
One of the following two events occurs:
(1) two pulses are delivered at some  port other than the probed one, or
(2) two pulses are delivered back at the probed port.
In Case~(1), the relay trail from the probed port returns to~$v$ through a different port.
The node~$v$ records these two ports and classifies them as \emph{non-counting}.
Case~(2) corresponds to the case where the trail that starts from the probed port hits a counting node. Here,  node~$v$ classifies the probed port as \emph{counting}.
After $v$ has consumed the two pulses and classified the port(s), it moves on to probing a non-classified port.

Let us explain the two cases in more detail.
For Case~(2), recall that a counting iteration allows a port to send up to two pulses independently of the other ports; these will be the two pulses sent back to the CLL node~$v$,
where the first pulse is sent immediately and the second pulse only after the counting node has consumed one probe pulse.
Case~(1), where two pulses are delivered at some other port~$q$, cannot occur if the relay trail from~$q$ ends at a counting node.
Indeed, this counting node can send a second pulse towards~$q$ only if it has consumed one pulse at that same port.
However, that one additional pulse is not available before $q$~is probed.

\begin{figure}[!ht]
\centering
\def\gmTitleA{(a) Initial pairing}
\def\gmTitleB{(b) Orient the two circuits}
\def\gmTitleC{(c) Merge the two circuits}
\def\gmTitleDa{(d) Join a circuit with}%
\def\gmTitleDb{a counting node}
\def\gmFormA{$\pairing=\{(1,2),(3,4),(5,6)\}$}
\def\gmFormB{$\pairing'=\{(2,1),(4,3),(5,6)\}$}
\def\gmFormC{$\pairing''=\{(2,3),(4,1),(5,6)\}$}
\def\gmFormD{$\pairing'''=\{(2,3),(4,6),(5,1)\}$}
\def\gmFormW{$W=\{(1,2),(3,4)\}$}

\ifdefined\gmtmp\else\newdimen\gmtmp\fi
\def\gmhw#1#2{\settowidth{\gmtmp}{#2}%
  \pgfmathsetmacro{#1}{\gmtmp/(2*0.75*1cm)}}
\gmhw\gmhwTA{\small\bfseries\gmTitleA}
\gmhw\gmhwTB{\small\bfseries\gmTitleB}
\gmhw\gmhwTC{\small\bfseries\gmTitleC}
\gmhw\gmhwTD{\small\bfseries\gmTitleDa}%
\gmhw\gmhwFA{\small\gmFormA}
\gmhw\gmhwFB{\small\gmFormB}
\gmhw\gmhwFC{\small\gmFormC}
\gmhw\gmhwFD{\small\gmFormD}
\gmhw\gmhwLeg{\small non-counting port}
\pgfmathsetmacro{\gmL}{max(max(\gmhwTA,\gmhwTD),max(max(\gmhwFA,\gmhwFD),2.05))}
\pgfmathsetmacro{\gmR}{max(max(\gmhwTB,\gmhwTC),max(max(\gmhwFB,\gmhwFC),2.75))}
\pgfmathsetmacro{\gmcolsep}{\linewidth/(0.75*1cm)-\gmL-\gmR-0.04}

\begin{tikzpicture}[
  scale=0.75,
  >=Stealth, line cap=round, line join=round,
  physical/.style={circle, draw=blue!55!black, fill=blue!7,
    line width=0.9pt, minimum size=2.175cm, inner sep=0pt},
  port/.style={rectangle, draw=blue!60!black, fill=white,
    minimum size=5.4mm, inner sep=0pt, line width=0.7pt,
    font=\small},
  counting/.style={port, fill=orange!22, draw=orange!65!black},
  pairing/.style={draw=blue!70!black, line width=1.1pt,
    -{Stealth[length=2mm,width=1.5mm]}},
  trail/.style={draw=red!65!black, dash pattern=on 4pt off 1.8pt,
    line width=0.9pt, decorate,
    decoration={snake,amplitude=1.15pt,segment length=7pt,
      pre length=3pt,post length=4pt},
    -{Stealth[length=2mm,width=1.5mm]}},
  transition/.style={draw=black!65, line width=0.9pt,
    -{Stealth[length=2.2mm,width=1.6mm]}},
  flush text/.style={inner xsep=0pt},
  stage/.style={font=\small\bfseries, anchor=south, align=center, flush text},
  formula/.style={font=\small, align=center, anchor=north, flush text},
  circuit label/.style={font=\small, text=red!65!black, fill=white,
    inner sep=2pt}
]
  \newcommand{\physicalnode}{%
    \node[physical] at (0,0) {};
    \node[font=\large, text=blue!65!black] at (0,0.12) {$v$};
    \node[port] (p1) at (150:1.45) {$1$};
    \node[port] (p2) at (90:1.45) {$2$};
    \node[port] (p3) at (30:1.45) {$3$};
    \node[port] (p4) at (-30:1.45) {$4$};
    \node[counting] (p6) at (-90:1.45) {$6$};
    \node[counting] (p5) at (-150:1.45) {$5$};
    \draw[trail] (p1.north west)
      .. controls (-2.25,1.15) and (-2.05,2.35) .. (-1.1,2.35)
      .. controls (-0.4,2.35) and (0,2.15) .. (p2.north);
    \draw[trail] (p3.north east)
      .. controls (2.05,1.5) and (2.6,0.8) .. (2.6,0)
      .. controls (2.6,-0.8) and (2.05,-1.5) .. (p4.south east);}

  \begin{scope}
    \node[stage] at (0,2.75) {\gmTitleA};
    \physicalnode
    \draw[pairing] (p1) to[bend right=14] (p2);
    \draw[pairing] (p3) to[bend right=14] (p4);
    \draw[pairing] (p5) to[bend left=14] (p6);
    \node[circuit label] at (120:2.1) {$C_1$};
    \node[circuit label] at (2.1,0) {$C_2$};
    \node[formula] at (0,-2.05) {\gmFormA\\[3pt]\gmFormW};
  \end{scope}

  \draw[transition] (3.05,0) -- (\gmcolsep-2.7,0)
    node[midway,above=4pt,font=\small] {orient};

  \begin{scope}[xshift=\gmcolsep cm]
    \node[stage] at (0,2.75) {\gmTitleB};
    \physicalnode
    \draw[pairing] (p2) to[bend left=14] (p1);
    \draw[pairing] (p4) to[bend left=14] (p3);
    \draw[pairing] (p5) to[bend left=14] (p6);
    \node[circuit label] at (120:2.1) {$C_1$};
    \node[circuit label] at (2.1,0) {$C_2$};
    \node[formula] at (0,-2.05) {\gmFormB\\[3pt]\gmFormW};
  \end{scope}

  \draw[transition] (\gmcolsep,-3.8) -- (\gmcolsep,-4.4)
    node[midway,right=6pt,font=\small] {merge};

  \begin{scope}[xshift=\gmcolsep cm,yshift=-8cm]
    \node[stage] at (0,2.75) {\gmTitleC};
    \physicalnode
    \draw[pairing] (p2) to[bend right=14] (p3);
    \draw[pairing] (p4) to[bend left=30] (p1);
    \draw[pairing] (p5) to[bend left=14] (p6);
    \node[formula] at (0,-2.05) {\gmFormC\\[3pt]\gmFormW};
  \end{scope}

  \draw[transition] (\gmcolsep-2.7,-8) -- (3.05,-8)
    node[midway,above=5pt,font=\small,align=center]
      {$\operatorname{Splice}$\\[-1pt]$((4,1),(5,6))$};

  \begin{scope}[yshift=-8cm]
    \node[stage] at (0,2.75) {\gmTitleDa\\\gmTitleDb};
    \physicalnode
    \draw[pairing] (p2) to[bend right=14] (p3);
    \draw[pairing] (p4) to[bend right=14] (p6);
    \draw[pairing] (p5) to[bend right=14] (p1);
    \node[formula] at (0,-2.05) {\gmFormD\\[3pt]\gmFormW};
  \end{scope}

  \pgfmathsetmacro{\gmxc}{(\gmcolsep+\gmR-\gmL)/2}
  \pgfmathsetmacro{\gmlegx}{\gmxc-(0.533+0.34)/2-\gmhwLeg}
  \begin{scope}[yshift=-12.35cm, every node/.append style={font=\small}]
    \draw[draw=blue!55!black,fill=blue!7,line width=0.7pt]
      (-\gmL+0.18,0) circle[radius=0.18];
    \node[anchor=west,flush text] at (-\gmL+0.7,0) {physical node $v$};
    \node[port,minimum size=4mm,anchor=west] at (\gmlegx,0) {};
    \node[anchor=west,flush text] at (\gmlegx+0.873,0) {non-counting port};
    \node[anchor=east,flush text] (legend counting) at (\gmcolsep+\gmR,0) {counting port};
    \node[counting,minimum size=4mm,anchor=east] at ([xshift=-7pt]legend counting.west) {};
    \draw[pairing] (-\gmL,-0.7) -- (-\gmL+0.75,-0.7);
    \node[anchor=west,flush text] at (-\gmL+1.09,-0.7) {port pairing at $v$};
    \node[anchor=east,flush text] (legend trail) at (\gmcolsep+\gmR,-0.7) {relay trail recorded in $W$};
    \draw[trail] ([xshift=-23pt]legend trail.west) -- ([xshift=-7pt]legend trail.west);
  \end{scope}
\end{tikzpicture}
\caption{Circuit merging in CLL (\Cref{alg:cll}) on $\Gamma(\pairing,W)$: orient the cycles (Lines~\ref{line:CLL:orient}--\ref{line:CLL:orient:end}), merge them into one (Lines~\ref{line:CLL:mergeW:while}--\ref{line:CLL:mergeW:splice}), and splice it with the pair $(5,6)$ of counting ports (Lines~\ref{line:CLL:mergeLosing:if}--\ref{line:CLL:mergeLosing:endIF}).}
\label{fig:CLL}
\end{figure}
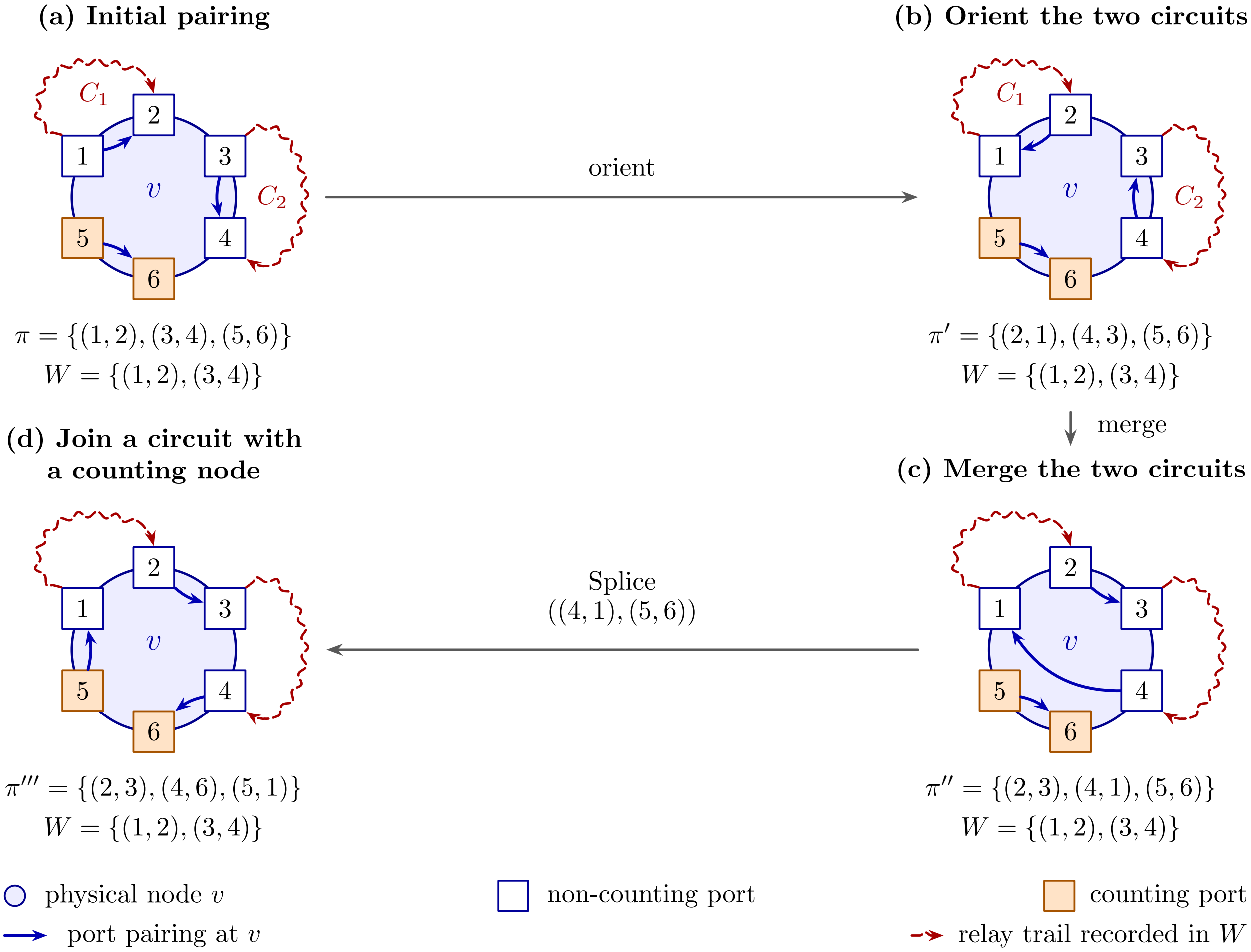

Once the two pulses sent through port~$p$ are delivered back at some other port~$q$, the CLL node~$v$ knows that there is a relay trail from~$p$ to~$q$ and stores this information by adding the ordered pair $(p,q)$ to the (initially empty) set~$W$ (Lines~\ref{line:CLL:winning}--\ref{line:CLL:addToW} of \Cref{alg:cll}).
Each such pair forms a circuit that starts at port~$p$ of~$v$, goes only through relay nodes (possibly multiple times) and ends back at port~$q$ of~$v$. These are exactly the circuits on which~$v$ has the largest identifier.
We orient each such circuit:  If the two pulses were sent out of port $p$ and delivered back
at $q$ (i.e., if $(p,q)\in W$), then this traversal defines the CW direction of the relay trail from~$p$ to~$q$.
Next, $v$ merges all these circuits into a single circuit while preserving their orientation.
To do so, the node defines the multigraph $\Gamma(\pairing,W)$ whose vertices are the ports $[\deg(v)]$, with an undirected matching edge for each pair in~$\pairing$ and a directed arc for each pair in~$W$ (Line~\ref{line:CLL:Gamma}). Note that $\pairing$ and $W$ are independent: some pair $(p,q)$ may belong to both $\pairing$ and~$W$, hence $\Gamma(\pairing,W)$ is a multigraph.
The pairs in~$W$ indicate edge-disjoint relay trails in~$G$ between ports of~$v$.
Each pair in~$\pairing$, in contrast, joins two of $v$'s ports: the circuit through one port of the pair continues through the other.
Hence the cycles of $\Gamma(\pairing,W)$ correspond to the circuits on which $v$ has the largest identifier, and its other components are paths whose two ends are ports classified counting (see the proof of \Cref{lem:cll:local_orient_merge}).
The node can now merge these circuits into a single oriented circuit so that a pulse sent from one of their ports traverses the respective relay trail in~$G$ and returns to another port of~$v$ as indicated by a pair in $W$, then continues through the port paired with it in~$\pairing$, which is either the starting port or a different port. In the latter case, the process iterates until the pulse returns to the initial port pair; see Figure~\ref{fig:CLL}.
Technically, this can be implemented by identifying the disjoint cycles in~$\Gamma(\pairing,W)$, then changing $\pairing$ to orient all the cycles, and then merging them using \Cref{alg:splice}. This is done such that orientation is preserved, i.e., the resulting single cycle in~$\Gamma(\pairing,W)$, if there is one, corresponds to a circuit of the decomposition of~$G$ that matches the clockwise direction of all relay trails indicated by the arcs of~$W$ on this cycle.

What the node does next depends on whether the node believes it
has a chance to be a global leader. If the node has the largest identifier on all its incident
circuits, that is, if it is a \emph{local leader}, it transitions to the next part, \emph{check if global leader} (CGL).
Otherwise, there is an incident circuit with a counting node. Any such node must have a larger identifier; see the discussion of Part~4 and \Cref{subsec:rounds} for the reason.
In this case, $v$ prepares to become a relay on that counting circuit.
First, it \emph{rebalances} the probing sent and consumed pulses: it sends and consumes pulses until each port has sent and consumed exactly two pulses since the start of CLL (Lines~\ref{line:CLL:rebalance:send}--\ref{line:CLL:rebalance:recv} of \Cref{alg:cll}).
This has the effect that, after rebalancing, each port of~$v$ has sent and consumed exactly $2\ID{v}+2$ pulses, which means that the counting can continue.  (Recall that a node~$v$ starts executing CLL when its counting reaches~$2\ID{v}$. If there is a node with a larger identifier, then its identifier must be at least $\ID{v}+1$, so its doubled counting threshold is at least $2(\ID{v}+1)$. The two pulses sent through each port in CLL, as probe pulses or when rebalancing, will be considered as counting pulses.)
Then it merges the (by now, single) circuit on which it has the largest identifier, if such exists (Lines~\ref{line:CLL:mergeW:while}--\ref{line:CLL:mergeW:splice}), with an arbitrary circuit that contains a counting node (Line~\ref{line:CLL:mergeLosing:splice}).
This can be done by picking a port pair belonging to a circuit that contains a counting node
and one belonging to a circuit on which the node has the largest identifier, and merging them by letting them swap partners; see panel~(d) of Figure~\ref{fig:CLL}.
From the next round on, it runs the relay program (Part~4).

\paragraph{Part 3: Check if Global Leader (CGL).}
If a CLL node~$v$ completes the actions of Part~2 and concludes that it has the largest identifier on all its
incident circuits, it then transitions to checking whether it is the \emph{global} leader; that is, whether it has the largest identifier in the
entire graph~$G$.

At this point, there are only two possibilities.
If $v$ is indeed the
node with the largest identifier overall, then the circuit incident to it is actually
an Eulerian circuit containing all the edges in the entire graph~$G$ (see \Cref{lem:ll:cll-phase} and the proof of \Cref{cor:ll-gl:round}).
Otherwise, there are multiple circuits in the graph: the node~$v$
lies on one of them and has the largest identifier on it, but every other circuit contains a node with a larger identifier. At least one of these circuits shares a node with $v$'s circuit; this node is a relay node, whose actions we describe below.
For now, assume that
a relay node can tell which of its incident circuits still contain a counting node,
and on which of them a node has begun
probing its ports to determine if it is a local leader (e.g., when one of its port pairs consumes its first two pulses of the round at the same port).

The CGL node~$v$ needs to
determine which of the two possibilities above holds.
To do so, $v$~assumes the first case, namely, that it is a global leader on a single Eulerian circuit.
The node~$v$ then initiates an \emph{OR algorithm} on the circuit incident to it, which computes the bitwise OR of input bits $b \in \{0,1\}$ held by each participant. The OR algorithm assumes an oriented ring and requires a distinguished node (the \emph{OR initiator}).
Such algorithms were used on rings in~\cite{CCCDZ25,CCDZ26,FGGN26BA}; we use the OR algorithm as a black box here and defer its description and analysis to \Cref{app:OR-RING}.
There, we analyze it on oriented rings (\Cref{thm:or-correct}) and show that the same guarantees hold on an oriented circuit (\Cref{cor:or-circuit}).

A participant in the OR algorithm is a virtual node corresponding to a \emph{port pair} on the circuit. Each physical node orchestrates all its port pairs. These virtual nodes form an oriented ring that inherits the orientation of the circuit.
The initiator (virtual) node is
the lexicographically smallest pair as specified in \Cref{alg:cgl}.
This  virtual node executes   \Cref{alg:or-witness-l} (Line~\ref{line:CGL:OrWitness:act-leader} of \Cref{alg:cgl}), and
every other pair at~$v$ executes \Cref{alg:or-witness-nl} (Line~\ref{line:CGL:OrWitness:act-nonleader}).
All pairs of~$v$, including the initiator, have input $b=0$.

In the circuit incident to~$v$, all other nodes are already relay nodes (since
$v$ has the largest identifier in that circuit, as ensured by Part~2).
Each relay node executes an OR instance at each of its port pairs (Line~\ref{line:relay:OrProtocol} of \Cref{alg:relay}); its virtual nodes on this circuit take
input $b = 1$ if the relay node lies on a circuit that contains a counting node, and $b = 0$ otherwise (Part~4 gives the precise rule).

The OR algorithm guarantees the following (\Cref{cor:or-circuit}).
If the OR of the inputs is~$0$, every participant returns the output~$0$.
Otherwise, if some input is~1, exactly \emph{one} participant whose input is~$1$ returns the output~\outw, namely the first one in the CW direction from the OR initiator; we call this virtual node \emph{the witness}.
All the other participants return the output~\outnw.
Every port on the circuit makes exactly two pulse interactions, and the OR initiator completes its OR program last, after every pulse has been consumed.

Once the OR algorithm concludes, the CGL node~$v$
knows whether it is the global leader--the output is~0, or it is not a global leader--the output is~1 (line~\ref{line:CGL:ORifOutput} in \Cref{alg:cgl}).
If $v$ is not the global leader, it becomes a relay node and moves to Part~4.
If it is, $v$ declares itself the leader and terminates (lines~\ref{line:main:leader}--\ref{line:chk:end} in \Cref{alg:main}). All other nodes will also terminate due to the OR output being~0, as we describe in the next part.

\paragraph{Part 4: Synchronized Relay.}
Once a node understands it is not the one with the largest identifier, it becomes a relay node (\Cref{alg:relay}), essentially
acting like a link for each port pair: forwarding every pulse delivered at a port to the port paired with it (except for when executing the OR algorithm) while
keeping track of the status of each incident circuit.

An important property of our implementation of relay nodes is that they do not allow different circuits to
progress independently; rather, they synchronize their progress.
For instance, if
a relay node lies on several circuits that contain counting nodes, it delays the counting of an incident circuit if another circuit has fallen behind, guaranteeing in this way that from its own point of view the numbers of counting iterations completed on all incident circuits
differ by at most one.

To do so, the node works in local ``rounds'' (cf.~\Cref{sec:analysis}): in each round, each of its ports makes exactly four pulse interactions.
Each round starts with all port pairs unclassified.
In each round, it proceeds as follows:
\begin{enumerate}[nosep, leftmargin=2.5em, listparindent=\parindent]
\item \emph{Classify pairs:} Forward the first two pulses of each pair. A pair that consumes
  one pulse from each direction is \emph{counting} (Lines~\ref{line:relay:case-counting}--\ref{line:relay:case-counting:end}); a pair that consumes
  two pulses from one direction is \emph{non-counting} (Lines~\ref{line:relay:case-non-counting}--\ref{line:relay:case-non-counting:end}), and the direction of the two pulses defines the CW direction.
\item \emph{OR algorithm:}
A counting pair may now forward two more pulses, which are guaranteed to be one in each direction.
Non-counting pairs have forwarded the two probe pulses of the CLL node in this round (there is at most one such node per round; see \Cref{subsec:rounds}). If that node proceeds to CGL, all these pairs are part of the circuit of the CGL  node, and the relay node must therefore execute the OR algorithm with all these pairs
(cf.\@ Part~3). Otherwise, the remaining pulses at a non-counting pair come from a counting node or from rebalancing, and the pair simply forwards them.
The relay node needs to input
  $b = 1$ to the OR algorithm at its non-counting pairs if one of its port pairs is counting (to signal to the CGL node that it is not the leader) and input $b = 0$ otherwise.

  The implementation of the above is done in the following way.
  Each port pair, whether counting or non-counting, acts as a virtual node executing an OR instance (\Cref{alg:or-witness-nl}) using the two ports, and all these executions happen in parallel (Line~\ref{line:relay:OrProtocol} of \Cref{alg:relay}). For the virtual node of a counting pair, the input is $b=0$. Since such pairs are guaranteed to consume two more pulses, one in each direction, their OR instance returns \outnw; see \Cref{alg:or-witness-nl}.
  The virtual nodes associated with non-counting pairs need to execute the OR algorithm with an input that depends on the existence of a counting pair.
  However, there is a problem that stems from the concurrent activation of the virtual nodes: the OR algorithm may progress at these virtual nodes before all pairs are classified and before the input $b$ is determined.

  Unfortunately, the na\"ive solution, namely, waiting until all pairs are
classified, leads to a deadlock; see the detailed illustration in
Appendix~\ref{app:non-concurrent-relay}.
Fortunately, the node does not need to wait until all of its pairs are
classified, and each virtual node can continue
independently of the others: a non-counting pair sets its input once its next pulse is waiting at one of its ports (Line~\ref{line:relay:wait} of \Cref{alg:relay}).
To see this, consider the case where this pulse is CCW.
If the CGL node runs the OR algorithm on the circuit of the pair, then the output of the OR algorithm is already set to~1; otherwise, the pulse comes from the other end of the relay trail through the pair, from a counting node or from rebalancing (\Cref{lem:relay-trail-simulation}).
In both cases, the OR instance forwards the pulse without using its input (the forwarding case of \Cref{alg:or-witness-nl}), so the pair can set its input arbitrarily; \Cref{alg:relay} sets $b=0$
(Line~\ref{line:relay:twoEvents:CCW}).
Now consider the case where a CW pulse is delivered
(Line~\ref{line:relay:CW}).
If the node has counting pairs, then the input is~$b=1$ and the node can
continue.
However, this is also the case if the node has unclassified pairs: these
must lie on a circuit that contains a counting node, edge-disjoint from the circuit of the
CGL node, which initiated the OR algorithm and triggered the CW pulse.
Indeed, this CW pulse can be triggered only after CGL has started, and by then the probe
pulses sent during CLL, two along each relay trail of that circuit, have all been consumed.
In particular, they crossed all the port pairs of relay nodes on that circuit,
so these pairs are classified non-counting (\Cref{lem:ll:cll-phase}).
Hence, the input needs to be $b=1$ in this case as well.
If all pairs of the node are classified non-counting, the input is $b=0$.
\looseness=-1

The node moves to the next step once all its OR instances have returned (Line~\ref{line:relay:join}).
We note that each OR instance makes exactly two more pulse interactions at each port of its pair, keeping the invariant of exactly four per port in each round.

\item \emph{Merging Circuits:}
The OR algorithm has two outputs. The first, either
  $0$ or $1$, is the bitwise OR of the inputs $b$. Additionally, if
  it is $1$, exactly one virtual node with input
  $b=1$ becomes the witness for the output being one (see
  Part~3). If one of the virtual nodes of a relay node is the witness, then the relay node merges the circuit
  that executed the OR algorithm with another circuit that contains a counting node, by splicing the pair of the witness with a pair classified counting (Line~\ref{line:relay:splice} of \Cref{alg:relay}).
  Such a pair must exist: the witness holds~$b=1$, so when it set its input, its node had a pair that was classified counting or unclassified (which also means a counting circuit).

\item \emph{Next Round or Termination:} The next round starts only when all
  the port pairs complete their specified task (in particular, after each port has made four pulse interactions in this round).
  This prevents one circuit from making
  progress and reaching CLL/CGL before other circuits (whose largest identifiers are smaller) complete
  CLL/CGL and merge into a circuit whose largest identifier is larger.

The relay node detects termination when all of its OR instances return~$0$.
This can occur only when there is a single circuit and the node with the largest identifier runs CGL (\Cref{alg:cgl}) on this circuit. In that case, the relay
declares itself \nonleader, and terminates.
\end{enumerate}

In the pseudocode, each concurrent port-pair branch has its own auxiliary
variables, including~{$b$, $i'$}, the OR return value $\mathsf{out}$, and, in
\Cref{alg:relay}, $i_\cw$. The branches share the port and pair
classifications and, in \Cref{alg:cgl}, the port $i_\cw$ chosen before the
concurrent loop.

\subsection{Pseudocode}
\label{sec:algs}

\begin{program}[H]
\caption{EulerianLeaderElection(); pseudocode for $u \in V$ }\label[program]{alg:eulerianelection}\label[program]{alg:main}
    \MainRightMark%
\rangemark{p0top}\label{line:main:init:start}
    $\pairing \gets \{(2h-1, 2h) \mid h \in [\deg(u)/2]\}$ \label{line:main:pairing}\;
    $\result \gets \emptyset$
\rangemark{p0bot}\label{line:main:init:end}

   \RepeatTimes{$\ID{u}$}{
\rangemark{p1top} \SyncCount{}\label{line:cnt}\rangemark{p1bot}\;
    }
\rangemark{p2top} \label{line:chk:start}
    \If{\CLL{} succeeds}{
        \If{\CGL{} succeeds\label{main:call-cgl}}{
            $\result \gets \leader$\;\label{line:main:leader}
            \KwTerminate
\rangemark{p2bot} \label{line:chk:end}
        }
    }
    \Repeat{}{\rangemark{p3top}\label{line:relay:start}%
        \If{\SyncRelay{} detects termination}{
            $\result \gets \nonleader$\;\label{line:main:nonleader}
            \KwTerminate
\rangemark{p3bot} \label{line:relay:end}%
    \PartBracket{mainRight}{p0top}{p0bot}{\initchunk\footnotemark}%
    \PartBracket{mainRight}{p1top}{p1bot}{\counting}%
    \PartBracket{mainRight}{p2top}{p2bot}{\cll}%
    \PartBracket{mainRight}{p3top}{p3bot}{\relay}%
        }
    }
\end{program}
\footnotetext{The brackets mark the four chunks of \Cref{sec:analysis}.}

\begin{program}[H]\caption{\SyncCountName()}\label[program]{alg:counting}
    set $\rndsend_i$ and $\rndrecv_i$ to $0$ for all $i \in [\deg(u)]$\;
    \For{each port $i \in [\deg(u)]$ \textbf{\textup{concurrently}}}{
        \SendPort{i}{1}\; \label{line:counting:sendA}
        \RecvPort{i}{1}\; \label{line:counting:recvA}
        \SendPort{i}{1}\; \label{line:counting:sendB}
        \RecvPort{i}{1}\; \label{line:counting:recvb}
    }
        \KwJoin all concurrent branches\; \label{line:counting:join}
\end{program}

\begin{program}[H]\caption{\SwapName($(i, \partner{i})$, $(j, \partner{j})$ : port pairs in $\pairing$); see \Cref{lem:merge_invariant}}\label[program]{alg:splice}

    $\pairing \gets \{(i, \partner{j}) , (j, \partner{i})\} \cup \pairing \setminus \{(i, \partner{i}), (j, \partner{j})\}$
    \tcp*{Note: changing $\pairing$ also changes $\partner{i}$ and $\partner{j}$.}
\end{program}

\begin{program}[H]\caption{\CLLName()}\label[program]{alg:cll}
    ${W} \gets \emptyset$ %
    \;\label{line:CLL:initW}
    set $\rndsend_i$ and $\rndrecv_i$ to $0$ for all $i \in [\deg(u)]$\;
    \BlankLine
    \tcp{Probe and classify ports:}
    \While{some port $i$ is unclassified}{
        \label{line:cll:probing:start}
        \SendPort{i}{2}\;\label{line:cll:probe}
        \KwWaitUntil{at least two pulses are waiting at an unclassified port; let $j$ be the port that the wait selected.\label{line:cll:waituntil}}\\
        \RecvPort{j}{2}\;\label{line:cll:prob-recv}
        \If(\tcp*[f]{The two pulses were consumed at the probed port}){$j = i$}{
            Classify port $i$ as \emph{counting}.\;
        }
        \Else(\tcp*[f]{The two pulses were consumed at a different port}){
            Classify ports $i$ and $j$ as \emph{non-counting}.\;\label{line:CLL:winning}
            $W \gets W \cup \{(i, j)\}$ \tcp*{A directed relay trail from $i$ to~$j$ }\label{line:CLL:addToW}
        }
    \label{line:cll:probing:end}
   }
   \BlankLine
   Let $\Gamma(\pairing, W)$ have vertices $[\deg(u)]$, undirected matching edges $\pairing$, and directed arcs $W$; cycles refer to its underlying multigraph.\;\label{line:CLL:Gamma}
   \BlankLine
    \tcp{Orient all found circuits:}
    \For {every cycle of $\Gamma(\pairing, W)$ at this point\label{line:CLL:orient}}{
        Let $(i_1, i_2), (i_3, i_4), \dots, (i_{k-1}, i_{k})$ be the arcs of the cycle that belong to $W$, in lexicographic order.\;
        Remove from the pairing $\pairing$ the port pair containing $i_h$, for every $h$.\;
        Add $(i_2, i_3), (i_4, i_5), \dots, (i_k, i_1)$ to the pairing $\pairing$.\;\label{line:CLL:orient:end}
    }

    \BlankLine
    \tcp{Merge these circuits into one, preserving their orientation:}
    \While{there are disjoint cycles $Z_1$ and $Z_2$ in $\Gamma(\pairing, W)$ \label{line:CLL:mergeW:while}}{
        Pick arbitrary ports $i \in Z_1$ and $j \in Z_2$ with $(i, \partner{i}), (j, \partner{j}) \in \pairing$.\; %
        \SwapPorts{(i, \partner{i}), (j, \partner{j})}\;\label{line:CLL:mergeW:splice}
    }

    \BlankLine
    \tcp{Rebalance the per-port counts:}
    \If{some ports are classified as counting\label{losingline:CLL:rebalance:start}}{
        \lFor{every port $i$}{\SendPort{i}{2 -\rndsend_i}}\label{line:CLL:rebalance:send}
        \lFor{every port $i$}{$\RecvPort{i}{2-\rndrecv_i}$\label{line:CLL:rebalance:recv}
        }%
        \If{$\Gamma(\pairing, W)$ contains a cycle $Z$ \label{line:CLL:mergeLosing:if}}{
            \tcp{Merge the circuit corresponding to $Z$ with a counting one:}
            Pick arbitrary $(i, \partner{i}), (j, \partner{j}) \in \pairing$ such that $i \in Z$ and $j \notin Z$.\;
            \SwapPorts{(i, \partner{i}), (j, \partner{j})}\;
            \label{line:CLL:mergeLosing:splice}
        }   \label{line:CLL:mergeLosing:endIF}
    }\label{losingline:CLL:rebalance:end}
    \BlankLine
   \eIf{some ports are classified as counting}{
        \Return failure\label{line:CLL:fail}
   }{%
        \Return success\label{line:CLL:success}
    }
\end{program}

\begin{program}[H]\caption{\CGLName()}\label[program]{alg:cgl}
    Let $(\partner{i_\cw}, i_\cw) \in \pairing$ be the lexicographically smallest pair \tcp*{$i_\cw$ is an outgoing CW port}%
    \BlankLine
    \For{each port pair $(\partner{i}, i) \in \pairing$ \textbf{\textup{concurrently}}, execute one OR instance \label{line:CGL:OrWitness}}{
        \lIf{$i = i_\cw$}{
            $\mathsf{out} \gets$ \OrProtocolL{$b = 0$, $\partner{i}, i$}\label{line:CGL:OrWitness:act-leader}
        }
        \lIf{$i \neq i_\cw$}{
            $\mathsf{out} \gets$ \OrProtocol{$b = 0$, $\partner{i}, i$}\label{line:CGL:OrWitness:act-nonleader}
        }
    }
    \BlankLine
    \KwJoin all concurrent branches\;\label{line:CGL:join}
    \BlankLine
    \eIf{$\mathsf{out} = 0$ for all pairs\label{line:CGL:ORifOutput}}{
        \Return success\label{line:CGL:success}
    }{
        \Return failure\label{line:CGL:fail}
    }
\end{program}

\begin{program}[H]\caption{\SyncRelayName()}\label[program]{alg:relay}
\BlankLine
        set $\rndsend_i$ and $\rndrecv_i$ to $0$ for all $i \in [\deg(u)]$\label{line:relay:resetRoundCounters}\;
        \BlankLine
        \For{each port pair $(i, \partner{i}) \in \pairing$ \textbf{\textup{concurrently}}}{
            Forward two pulses.\label{line:relay:relayFirstTwo}\; %
            \Case{$\rndsend_i = \rndsend_{\partner{i}}=1$\label{line:relay:case-counting}}{
                Classify the pair $(i,\partner{i})$ as \emph{counting}.\;
                $i_\cw \gets i$;
                $b \gets 0$\label{line:relay:case-counting:b0}\;

            } \label{line:relay:case-counting:end}
            \BlankLine
            \Case{$\{\rndsend_i,\rndsend_{\partner{i}}\}=\{0,2\}$\label{line:relay:case-non-counting}}{
                Classify $(i,\partner{i})$ as \emph{non-counting}.\;
                \BlankLine
                Let $i_\cw \in  \{i, \partner{i}\}$ be the port with $\rndsend_{i_\cw} = 2$, designated as the outgoing CW port.\label{line:relay:set_i_star_noncounting}\;%
                \KwWaitUntil{at least one pulse is waiting at $i$ or $\partner{i}$; let $i'$ be the port that the wait selected.}\;\label{line:relay:wait}
                \If{$i' = \partner{i_\cw}$ and some port pair is unclassified or classified counting\label{line:relay:CW}}{
                    $b \gets 1$%
                }\Else(\tcp*[f]{\label{line:relay:CCW}$i' = i_\cw$ \KwOr all pairs are classified as \emph{non-counting}}){
                    $b \gets 0$\label{line:relay:twoEvents:CCW}
                }
            } \label{line:relay:case-non-counting:end}
            $\mathsf{out} \gets$ \OrProtocol{$b,\partner{i_\cw}, i_\cw$}\;\label{line:relay:OrProtocol}
        }
        \BlankLine
        \KwJoin all concurrent branches.
        \label{line:relay:join}%
        \BlankLine
        \If{$\mathsf{out}=\outw$ for some pair $(i, \partner{i})$ \KwAnd some pair $(j,\partner{j})$ is classified as counting}{
            \SwapPorts{(i, \partner{i}), (j, \partner{j})} \label{line:relay:splice}
        }
        \BlankLine
        \eIf{$\mathsf{out} = 0$ for all pairs}{
            \Return termination detected\label{line:relay:term}
        }{
            \Return no termination detected\label{line:relay:noterm}
        }
\end{program}
\clearpage

\definecolor{gold}{rgb}{0.85, 0.65, 0.13}

\newcommand{\PP}{{\ensuremath{\mathcal{P}}}}
\newcommand{\LL}{{\ensuremath{\mathcal{L}}}}

\section{Analysis}
\label{sec:analysis}

In this section, we analyze our algorithm (\Cref{alg:main}) and prove \Cref{thm:upper}.

We analyze the algorithm as a composition of ``rounds''. Each such round can be seen as a  stand-alone algorithm, in which each node has exactly four pulse interactions at each port.
Since it satisfies the local conditions of \Cref{thm:local-conditions}, each such round algorithm is composable, and their composition gives the overall algorithm. This approach allows us to analyze each round in isolation.

The analysis is structured as follows.
\Cref{subsec:rounds} defines rounds and configurations.
\Cref{subsec:rounds-composition} states our main technical theorem
(\Cref{thm:vc:composable}) that proves that each round algorithm is composable and that each round makes the desired progress.
This immediately implies the correctness and pulse
complexity of \Cref{alg:main}.
The detailed proof of
\Cref{thm:vc:composable} is deferred to \Cref{sec:proofProgressThm}.

\subsection{Chunks, Rounds, and Configurations}\label{subsec:rounds}

In each round $r\geq1$, every port makes four pulse interactions, as we
show in \Cref{subsec:chunk-correctness}:
\Cref{alg:counting} sends two pulses through, and consumes two at, each
port; \CLL{} (\Cref{alg:cll}) makes four interactions at each port if it
fails, and two if it succeeds, followed by two in \CGL{}
(\Cref{alg:cgl}); in \Cref{alg:relay}, each port pair $(i,\partner{i})$ of
the node forwards two pulses and then executes its own instance of
\Cref{alg:or-witness-nl}, which makes two more interactions at each of the
pair's ports.

\paragraph{Chunks.}
We split the program of each node into four \emph{chunks}, the four subprograms
marked in \Cref{alg:main} as \initchunk, \counting, \cll, and \relay:
\begin{enumerate}
    \item \initchunk{} (Lines~\ref{line:main:init:start}--\ref{line:main:init:end}).
    This chunk sets $\pairing$ to the initial pairing and $\result$ to~$\emptyset$.
    \item \counting{} (Line~\ref{line:cnt}). This chunk executes
    \Cref{alg:counting} once.
    \item \cll{} (Lines~\ref{line:chk:start}--\ref{line:chk:end}). This chunk
    calls \CLL{} (\Cref{alg:cll}, called CLL in \Cref{sec:overview}) and,
    if \CLL{} succeeds, \CGL{} (\Cref{alg:cgl}, CGL). If both succeed, it sets
    $\result\gets\leader$ and executes \KwTerminate.
    \item \relay{} (Lines~\ref{line:relay:start}--\ref{line:relay:end}). This
    chunk calls \Cref{alg:relay} and, if termination is detected, sets
    $\result\gets\nonleader$ and executes \KwTerminate.
\end{enumerate}
A node completes a chunk when it reaches the end of the chunk or executes
\KwTerminate in it.
Each chunk takes $(\result,\pairing)$ as input and outputs their values at
completion. \initchunk{} takes the dummy input $(\emptyset,\emptyset)$,
whose second entry is a placeholder rather than a port pairing, and
sets the initial pairing. All other variables start afresh in each
chunk, including the port and port-pair classifications and the resettable
counters $\rndsend_i$ and $\rndrecv_i$ of \Cref{sec:overview}, which count its
sends and consumptions from zero.

\medskip
For an integer $k\geq0$, define the sequence of chunks
$\PP_k^0,\PP_k^1,\PP_k^2,\dots$ by
\begin{equation}\label{eq:chunks}
    \PP_k^r :=
    \begin{cases}
        \initchunk &\text{if $r = 0$,} \\
        \counting &\text{if $1\leq r\leq k$,} \\
        \cll &\text{if $r = k+1$,} \\
        \relay &\text{if $r > k+1$.}
    \end{cases}
\end{equation}
In our algorithm, a node $u$ executes the chunks
$\PP^0_{\ID{u}},\PP^1_{\ID{u}},\dots$ in this order until it executes
\KwTerminate; so it executes the \counting chunk $\ID{u}$ times and the
\relay chunk possibly several times.
In \Cref{subsec:rounds-composition} we show that our algorithm (\Cref{alg:main})
is
equivalent to a composition of composable
round algorithms, defined below, each of which is a stand-alone algorithm that determines which chunk each node executes.

\begin{definition}[Round algorithms]
For any $r\geq0$, the \emph{round-$r$ algorithm} is the distributed algorithm~$\LL^r$ in which
every node~$u$ executes the chunk $\PP^r_{\ID{u}}$.
\end{definition}

Thus, in round $r=0$, all nodes initialize. In round $r\geq1$, node $u$ is
\emph{\counting} if $\ID{u}\geq r$, \emph{\cll} if $\ID{u}=r-1$, and
\emph{\relay} if $\ID{u}<r-1$; this is its \emph{role} in the round. A node keeps its role for the whole round,
and since identifiers are unique, in any round there is at most one \cll
node. A node with role \counting
or \cll is called a \emph{non-relay} node. The resettable counters $\rndsend_i$
and $\rndrecv_i$ are the counters $\sigma_i$ and $\rho_i$ of
\Cref{sec:prelim} for the algorithm $\LL^r$.

\paragraph{Configurations.}
A \emph{configuration} records, for every node~$u$, the values
$(\result,\pairing)$ that $u$ passes from one chunk to the next: those
supplied when $u$ starts a chunk, or those held when $u$ completes it.
In a configuration, $\result$ and $\pairing$
denote the tuples $(\result[u])_{u\in V}$ and $(\pairing[u])_{u\in V}$, so
$\pairing[u]$ is the port pairing of~$u$;
inside a program, $\result$ and $\pairing$ are the variables of the executing node. Let us formalize this.
For a variable $\mathit{var}$ of node $u$, we write $\mathit{var}[u]_\top$
for its value when $u$ starts an algorithm and $\mathit{var}[u]_\bot$ for its
value when $u$ completes it; when the algorithm is a phase of a
composition, these are the values when $u$ starts and completes that phase. Omitting the node, we write $\mathit{var}_\top$ and
$\mathit{var}_\bot$ for the tuples $(\mathit{var}[u]_\top)_{u\in V}$ and
$(\mathit{var}[u]_\bot)_{u\in V}$.
For $r\geq0$,
we write $(\result_\top,\pairing_\top)$ for the input configuration of
$\LL^r$ and, when every node completes the round,
$(\result_\bot,\pairing_\bot)$ for its output configuration. In round $0$,
the input configuration gives every node the dummy input
$(\emptyset,\emptyset)$ described above.
Recall that, by \Cref{cor:decomposition}, every tuple $\pairing$ of port pairings, one
at each node, induces a circuit decomposition of $G$; we call its circuits
the \emph{circuits of}~$\pairing$.

Our analysis shows that each round $r\geq1$ turns a valid round-$r$
configuration into a valid round-$(r+1)$ configuration or a
successful configuration, both defined next.
\begin{definition}[Valid round-$r$ and successful configurations]\label{def:valid}\label{def:valid-configurations}
Let $r\geq1$. A configuration $(\result,\pairing)$, in which $\pairing[u]$ is a
port pairing of~$u$ for every node~$u$, is a \emph{valid
round-$r$ configuration} if
\begin{enumerate}
    \item every circuit of $\pairing$ contains a node that is
    non-relay in round~$r$, and
    \item $\result[u]=\emptyset$ for every node $u$.
\end{enumerate}
A \emph{successful configuration} is one in which exactly one node~$v$
holds $\result[v]=\leader$ and every other node $v'\ne v$ holds
$\result[v']=\nonleader$; we call $v$ its \emph{leader}.
\end{definition}

Every valid round-$r$ configuration has $r\leq\maxID+1$: since $|E|\geq1$,
some circuit contains a non-relay node, whose identifier is at least $r-1$.
If no node is \counting, then $\maxID<r$, so $r=\maxID+1$; the node with
identifier $\maxID$ is the unique \cll node, and validity puts it on every
circuit.

\subsection{Correctness Proof via Round Composition}
\label{subsec:rounds-composition}
We now show that \Cref{alg:main} is \emph{equivalent} to  the composition
$(\LL^0,\dots,\LL^{\maxID+1})$ of the round algorithms: in standalone executions under
the same wake-ups and deliveries, %
every node performs the
same operations and passes through the same local states, except for the
resettable counters, which no program reads before resetting them; we then
say that the two executions \emph{coincide}. Hence the correctness of \Cref{alg:main}
follows from that of the composition. Our main technical tool is
\Cref{thm:vc:composable}: for each $r$ with $1\leq r\leq\maxID+1$, $\LL^r$ is
composable on valid round-$r$ configurations and turns each of them into a
valid round-$(r+1)$ configuration or a successful configuration. Once
every node completes $\LL^{\maxID+1}$, the output is a successful
configuration. The proof of \Cref{thm:vc:composable} is given in
\Cref{sec:proofProgressThm} and analyzes each
round on its own, using the local conditions of
\Cref{thm:local-conditions} and explicit pulse counts within the round.

\smallskip

Round~$0$ is a special case: no node performs an operation on any port,
that is, no node sends or consumes a pulse or inspects an input queue,
so $\LL^0$ is composable (by \Cref{thm:local-conditions} with $d=0$). After this
round, $\result[u]=\emptyset$ and $\pairing[u]$ is the initial pairing
of~$u$, for every node~$u$. Hence the
output configuration is a valid round-$1$ configuration, as no node is
\relay in round~$1$ by~\eqref{eq:chunks}.

\begin{observation}\label{obs:lzero-valid}
    $\LL^0$ is composable and outputs a valid round-$1$ configuration.
\end{observation}

The following theorem states everything we need about a single round.
\begin{theorem}[Rounds compose and progress]\label{thm:vc:composable}
    Let $1\leq r\leq\maxID+1$. Then $\LL^r$ is composable on valid
    round-$r$ configurations. On each of them, every port makes exactly four
    pulse interactions; if some node is \counting, the output is a valid
    round-$(r+1)$ configuration, and otherwise it is a successful
    configuration.
\end{theorem}

\begin{lemma}\label{lem:key:chunking}
    Let $G$ be an Eulerian network. The composition
    $(\LL^0,\dots,\LL^{\maxID+1})$ is composable and outputs a successful
    configuration whose leader is the node with identifier~$\maxID$.
    Moreover, for $0\leq r\leq\maxID$, the algorithm $(\LL^0,\dots,\LL^r)$
    is composable and outputs a valid round-$(r+1)$ configuration.
\end{lemma}
\begin{proof}
For $s\geq0$, write $\LL^{\leq s} := (\LL^0,\dots,\LL^{s})$. We show by
induction on $r$ that $\LL^{\leq r}$ is composable and outputs a valid
round-$(r+1)$ configuration if $r\leq\maxID$, and a successful configuration if
$r=\maxID+1$. For $r=0$ this is \Cref{obs:lzero-valid}. Let
$1\leq r\leq\maxID+1$, and suppose that $\LL^{\leq r-1}$ is composable and
outputs a valid round-$r$ configuration. By \Cref{thm:vc:composable},
$\LL^r$ is composable on valid round-$r$ configurations, so
$\LL^{\leq r}=(\LL^{\leq r-1},\LL^r)$ is composable by \Cref{lem:comp-of-comp},
and by \Cref{lem:key:decrease-and-conquer} its output is that of a standalone
execution of $\LL^r$ on a valid round-$r$ configuration. If $r\leq\maxID$, the
node with identifier $\maxID$ is \counting in round $r$, so by
\Cref{thm:vc:composable} this output is a valid round-$(r+1)$ configuration.
If $r=\maxID+1$, no node is \counting, and \Cref{thm:vc:composable} gives a
successful configuration. Its leader is the \cll node of this round, the node with
identifier $r-1=\maxID$, since the only line of a chunk that sets
$\result\gets\leader$ is Line~\ref{line:main:leader}, in the \cll chunk.
\end{proof}

\begin{corollary}\label{cor:key:chunking}
    On every Eulerian network, \Cref{alg:main} is equivalent to
    $(\LL^0,\dots,\LL^{\maxID+1})$, elects the node with identifier $\maxID$,
    and is composable.
\end{corollary}
\begin{proof}
Fix a network $G$, and
consider standalone executions of \Cref{alg:main} and of $(\LL^0,\dots,\LL^{\maxID+1})$ with the same wake-ups and pulse deliveries. %
For every node $u$, the program of the composition is the
concatenation $\PP^0_{\ID u}\PP^1_{\ID u}\cdots\PP^{\maxID+1}_{\ID u}$ of
the \initchunk chunk, $\ID{u}$ copies of the \counting chunk, one copy of
the \cll chunk, and copies of the \relay chunk,
sharing $\result$ and $\pairing$; there, a node that executes
\KwTerminate completes only the current chunk. After its first line,
\Cref{alg:main} is the same concatenation followed by further copies of the
\relay chunk, and there a node that executes \KwTerminate completes
\Cref{alg:main}. So the two programs differ only after the first executed
\KwTerminate or after the chunk~$\PP^{\maxID+1}_{\ID u}$, and induction on the common wake-up
and delivery events gives the same operations and sends, and the same local
states apart from the resettable counters, until
the first execution of \KwTerminate.
A node executes \KwTerminate only immediately after setting $\result$ to
\leader or \nonleader, and no chunk after \initchunk sets $\result$ back
to~$\emptyset$. By \Cref{lem:key:chunking,lem:key:decrease-and-conquer}, in the execution
of $(\LL^0,\dots,\LL^{\maxID+1})$ every node's $\result$ is still $\emptyset$ after round $\maxID$, and in round $\maxID+1$
every node sets its $\result$ and then executes \KwTerminate. Hence the two
executions coincide until every node has executed \KwTerminate, and
\Cref{alg:main} elects the node with identifier $\maxID$ by
\Cref{lem:key:chunking}.

Likewise, for every algorithm~$\BB$, the composition
$(\text{\Cref{alg:main}},\BB)$ is equivalent, in the same sense, to
$((\LL^0,\dots,\LL^{\maxID+1}),\BB)$. By
\Cref{lem:key:chunking,lem:key:decrease-and-conquer}, in every standalone
execution of the latter, every node still has $\result=\emptyset$ after
round $\maxID$ and executes \KwTerminate in round $\maxID+1$ directly after
setting its $\result$. Hence every standalone execution of
$(\text{\Cref{alg:main}},\BB)$ coincides with the standalone execution of
$((\LL^0,\dots,\LL^{\maxID+1}),\BB)$ under the same wake-ups and deliveries; %
every node starts~$\BB$ at the same event in both, and composability of
$(\LL^0,\dots,\LL^{\maxID+1})$ yields composability of \Cref{alg:main}.
\end{proof}

The same split into rounds gives the exact pulse count.

\begin{corollary}[Pulse complexity]\label{cor:complexity}
    \Cref{alg:main} sends exactly $4|E|(\maxID+1)$ pulses.
\end{corollary}
\begin{proof}
    By \Cref{cor:key:chunking},
    \Cref{alg:main} is equivalent to the composition $(\LL^0,\dots,\LL^{\maxID+1})$, and by
    \Cref{lem:key:decrease-and-conquer}, applied repeatedly to
    $(\LL^{\leq s-1},\LL^s)$ for $s=\maxID+1,\maxID,\dots,1$ (each $\LL^{\leq s-1}$
    is composable by \Cref{lem:key:chunking}), every node performs the same
    operations in each round $r\geq1$ as in a standalone execution of $\LL^r$
    on the output of $\LL^{\leq r-1}$, a valid round-$r$ configuration
    (\Cref{lem:key:chunking}).
    Round $0$ sends nothing. By \Cref{thm:vc:composable}, in every round
    $1\leq r\leq\maxID+1$ each of the $2|E|$ ports makes four pulse interactions, and
    by condition~(1) of \Cref{thm:local-conditions}, which holds for every round
    (\Cref{lem:chunk-budget}), each node sends as many pulses as it consumes in
    the round. So each such round sends $8|E|/2=4|E|$ pulses.
    There are $\maxID+1$ such rounds, giving the claimed total.
\end{proof}

We can now complete the proof of \Cref{thm:upper}.

\begin{proof}[Proof of \Cref{thm:upper}]
 From the code, it is easy to verify that the algorithm assumes no bound on the network size or on the identifiers, and is thus uniform.
    By \Cref{cor:key:chunking,obs:comp-qt}, \Cref{alg:main} elects the node
    with identifier $\maxID$ and terminates quiescently, and by
    \Cref{cor:complexity} it sends $4|E|(\maxID+1)$ pulses.

    The second part of the statement, namely, that the leader executes \KwTerminate after every
    other node, is proven in \Cref{lem:leader-last}.
\end{proof}

\newcommand{\ALG}{\mathcal{A}}
\newcommand{\pattern}{\mathsf{pattern}}

\section{Lower Bound}
\label{sec:lowerbound}

In this section we prove a lower bound of $\Omega(|E|\log M)$ pulses for leader election in 2-edge-connected graphs with identifiers drawn from $[M]=\{1,\ldots,M\}$, generalizing the state-of-the-art lower bound of $\Omega(n\log M)$ on  rings of~\cite{FGGN26}.

Throughout this section, we will consider a specified
content-oblivious leader-election algorithm~$\ALG$ and a fixed scheduler, say, the one in which all nodes wake up at the same time, and every pulse is delivered after exactly 1 unit of time, breaking ties such that pulses sent by nodes with smaller identifiers are delivered first.
We first define the notion of a \emph{pattern}, which is a bitwise representation of the pulses delivered through a certain edge in a certain execution of~$\ALG$ under our fixed scheduler.
\begin{definition}[pulse pattern of an edge]
Fix an execution %
of an algorithm $\ALG$ on some network $G=(V,E)$.
For any $e=(u,v)\in E$, the pattern of~$e$, denoted $\pattern(e)$,  is the bitstring representing the pulses delivered on the edge $e$ in the order they were delivered. Namely, it is the bitstring where $0$ denotes a pulse delivered to~$u$ and $1$ a pulse delivered to~$v$, and the order of bits corresponds to the order in which the pulses were delivered.
\end{definition}
For a bitstring~$s$, we denote by $s[i]$ its $i$-th bit and by $|s|$ its length.

\begin{lemma}\label{lem:all-edges-different-pattern}
    Let $S,T\subseteq [M]$ and let $G_S=(V_S,E_S),G_T=(V_T,E_T)$ be 2-edge-connected graphs whose nodes possess identifiers from  $S$ and $T$, respectively.
    If $S\cap T=\emptyset$, then for any $e\in E_S$ and $e'\in E_T$,
    it holds that $\pattern(e)\ne \pattern(e')$.
\end{lemma}
The intuition for the above lemma is simple:
If two such edges exist, then we can build a new graph that contains these two sub-graphs, connected through two crossed edges and prove that in the new graph, there will be an execution of~$\AA$ that gives two leaders.
\begin{proof}
Let $S,T,G_S,G_T$ be as in the statement and assume toward contradiction that  there exist $e=(u,v)\in E_S$ and $ e'=(u',v')\in E_T$ for which the execution of~$\AA$ gives $\pattern(e)= \pattern(e')$.
Set $p=\pattern(e)=\pattern(e')$.

Take disjoint copies of $G_S$ and $G_T$, so that $V_S\cap V_T=\emptyset$.
Construct a new graph $G=(V,E)$ with $V=V_S\cup V_T$ and
$E= E_S \cup E_T \cup\{(u,v'),(u',v)\} \setminus\{(u,v),(u',v') \}$. The new edge $(u,v')$ connects at $u$ to the same port the removed $(u,v)$ was connected to, and at $v'$ to the same port the removed $(u',v')$ was connected to, and similarly for the added $(u',v)$ with ports $u'$ and $v$.
Note that $G$
is 2-edge-connected
and that the nodes of $G$ all have unique identifiers.

We now define a new scheduler and specify an execution of $\ALG$ on~$G$.
Let $t_1,\ldots, t_{k_S}$ be the delivery events of the execution of $\ALG$ on~$G_S$ in their order.\footnote{Since computation takes zero time,
all send events of a node (except for the initial ones) are triggered by delivery events at the node.
We can thus follow the sequence of delivery events to completely define the progress of the execution.}  Similarly, let
$t'_1,\ldots, t'_{k_T}$ be the delivery events of the execution of $\ALG$ on~$G_T$.
For $1\le k \le |\pattern(e)|$,
let $\delta_k$  be the index of the $k$-th delivery event on~$e$ in~$G_S$,
i.e., the one that corresponds to $\pattern(e)[k]$.
Similarly define $\delta'_k$ to be the index of the $k$-th delivery on $e'$ in $G_T$, which corresponds to $\pattern(e')[k]$.
Also define $\delta_0=\delta'_0=0$, and  $\delta_{|p|+1}=k_S+1$, $\delta'_{|p|+1}=k_T+1$.

The new scheduler still wakes up all the nodes at time 0, and then it progresses in phases $k=0,1,\ldots, |p|$. In the $k$-th phase,  its actions are as follows:
(1) schedule the events $t_{\delta_k+1},\ldots,t_{\delta_{k+1}-1}$ in order;
(2) schedule the events $t'_{\delta'_k+1},\ldots,t'_{\delta'_{k+1}-1}$ in order; and (3)
if $k<|p|$, deliver one pulse on $(u',v)$ and one pulse on $(u,v')$ in a direction that matches $\pattern(e)[k+1]=\pattern(e')[k+1]$ in lieu of $t_{\delta_{k+1}}$ and $t'_{\delta'_{k+1}}$.
We denote an execution of $\ALG$ on~$G$ with this \emph{new} scheduler by~$\ALG(G)$; we let $\ALG(G_S)$ and $\ALG(G_T)$ denote the execution of $\ALG$ on~$G_S$ and on~$G_T$, respectively, with the (old) fixed scheduler defined at the beginning of this section.

We argue that this scheduling is feasible; i.e., the above events can be executed in the given order. Namely, whenever a delivery event is scheduled to happen at some port of some node, then indeed a pulse is available on the respective link such that the event can materialize.
To that end, we prove the following lemma.
\begin{lemma}\label{lem:inductionsamestates}
    After each event $\tilde t = t_i$ in the execution~$\ALG(G)$, the state of all nodes $w\in V_S$ is identical to their state after $t_i$ in the execution~$\ALG(G_S)$.
    Similarly, after each event $\tilde t=t'_i$ in the execution of $\ALG$ on~$G$,
    the state of all nodes $w'\in V_T$ is identical to their state after $t'_i$ in the execution~$\ALG(G_T)$.
\end{lemma}
We clarify that the state of a node includes its entire view: identifier, number of ports, number of pulses delivered (and sent) on each port,
and their order.
\begin{proof}
    We prove the lemma by induction on the events of the new scheduler, $\tilde t_1,\ldots, \tilde t_{k_S+k_T}$ where for each $i$, either $\tilde t_i\in \{t_1,\ldots,t_{k_S}\}\cup\{t'_1,\ldots,t'_{k_T}\}\setminus\{t_{\delta_1},\ldots,t_{\delta_{|p|}},t'_{\delta'_1},\ldots,t'_{\delta'_{|p|}}\}$, or $\tilde t_i$ is a pulse delivery in step~(3) in lieu of some $t_{\delta_j}$ or $t'_{\delta'_j}$.

    For the base case, the claim holds vacuously at the onset of the computation. Further, consider the view of all nodes immediately before $\tilde t_1$. Since the initial states depend only on a node's identifier and degree, which are unchanged from $G_S$ and $G_T$ to~$G$, all nodes send exactly the same number of pulses on the same ports in~$G$ as they would in~$G_S$ and~$G_T$; thus, the claim holds at this time point.

    For the induction step, assume that after the delivery of $\tilde t_1,\ldots, \tilde t_{i-1}$ (for $i-1\ge 0$), the statement holds and consider the event $\tilde t_i$.
    Three cases are possible:
    \textbf{Case 1:} Event $\tilde t_i$ belongs to step~(1) of  phase~$k$, i.e., it is a pulse delivered to a node in $V_S$ from a link which is neither $(u,v')$ nor $(u',v)$.
    Then, both the sender and the destination of this pulse belong to $V_S$ and are in the same state %
    as in~$\ALG(G_S)$, by induction. This means that in both executions, the sender has sent the same number of pulses so far, and the same number of pulses has been delivered to the destination on that edge; so a delivery event in $\ALG(G_S)$ implies the availability of a pulse on that link, which means that $\tilde t_i$ is a feasible event in $\ALG(G)$. Further, in both executions a new pulse is delivered at the same port of the destination, hence its state in both executions remains the same.
    \textbf{Case 2:} Event~$\tilde t_i$ belongs to step~(2) of  phase~$k$. The proof is analogous to that of Case 1; we just replace $S$ by $T$ and $t$ by $t'$.

    \textbf{Case 3:} Event $\tilde t_i$ belongs to step~(3) of phase $k$.
    Note that in step~(3) always two pulses are delivered: one in  $(u,v')$ and one in $(u',v)$ and both are in the same direction dictated by $\pattern(e)[k+1]=\pattern(e')[k+1]$.
    Consider the states of the nodes just before starting step~(3).
    By induction,
    all the nodes in $V_S$ in~$\ALG(G)$ have the same states they have in $\ALG(G_S)$ at the time after the event $t_{\delta_{k+1}-1}$, and
    all the nodes in $V_T$ in~$\ALG(G)$ have the same state as in $\ALG(G_T)$ after the event $t'_{\delta'_{k+1}-1}$.
    Now, in both $\ALG(G_S)$ and $\ALG(G_T)$ the next event is the delivery of a pulse on $e$ and $e'$ in the same direction---to be concrete, say, $u\to v$ and $u' \to v'$.
    This means that a pulse from $u$ is available on $(u,v')$ in~$\ALG(G)$ since the delivery events at~$v'$ in~$G$ are exactly those at~$v$ in $\ALG(G_S)$ according to $\pattern(e)=\pattern(e')$. %
    Similarly, a pulse from $u'$ is available on $(u',v)$ in~$\ALG(G)$.
    Thus, the two events defined in step~$(3)$ of phase~$k$ of the new scheduler can and do indeed occur.
    Finally, since $v$ and $v'$ have the same state in $\ALG(G)$ and $\ALG(G_S)$ or $\ALG(G_T)$, respectively, by the induction hypothesis, the delivery of a pulse at the port associated with $(u,v)$ in~$G_S$ and with $(u',v')$ in~$G_T$ transitions~$v$ and $v'$ in~$\ALG(G)$ to the exact same state as in the respective isolated scenarios, also maintaining the statement for this event. This completes the proof of~\cref{lem:inductionsamestates}.
\end{proof}

We can now conclude the proof of \cref{lem:all-edges-different-pattern}. The new scheduler is feasible, and the state of each node in $G$ is identical to its state in the respective $\ALG(G_S)$ or $\ALG(G_T)$ at any time (i.e., after the same sequence of events).
Hence, at the end of $\ALG(G)$ \emph{two} nodes are elected as leaders, one in $V_S$ and one in $V_T$, corresponding to the outputs of $\ALG$ on the isolated $G_S$ and~$G_T$, respectively.
\end{proof}
\Cref{lem:all-edges-different-pattern} leads to our claimed lower bound in essentially the following way: different graphs must yield different patterns, which thus lower-bounds the length of possible patterns in different graphs, and by doing so, lower-bounds the pulse complexity.

\begin{theorem}
Fix a 2-edge-connected network $G=(V,E)$. Any content-oblivious leader election algorithm sends $\Omega(|E|\log M)$ pulses on~$G$ in the worst case over identifier assignments from $[M]$ and schedulers.
\end{theorem}
\begin{proof}
    Let $n=|V|$ and fix a sufficiently large $M$.
    Let $\mathcal{A}$ be an optimal content-oblivious leader-election algorithm, and fix an arbitrary scheduler.

    For any $S\subseteq [M]$ of size $n$, let $G_S=(V_S,E_S)$ be the network~$G$ where the nodes are assigned exactly the identifiers in~$S$. (Fix an arbitrary such assignment for each~$S$.)
    Let~$e_S$ be the edge on which $\mathcal{A}(G_S)$~communicates the least, and let $m_S=|\pattern(e_S)|$ be the number of pulses crossing~$e_S$ throughout the execution of~$\mathcal{A}$.
    Let $m=\max_S m_S$. Note that if $m=\Omega(\log M)$ we are done, as $\mathcal{A}$ sends at least $|E|m=\Omega(|E|\log M)$ pulses in that~$G_S$.
    Thus, we assume toward contradiction that $m=o(\log M)$.

    Now construct a new graph with $\binom{M}{n}$ nodes: one node for each set $S\subseteq [M]$ of size~$|S|=n$.
    We identify  nodes with the respective sets and connect the node $S$ with the node~$S'$ if and only if $S\cap S'= \emptyset$. This graph is known as the Kneser graph $\text{KG}(M,n)$ \cite{Kneser56}.
    Label each node in this graph with $\pattern(e_S)$.
    \Cref{lem:all-edges-different-pattern} implies that any two neighbors in $\text{KG}(M,n)$ must have different labels. Hence, the labels $\pattern(e_S)$ form a valid coloring of $\text{KG}(M,n)$.

    It is known that the chromatic number of $\text{KG}(M,n)$ is $\chi=M - 2n +2$
    \cite{LOVASZ78}.
    Hence, the number of different patterns across all possible $e_S$ is at least $M - 2n +2$.
    Furthermore, for any $S$, we have that $|\pattern(e_S)|=m_S\le m$.
    Moreover, there are exactly $2^{m+1}-1$ possible bitstrings of length at most~$m$.
    Since any two neighboring labels must be different, we have
    \[
    2^{m+1}-1 \ge M-2n+2\text{,}
    \]
    which implies that  $m+1 \ge \log (M -2n+2)$.
    Since $n$ is fixed for~$G$ yet $M$ is our asymptotic parameter,
    we have
    $m=\Omega(\log M)$, reaching the desired contradiction.
\end{proof}

\section*{AI Disclosure}

We used various AI tools (incl.\ Anthropic and OpenAI models) to assist with several tasks in completing this manuscript, including English correction and rephrasing, as well as proof verification and improvement. AI tools drew some of the illustrative figures in this manuscript.
AI tools also produced a Python code implementation of the proposed algorithm based on the suggested pseudo-code, which helped verify its correctness and highlighted several issues in preliminary versions of the algorithm.
The authors verified the correctness and originality of all content, including references.

\phantomsection
\addcontentsline{toc}{section}{References} %

\bibliographystyle{alphabbrv-doi}
\bibliography{network}

\appendix
\section{Deferred Proofs from \texorpdfstring{\Cref{sec:composability}}{Section \ref{sec:composability}}}
\label{app:composition-proofs}
This appendix proves \Cref{lem:key:decrease-and-conquer,lem:comp-of-comp}
of \Cref{sec:composability}, which we restate for convenience.

\lemphasesalone*
\begin{proof}
Deleting a phase removes its sends and the deliveries of those pulses.
The remaining sends and deliveries retain their relative order on each
channel, so the FIFO property and phase labels are preserved.

To obtain $S_\AA$, keep the wake-ups and the deliveries of $\AA$-pulses of
$S$ in their order. By induction over the events of~$S$, after each
retained event every node has the same local state in its program of~$\AA$
(its \emph{$\AA$-state}), the same queued $\AA$-pulses at each port, and
the same $\AA$-sends in both executions; a node's $\AA$-state is frozen
once it completes that phase, and, by \Cref{def:composability}(1), no node
consumes an $\AA$-pulse while it executes~$\BB$. Twice below, we use that deleting pulses that
a queue test does not observe cannot make an unsuccessful test succeed and
leaves a successful one succeeding at the same port. A deleted event, a
$\BB$-delivery, does not let a blocked branch of~$\AA$ resume: a consumption
made possible by this delivery would observe the delivered pulse, and so
would a queue test made successful by it. A test that does not observe
that pulse would already have succeeded before the delivery. Both
possibilities contradict composability. At a retained event, the reacting
node has the same state and, since by composability it observes no
$\BB$-pulse, the same test results and consumptions, so determinism yields
the same operations and sends. In particular,
every retained delivery has its earlier send. As $S_\AA$ retains every
wake-up and every $\AA$-pulse delivery, it wakes every node and delivers
every sent pulse, so it is a scheduler, and $\AA$
terminates with some output $J$.

To obtain $S_\BB$, keep the deliveries of $\BB$-pulses and replace the entry
of each node into $\BB$ by a wake-up of that node, keeping the order of these
events in~$S$.
A $\BB$-pulse delivered before this wake-up is queued at the sleeping node, as
it was queued before the phase boundary under $S$. Since the execution
under~$S_\AA$ terminates quiescently (\Cref{obs:comp-qt}), every $\AA$-pulse is
consumed before its destination enters~$\BB$, in~$S$ too, so a node enters
$\BB$ with only $\BB$-pulses queued. If each node starts with its part
of~$J$, the same induction reproduces its $\BB$-state and its queued
$\BB$-pulses, and hence the results of its queue tests,
its operations, and its sends. As before, every retained delivery has its
earlier send. Every node enters~$\BB$, since the execution under~$S_\AA$ terminates, so
$S_\BB$ retains all wake-ups and every $\BB$-pulse delivery and is
therefore a scheduler.
\end{proof}

\lemcompofcomp*
\begin{proof}
Fix an input in~$\mathcal I$ and an algorithm~$\CC$. An execution of
$((\AA,\BB),\CC)$ is an execution of $(\AA,(\BB,\CC))$ with the same phase
boundaries, since a node completes $(\AA,\BB)$ exactly when it
completes~$\BB$. Composability of~$\AA$ separates its pulses from those of
$(\BB,\CC)$. By the first claim of \Cref{lem:key:decrease-and-conquer}, which
does not require $(\BB,\CC)$ to terminate, there are corresponding standalone
executions of~$\AA$, with output in~$\mathcal J$, and of $(\BB,\CC)$ on that
output. Removing~$\AA$ preserves the $\BB$- and $\CC$-pulse labels.
In the standalone execution of $(\BB,\CC)$, composability of~$\BB$ on~$\mathcal J$ separates the
pulses of $\BB$ and~$\CC$; since this execution reproduces every node's
$(\BB,\CC)$-state and queued pulses of each phase, no node observes a pulse
across the boundary of $\BB$ and $\CC$ in the original execution either. Finally, $(\AA,\BB)$ terminates: $\AA$ terminates, and by
\Cref{lem:key:decrease-and-conquer} applied to $\AA$ and~$\BB$, every node
performs in~$\BB$ the operations of a standalone execution of~$\BB$ on an
input in~$\mathcal J$, on which $\BB$ terminates.
\end{proof}

\section{Deferred Examples}
\label{app:examples}

\subsection{Necessity of the Local Conditions}
\label{app:counterexamples}\label{app:ConditionNecessity}

The two examples below are the ones referred to after \Cref{thm:local-conditions}.
Each algorithm terminates quiescently and satisfies one of
conditions~(2) and~(3) for any arbitrary pattern of pulse deliveries.
The other condition holds in every standalone execution but fails for other
deliveries, and the algorithm is not composable.
In both examples, two nodes $u$ and~$v$ are joined by two parallel edges.

\begin{example}[Necessity of Condition~(3)]\label{ex:cond1}
Let $d=3$. Node $v$ consumes one pulse and then sends two on the first edge,
and consumes two and then sends one on the second, in two concurrent
branches. Node $u$ sends one pulse on the first edge and two on the second,
consumes one on the second and then one on the first, and tests whether two
pulses are waiting on the first edge. Whatever the outcome of the test, it then
consumes one more pulse there and completes. Condition~(2) holds for any arbitrary pattern of pulse deliveries,
the test is unsuccessful in every standalone execution, and the algorithm
terminates quiescently. However, after $v$ completes, a following algorithm
can send a pulse on the first edge and make the test succeed. The test then
observes a pulse of the following algorithm, which violates
\Cref{def:composability}(2). With these deliveries, $u$ consumes only one of the two observed pulses, so
condition~(3) fails.
\end{example}

\begin{example}[Necessity of Condition~(2)]\label{ex:cond2}
Let $d=4$. On each edge, node $v$ consumes two pulses and then sends two.
Node $u$ sends two on each edge, consumes one on the first, then waits until
two pulses are waiting on one of the edges and consumes them at the port that
the wait selected, and finally consumes one more on the first. Every observed
pulse is consumed. In every standalone execution, the wait selects the second
edge and each port terminates at four pulse interactions. But a pulse sent on
the first edge by a following algorithm can make the wait select the first
edge instead. The wait then observes a pulse of the following algorithm, which violates
\Cref{def:composability}(2). With these deliveries, $u$'s port of the first edge goes past its
budget of four, so condition~(2) fails.
\end{example}

\subsection{Non-Concurrent Relay Causes Deadlock}
\label{app:non-concurrent-relay}
In this subsection we highlight a subtle issue that may cause deadlock
unless relay nodes let their port pairs act concurrently, and in
particular start executing the OR algorithm even before all other port
pairs are classified, i.e., before the input~$b$ to the OR algorithm is
determined.

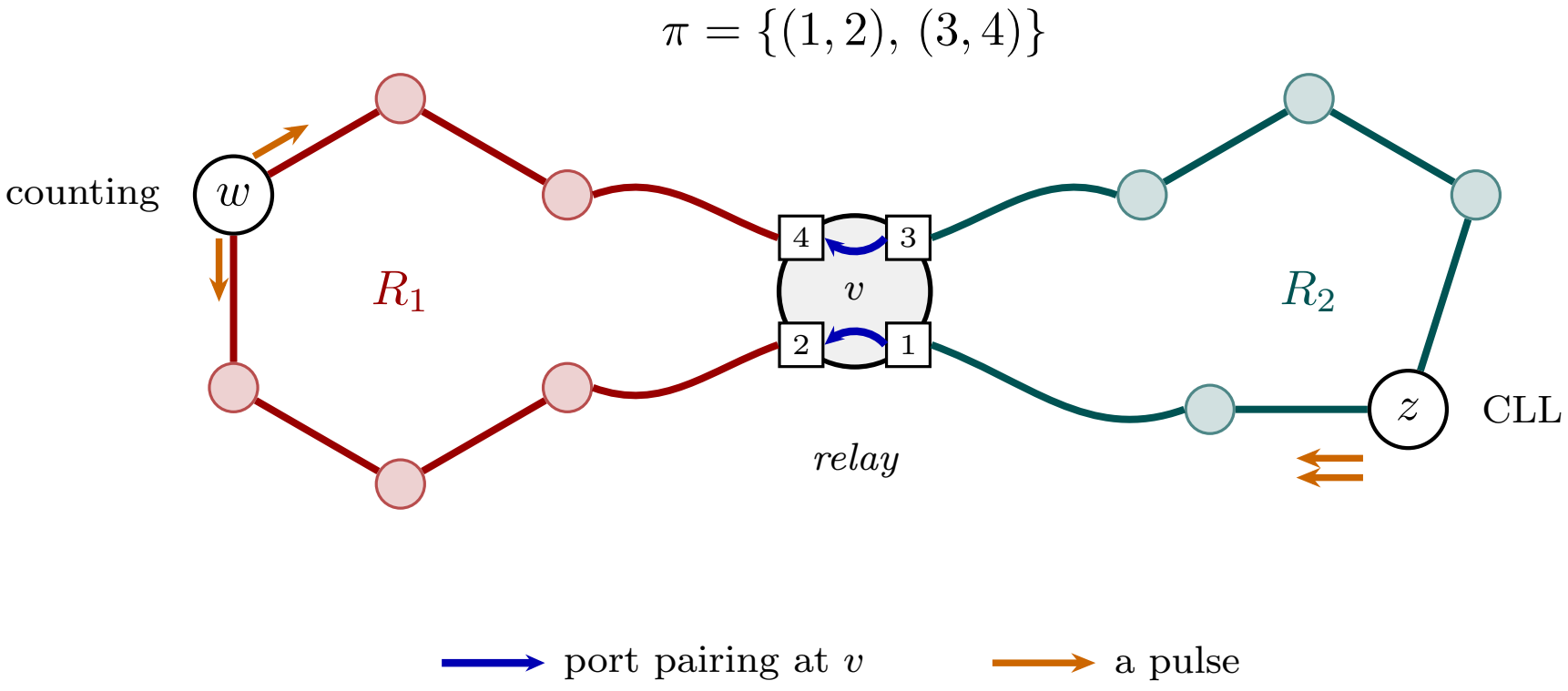
\begin{figure}[ht]
\centering
\colorlet{picolor}{blue!70!black}
\colorlet{r1color}{red!60!black}
\colorlet{r2color}{teal!65!black}
\colorlet{pulsecol}{orange!80!black}

\tikzset{
  namednode/.style  = {circle, draw=black, fill=white, line width=0.8pt,
                       minimum size=16pt, inner sep=0pt, font=\small\bfseries},
  r1anon/.style     = {circle, draw=r1color!70, fill=r1color!18, line width=0.6pt,
                       minimum size=10pt, inner sep=0pt},
  r2anon/.style     = {circle, draw=r2color!70, fill=r2color!18, line width=0.6pt,
                       minimum size=10pt, inner sep=0pt},
  vcirc/.style      = {circle, draw=black, fill=gray!12, line width=1pt,
                       minimum size=1.1cm},
  portbox/.style    = {rectangle, draw=black, fill=white, line width=0.6pt,
                       minimum size=9pt, inner sep=0pt, font=\tiny\bfseries},
  pairarc/.style    = {line width=1.6pt, draw=picolor,
                       -{Stealth[length=4pt,width=3.5pt]}},
  r1edge/.style     = {line width=1.5pt, draw=r1color},
  r2edge/.style     = {line width=1.5pt, draw=r2color},
  pulsearrow/.style = {line width=1.4pt, draw=pulsecol,
                       -{Stealth[length=5pt,width=4pt]}},
}

\pgfdeclarelayer{background}
\pgfsetlayers{background,main}

\begin{tikzpicture}[>=Stealth]

\def\vR{0.55}

\begin{pgfonlayer}{background}
  \node[vcirc] (vcirc) at (0,0) {};
\end{pgfonlayer}
\node[font=\scriptsize\bfseries] at (0,0) {$v$};
\node[font=\scriptsize\itshape, below=0.4cm of vcirc] {relay};

\node[portbox] (p4) at ({-\vR*0.707}, { \vR*0.707}) {$4$};
\node[portbox] (p3) at ({ \vR*0.707}, { \vR*0.707}) {$3$};
\node[portbox] (p2) at ({-\vR*0.707}, {-\vR*0.707}) {$2$};
\node[portbox] (p1) at ({ \vR*0.707}, {-\vR*0.707}) {$1$};

\draw[pairarc, bend left=50]  (p3.west) to (p4.east);
\draw[pairarc, bend right=50] (p1.west) to (p2.east);

\def\Rcx{-3.3}
\def\Rr{1.4}

\node[r1anon]    (r1_30)  at ({\Rcx+\Rr*cos(30)},  {\Rr*sin(30)})  {};
\node[r1anon]    (r1_90)  at ({\Rcx+\Rr*cos(90)},  {\Rr*sin(90)})  {};
\node[namednode] (w)      at ({\Rcx+\Rr*cos(150)},  {\Rr*sin(150)}) {$w$};
\node[r1anon]    (r1_210) at ({\Rcx+\Rr*cos(210)}, {\Rr*sin(210)}) {};
\node[r1anon]    (r1_270) at ({\Rcx+\Rr*cos(270)}, {\Rr*sin(270)}) {};
\node[r1anon]    (r1_330) at ({\Rcx+\Rr*cos(330)}, {\Rr*sin(330)}) {};

\draw[r1edge] (r1_30) -- (r1_90) -- (w) -- (r1_210) -- (r1_270) -- (r1_330);
\draw[r1edge] (r1_30.east)  to[out=20,  in=160] (p4.west);
\draw[r1edge] (r1_330.east) to[out=-20, in=200] (p2.west);

\node[font=\small\bfseries, text=r1color] at (\Rcx, 0) {$R_1$};

\node[font=\scriptsize, text=black, left=3pt of w] {counting};

\def\Rcxr{3.3}

\node[r2anon]    (r2_150) at ({\Rcxr+\Rr*cos(150)}, {\Rr*sin(150)}) {};
\node[r2anon]    (r2_90)  at ({\Rcxr+\Rr*cos(90)},  {\Rr*sin(90)})  {};
\node[r2anon]    (r2_30)  at ({\Rcxr+\Rr*cos(30)},  {\Rr*sin(30)})  {};
\node[namednode] (z)      at ({\Rcxr+0.8*\Rr*cos(310)},   {0.8*\Rr*sin(310)})   {$z$};
\node[r2anon]    (r2_270) at ({\Rcxr+0.8*\Rr*cos(230)}, {0.8*
\Rr*sin(230)}) {};

\draw[r2edge] (r2_150) -- (r2_90) -- (r2_30) -- (z) -- (r2_270);
\draw[r2edge] (r2_150.west) to[out=160, in=20]  (p3.east);
\draw[r2edge] (r2_270.west) to[out=200, in=-20] (p1.east);

\node[font=\small\bfseries, text=r2color] at (\Rcxr, 0) {$R_2$};

\node[font=\scriptsize, text=black, right=3pt of z] {CLL};

\coordinate (zpos)     at ({\Rcxr+\Rr*cos(310)},   {\Rr*sin(310)});
\coordinate (r270pos) at ({\Rcxr+\Rr*cos(230)}, {\Rr*sin(230)});

\draw[pulsearrow, transform canvas={xshift=4pt,yshift=-4pt}]
  ($(zpos)!0.36!(r270pos)$) -- ($(zpos)!0.63!(r270pos)$);
\draw[pulsearrow, transform canvas={xshift=4pt,yshift=-8pt}]
  ($(zpos)!0.36!(r270pos)$) -- ($(zpos)!0.63!(r270pos)$);

\coordinate (wpos)     at ({\Rcx+\Rr*cos(150)},  {\Rr*sin(150)});
\coordinate (r190pos)  at ({\Rcx+\Rr*cos(90)},   {\Rr*sin(90)});
\coordinate (r1210pos) at ({\Rcx+\Rr*cos(210)},  {\Rr*sin(210)});

\draw[pulsearrow, transform canvas={xshift=-1pt,yshift=5pt}]
  ($(wpos)!0.15!(r190pos)$) -- ($(wpos)!0.48!(r190pos)$);

\draw[pulsearrow, transform canvas={xshift=-3pt,yshift=-3pt}]
  ($(wpos)!0.15!(r1210pos)$) -- ($(wpos)!0.48!(r1210pos)$);

\node[align=center, font=\small, above=1cm of vcirc] {$\pairing = \{(1,2),\,(3,4)\}$};

\begin{scope}[yshift=-2.7cm]
  \def\seg{0.75}
  \def\cx{-0.6}

  \draw[pairarc] (\cx-0.4-2, 0) -- ++(\seg, 0);
  \node[right, font=\scriptsize] at (\cx-0.4+\seg-2, 0)
    {port pairing at $v$};

  \draw[pulsearrow] (\cx-0.4+2, 0) -- ++(\seg, 0);
  \node[right, font=\scriptsize] at (\cx-0.4+\seg+2, 0)
    {a pulse};
\end{scope}

\end{tikzpicture}
\caption{An illustration of a deadlock scenario when relay nodes do not allow the OR algorithm to progress before the input~$b$ is determined.}
\label{fig:deadlock}
\end{figure}

Consider the graph in Figure~\ref{fig:deadlock}.
Two rings, $R_1$ and $R_2$, are incident to the node~$v$, which is a
relay node (Part~4 of \Cref{sec:overview}).
The ring~$R_1$ contains a \counting node, i.e., some node~$w$ with a
large identifier that is still executing Part~1.
The ring~$R_2$ contains only relay nodes except for a single node~$z$
that has just started CLL (Part~2).
Suppose the pairing $\pairing=\{(1,2),(3,4)\}$ at~$v$ connects the two
rings, so that the decomposition has a single circuit through~$v$.
Specifically, ports~1 and~3 connect to~$R_2$ and ports~2 and~4 to~$R_1$.

We now trace how the algorithm progresses.
The node~$z$ in~$R_2$ begins port probing and sends two pulses; these are
forwarded until they reach the relay node~$v$ at port~1.
At this point, $v$ classifies the pair $(1,2)$ as non-counting.
It must therefore execute the OR algorithm with input~$b$ determined by
the classification of pair~$(3,4)$, which is yet unclassified.
So $v$ stalls until the other pair becomes classified.
Meanwhile, the counting on~$R_1$ continues: one pulse is sent toward~$v$ in
each direction, so one pulse is delivered at port~2 and one at port~4.
There are no further pulses in transit.

The system is now deadlocked.
Only a single pulse has been delivered at the ports of the pair~$(3,4)$
of~$v$, which remains unclassified, while 3 pulses have been delivered
at the ports of the pair~$(1,2)$,
but the 3rd pulse stalls waiting for the classification of pair~$(3,4)$.

Our solution is to forward the third pulse delivered at the ports of
pair~$(1,2)$, which arrives at port~2, through port~1 even though the value of~$b$ is undetermined in the OR algorithm
run by the corresponding virtual node.
The reason is that this pulse is CCW in the view of that virtual node
and can therefore be forwarded regardless of~$b$: the output is~1,
indicating a circuit with a \counting node.
Propagating this pulse to~$R_2$ will cause a reflection at the CLL
node~$z$, which triggers pulses from the other side of the ring and
allows the relay node~$v$ to successfully complete its round.

\section{Proof of Theorem~\ref{thm:vc:composable}}
\label{sec:proofProgressThm}

\subsection{Local Conditions on the Chunks}\label{subsec:chunk-correctness}

We begin the proof of \Cref{thm:vc:composable} as stated in \Cref{sec:analysis}.
By \Cref{cor:chunk-composable} below, its composability claim reduces to
showing that every node completes the round; the remaining subsections
prove this and the claims about the output.
In what follows, we use the notation and definitions first given in \Cref{sec:analysis}.

Recall from \Cref{def:port-termination} that a port has terminated if,
for any arbitrary pattern of pulse deliveries afterwards, the program performs no further
operation on it. We verify the conditions of \Cref{thm:local-conditions}
with $d=4$ on the chunks of a round $r\geq1$: \counting
(\Cref{alg:counting}), \cll (\Cref{alg:cll}, followed by \Cref{alg:cgl}
on success), and \relay (\Cref{alg:relay}), together with the instances of
\Cref{alg:or-witness-l,alg:or-witness-nl} that \cll and \relay call, their
OR instances. As the theorem requires, we consider any arbitrary pattern of pulse deliveries to
the node, in any order and at any times. These deliveries need not occur in
any standalone execution of a round algorithm. Under such deliveries, a chunk need
not complete, and the following lemma says nothing about whether it does.

\begin{lemma}[Local conditions of the chunk programs]\label{lem:chunk-budget}
    Let $r\geq1$ and let $u$ execute its chunk of $\LL^r$. For any arbitrary pattern
    of pulse deliveries to $u$'s ports, in any order and at any times, including
    before $u$ starts the chunk,
    \begin{enumerate}[itemsep=0pt]
        \item when the chunk completes,
        $\sum_i\rndsend_i=\sum_i\rndrecv_i$;
        \item %
        a port $i$ has terminated if and only if
        $\rndsend_i+\rndrecv_i=4$; and
        \item $u$ consumes every pulse that it observes, for any arbitrary pattern of
        pulse deliveries afterwards, even if there are none.
    \end{enumerate}
\end{lemma}
\begin{proof}
    We use the interaction counts in \Cref{tab:chunk-ops} to verify the
    three conditions. The \emph{probing loop} of \cll is the while loop of
    \Cref{alg:cll} (Lines~\ref{line:cll:probing:start}--\ref{line:cll:probing:end}).
    Each iteration probes an unclassified port and consumes twice at an
    unclassified port, which may be the same port. It classifies every
    port involved, so none takes part in a later iteration. The table
    then follows from the pseudocode: forwarding a pulse through a pair
    makes one interaction at each of its two ports, and
    each OR instance makes at most two interactions at each port, exactly
    two if it completes. A completed OR instance makes two sends and two
    consumptions in total. The proof of \Cref{thm:or-correct} reads these
    counts off \Cref{alg:or-witness-l,alg:or-witness-nl}; \CGL{} calls
    \Cref{alg:or-witness-l} only with input $b=0$.

    \begin{table}[ht]
    \centering\footnotesize
    \begin{tabular}{@{}>{\raggedright\arraybackslash}p{4.5cm}>{\raggedright\arraybackslash}p{9.0cm}c@{}}
    \toprule
    Chunk and port & Pulse interactions at the port, in order (S = send, C = consumption) & Total per port\\
    \midrule
    \counting, every port & S\,C\,S\,C & 4\\
    \addlinespace
    \cll, port classified \emph{counting} & S\,S\,C\,C in the iteration of the probing loop that classifies it; rebalancing makes no interaction at it & 4\\
    \cll, probed port classified \emph{non-counting} & S\,S in the iteration of the probing loop that classifies it; then C\,C in rebalancing if some port is classified \emph{counting}, or else two interactions in an OR instance & $2+2$\\
    \cll, port classified \emph{non-counting} that a wait selected & C\,C in the iteration of the probing loop that classifies it; then S\,S in rebalancing if some port is classified \emph{counting}, or else two interactions in an OR instance & $2+2$\\
    \addlinespace
    \relay, each port of a pair & one S or C for each of the two pulses that the pair forwards; then two interactions in the pair's OR instance & $2+2$\\
    \addlinespace
    OR instance (\Cref{alg:or-witness-l} with input $b=0$) on the pair $(i,j)$ & at $j$: S\,S and at $i$: C\,C; or at $j$: S\,C and at $i$: S\,C & 2\\
    OR instance (\Cref{alg:or-witness-nl}), forwarding case & one S or C for each of the two pulses that it forwards & 2\\
    OR instance (\Cref{alg:or-witness-nl}), reflecting case & at $i$: C\,S and at $j$: C\,S & 2\\
    \bottomrule
    \end{tabular}
    \caption{Pulse interactions at a port of node~$u$ in a round $r\geq1$.
    ``$2+2$'' means two interactions in the listed part of the chunk and
    two more in the part that follows. The last three rows are the OR
    instances that \cll and \relay call; $(i,j)$ is the pair of the
    instance, with $j$ its outgoing CW port.}
    \label{tab:chunk-ops}
    \end{table}

    \emph{Condition (1): sends and consumptions balance at completion.}
    In \counting{}, each port finishes with two sends and two consumptions.
    The same holds in \cll{} when some port is classified \emph{counting},
    because of rebalancing. Otherwise, each iteration of the probing loop
    and each subsequent OR instance makes two sends and two consumptions
    at the node. In \relay{}, forwarding a pulse makes one of each, and each
    OR instance makes two of each. In every case, the totals at the node
    are equal.

    \emph{Condition (2): a port terminates exactly at four interactions.}
    The table gives at most four interactions per port, for any arbitrary pattern of
    pulse deliveries, and exactly four when the chunk completes. We must also
    account for queue inspections and for deliveries under which the chunk
    does not complete.

    Suppose first that a port has made four interactions. It cannot send
    or consume again, by the bound just established. Nor is its queue
    inspected again. In \cll, a port that reaches four interactions in
    the probing loop is classified \emph{counting}. Later waits inspect
    only unclassified ports, rebalancing does nothing at this port, and
    no OR instance runs. If the port reaches four during rebalancing,
    there is no later operation on it. In \counting{} and in each
    OR instance, the last interaction at a port is also the last operation
    on it. Other concurrent branches use disjoint ports; joins,
    classifications, and splices perform no port operations. Thus the
    port has terminated.

    Conversely, suppose that a port has made fewer than four interactions.
    It suffices to find later deliveries under which the chunk completes:
    the port must then make another interaction to reach four. These
    deliveries need not occur in a standalone execution, so we may supply
    pulses whenever a branch waits for them. Pulses that are already
    waiting do not matter: the argument below holds whichever port each
    wait or consumption at several ports selects.

    With these deliveries, the probing loop ends because each iteration
    classifies at least one new port. The local computation that follows
    also ends: the orienting loop visits finitely many cycles, and each
    splice of the merging loop reduces the number of cycles of
    $\Gamma(\pairing,W)$, as in \Cref{lem:merge_invariant}. If rebalancing
    is needed, a port classified \emph{counting} has no incident arc in
    $W$, so its matching edge lies on no cycle. This provides a pair
    outside the cycle for Line~\ref{line:CLL:mergeLosing:splice} of
    \Cref{alg:cll} whenever that line is reached. All remaining communication consists of
    finitely many sends, waits, and consumptions; after the branches
    complete, their joins return. Hence the chunk completes under these
    deliveries, and the port has not yet terminated.

    \emph{Condition (3): every observed pulse is consumed.}
    We only need to consider pulses that are observed by successful queue tests,
    which occur in three kinds of wait.

    \begin{itemize}[itemsep=2pt,topsep=3pt]
        \item In the probing loop, the wait observes the first two pulses
        at the selected port, and Line~\ref{line:cll:prob-recv} of
        \Cref{alg:cll} consumes them.
        \item In an OR instance, the wait observes the first pulse queued
        at the selected port of its pair. The instance consumes this pulse
        next, either directly or by forwarding it.
        \item In \relay, the wait of Line~\ref{line:relay:wait} of
        \Cref{alg:relay} precedes the wait of the pair's OR instance.
        No pulse is consumed at the pair between these waits. %
        Both waits therefore observe the same pulse, which the OR instance consumes.
    \end{itemize}
\end{proof}

\begin{corollary}\label{cor:chunk-composable}
    Let $r\geq1$ and let $\mathcal I$ be a class of valid round-$r$
    configurations. If $\LL^r$ terminates on every input in $\mathcal I$,
    then $\LL^r$ is composable on $\mathcal I$, and every port makes exactly
    four pulse interactions.
\end{corollary}
\begin{proof}
    \Cref{lem:chunk-budget} verifies the conditions of
    \Cref{thm:local-conditions} with $d=4$. When a node completes the round,
    every port has terminated, so by \Cref{lem:chunk-budget} it has made
    four interactions.
\end{proof}
\subsection{Relay Trails}\label{subsec:splices}\label{subsec:counting-rounds}

Throughout the remainder of this section, we fix $r\geq1$ and a valid round-$r$
configuration~$I$, and we analyze an arbitrary standalone execution of
$\LL^r$ on input~$I$. The roles stay fixed throughout the round. The relay
trails and successors defined below refer to the pairing $\pairing_\top$ of
the input configuration~$I$, even after the algorithm changes a pairing.

By \Cref{cor:chunk-composable}, it suffices to show that every node
completes the round and that the output is as claimed.
\Cref{subsec:splices} introduces relay trails, which carry the pulses
between non-relay nodes, and shows when a trail acts as an edge.
\Cref{subsec:cll-rounds} shows that the probing loop of \CLL{} at the \cll
node ends, what its classifications mean, and which circuits \CLL{} orients
and merges.
The remaining subsections treat rounds without a local leader
(\Cref{sec:llfree}; local leaders are defined in \Cref{subsec:cll-rounds}) and rounds whose \cll node is a local leader
(\Cref{sec:ll}), without a \counting node (\Cref{sec:ll_gl}) or with one
(\Cref{sec:ll_not_gl}); a round without \counting nodes always has a local
leader. \Cref{subsec:main-proof} combines them.

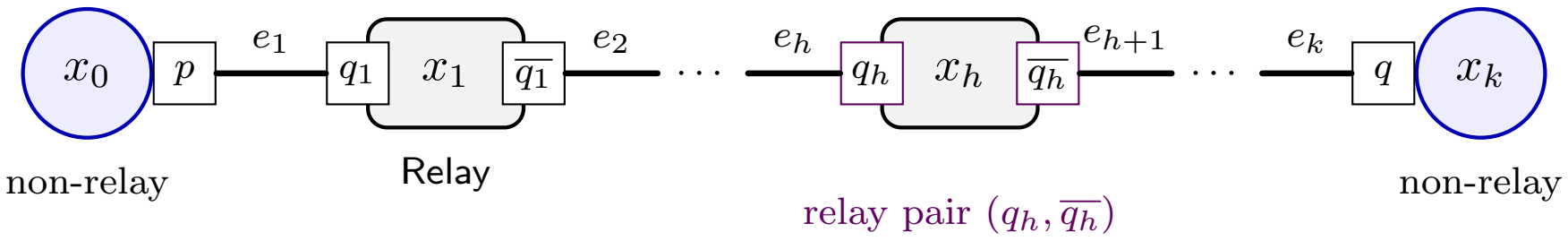
\begin{figure}[ht]
\centering
\begin{tikzpicture}[
  >=Stealth,
  line cap=round,
  nonrelay/.style={circle, draw=blue!70!black, fill=blue!7, line width=0.8pt,
    minimum size=0.95cm, font=\small},
  relay/.style={rectangle, rounded corners=4pt, draw=black, fill=gray!10,
    line width=0.8pt, minimum width=1.15cm, minimum height=0.8cm, font=\small},
  port/.style={rectangle, draw=black, fill=white, minimum size=13pt,
    inner sep=1pt, font=\scriptsize},
  trail/.style={line width=1.25pt, draw=black},
  note/.style={font=\scriptsize, align=center}
]
  \node[nonrelay] (x0) at (0,0) {$x_0$};
  \node[port] (p) at (0.72,0) {$p$};

  \node[relay] (x1) at (2.65,0) {$x_1$};
  \node[port] (q1) at (2.0,0) {$q_1$};
  \node[port] (q1b) at (3.3,0) {$\partner{q_1}$};

  \node[note] (dots1) at (4.55,0) {$\cdots$};

  \node[relay] (xh) at (6.45,0) {$x_h$};
  \node[port, draw=violet!75!black] (qh) at (5.8,0) {$q_h$};
  \node[port, draw=violet!75!black] (qhb) at (7.1,0) {$\partner{q_h}$};

  \node[note] (dots2) at (8.35,0) {$\cdots$};

  \node[nonrelay] (xk) at (10.3,0) {$x_k$};
  \node[port] (q) at (9.58,0) {$q$};

  \draw[trail] (p.east) -- node[note, above] {$e_1$} (q1.west);
  \draw[trail] (q1b.east) -- node[note, above] {$e_2$} (dots1.west);
  \draw[trail] (dots1.east) -- node[note, above] {$e_h$} (qh.west);
  \draw[trail] (qhb.east) -- node[note, above] {$e_{h+1}$} (dots2.west);
  \draw[trail] (dots2.east) -- node[note, above] {$e_k$} (q.west);

  \node[note, below=2pt of x0] {non-relay};
  \node[note, below=2pt of xk] {non-relay};
  \node[note, below=2pt of x1] {\relay};
  \node[note, text=violet!75!black, below=0.35cm of xh]
    {relay pair $(q_h,\partner{q_h})$};
\end{tikzpicture}
\caption{The relay trail from a port $p$ of a non-relay node $x_0$. It
crosses the \relay nodes $x_1,\ldots,x_{k-1}$, entering $x_h$ through
$q_h$ and leaving it through its partner $\partner{q_h}$ in
$\pairing[x_h]_\top$, and stops at the first non-relay node $x_k$, at the
port~$q$. The ports $p$ and $q$ are the endpoints of the trail and are
each other's successors; the port pairs $(q_h,\partner{q_h})$ are its relay
pairs. The nodes $x_0$ and $x_k$ may coincide.}
\label{fig:relay-trail}
\end{figure}

Let $p$ be a port of a non-relay node $x_0$. Starting through $p$, follow
the circuit of $\pairing_\top$ through~$p$ until first reaching a non-relay node; the
resulting trail $(x_0,e_1,x_1,\ldots,e_k,x_k)$ is the \emph{relay trail
from~$p$}. Its first edge $e_1$ is the edge at $p$. For $1\le h<k$, the
\relay node $x_h$ is entered through a port $q_h$ and left through its
partner $\partner{q_h}$, along $e_{h+1}$. The trail reaches $x_k$ at a
port~$q$; a non-relay node is reached because the circuit returns to $x_0$. The ports $p$ and $q$ are the \emph{endpoints} of the trail; they
are distinct, but $x_0=x_k$ is possible. We call $q$ the \emph{successor} of
$p$ and $x_k$ the \emph{successor node} of $p$, and the port pairs
$(q_h,\partner{q_h})$ the \emph{relay pairs} of the trail; they lie
\emph{on} the trail. If $k=1$, the
trail is the single edge $e_1$; in particular, if there are no \relay
nodes, every relay trail is a single edge.
\Cref{fig:relay-trail} illustrates the definition. A pulse on the trail
\emph{comes from} the endpoint through which it entered the trail.

Reversing a relay trail gives the relay trail from its other endpoint,
since every inner node is a \relay node; hence successors are mutual: the
successor of $q$ is $p$.

Equivalently, up to reversal, the relay trails are the pieces obtained by
cutting every circuit of $\pairing_\top$ at the port pairs of non-relay
nodes. By validity of the input configuration $I$
(\Cref{def:valid-configurations}),
every circuit of $\pairing_\top$ contains a non-relay node. Thus every such
circuit is cut, and every
edge, hence every port pair of a \relay node, lies on exactly one relay
trail, up to reversal. A \relay node may have relay pairs on several trails, and/or several pairs on
the same trail; we treat each relay pair separately.

We say that a relay trail \emph{acts as an edge} if every pulse sent through
either endpoint is eventually delivered at the other endpoint, and
every relay pair on the trail sends only by forwarding pulses, as defined
in \Cref{sec:prelim}.
If we omit the forwarding by its relay pairs, the sends and consumptions at its
endpoints are those of a single edge.

Consider a relay pair $(i,\partner{i})$ in \Cref{alg:relay}. It forwards the
first two pulses that it consumes, each through the other port of the pair.
If one pulse was consumed at each port, the pair is classified \emph{counting};
if both were consumed at the same port, it is classified \emph{non-counting}. The
pair then acts as a virtual node of degree two and executes its own instance of
\Cref{alg:or-witness-nl}, its OR instance. This program
requires one port of the pair to be designated as outgoing CW. A
\emph{counting} pair designates $i$
(Line~\ref{line:relay:case-counting:b0} of \Cref{alg:relay}); either port
would do. A \emph{non-counting} pair designates the port through which it
forwarded both pulses.

\begin{observation}\label{obs:rly:or_relay_2}
    An instance of \Cref{alg:or-witness-nl} with input $b=0$ forwards the
    first two pulses that it consumes
    (Line~\ref{line:or_witness_nl:relay}); for a relay pair, these are its third and
    fourth pulses of the round.
\end{observation}

\begin{lemma}\label{lem:relay-trail-simulation}
    Consider a relay trail.
    \begin{enumerate}[label=(\alph*),itemsep=0pt]
        \item At every time at which at most two pulses have been sent
        through each endpoint, every send so far by a relay pair on the trail forwards a pulse
        away from the endpoint it comes from; in particular, every
        pulse delivered at an endpoint comes from the other endpoint.
        \item If each endpoint sends at most two pulses into the trail during
        the round, the trail acts as an edge. If each sends exactly two,
        every relay pair on it also forwards two pulses in each direction
        and returns \outnw{} in Line~\ref{line:relay:OrProtocol} of
        \Cref{alg:relay}.
    \end{enumerate}
\end{lemma}
\begin{proof}
    For (a), we induct over all sends by relay pairs on the trail, in time
    order. Every send by a relay pair follows a consumption, so every pulse on the trail entered
    it through an endpoint. If every earlier send by a relay pair forwarded
    a pulse, a pulse delivered at a port of a pair came from the endpoint on
    that port's side. A
    pair forwards its first two pulses unconditionally
    (Line~\ref{line:relay:relayFirstTwo} of \Cref{alg:relay}). If they came
    from opposite directions, the pair is classified \emph{counting}, and its
    OR instance has input $b=0$ whichever port it designates as outgoing CW.
    Otherwise, both came from the same endpoint, which has then sent its two
    pulses; any next pulse comes from the other endpoint and is delivered at
    the pair's outgoing CW port, and the pair sets $b=0$
    (Line~\ref{line:relay:twoEvents:CCW}).
    In both cases, by \Cref{obs:rly:or_relay_2}, the OR instance forwards
    the third and fourth pulses.

    For (b), by (a), applied at every time of the round, every relay pair
    on the trail sends only by forwarding pulses, and at most four
    pulses are delivered at each pair, since the endpoints send at most
    four pulses into the trail and each crosses a pair at most once. A pair
    forwards up to four pulses, as shown in (a), hence every pulse
    delivered to it, and each wait or consumption of its branch needs only a
    waiting pulse at a port of the pair, so, since every node eventually
    wakes up and every sent pulse is eventually delivered, the wake-ups and
    deliveries carry every pulse to the other endpoint.
    A \relay node changes its pairing only after its join, when each of its
    pairs has consumed four pulses, so every relay pair of the trail is still
    a port pair of its node while it forwards the pulses of the trail. If each
    endpoint sends exactly two pulses, these four pulses cross every relay
    pair, two in each direction. A \emph{counting} pair consumes its last two
    pulses from opposite directions, and a \emph{non-counting} pair consumes
    both CCW; in both cases its OR instance returns \outnw.
\end{proof}

In \Cref{alg:counting}, the branch of each port sends, consumes, sends,
and consumes, then completes
(Lines~\ref{line:counting:sendA}--\ref{line:counting:recvb}). Thus a port
sends at most two pulses, the second only after its first consumption.
We use this order to analyze relay trails with endpoints at \counting nodes.

\begin{lemma}\label{lem:cnt-rly-cnt}
    A relay trail joining two ports of \counting nodes acts as an edge.
    Each of its endpoints sends and consumes
    two pulses, and every relay pair on it is classified \emph{counting} and
    returns \outnw{} in Line~\ref{line:relay:OrProtocol} of \Cref{alg:relay}.
\end{lemma}
\begin{proof}
    Each endpoint sends at most two pulses by \Cref{alg:counting}, so the
    trail acts as an edge by \Cref{lem:relay-trail-simulation}(b).
    Hence the first pulse sent through each endpoint is delivered at the
    other endpoint, which causes each endpoint to send its second pulse.
    The first two pulses that a relay pair consumes did not come from
    the same endpoint: an endpoint sends its second pulse only after
    consuming the first pulse from the other endpoint, which has then
    crossed the pair. The remaining claims
    follow from \Cref{lem:relay-trail-simulation}(b). A trail
    without relay pairs is a single edge, possibly a self-loop, whose two
    ports are served by separate branches of \Cref{alg:counting}, so the same
    argument applies.
\end{proof}

\subsection{Checking Local Leadership}\label{subsec:cll-rounds}

Let $u$ be the \cll node of round $r$, that is, the node with identifier
$r-1$, if it exists; in the rest of this subsection, we assume that it
does.
By definition, the successor node of every port of $u$ is either a \counting node or  a \cll node.
As identifiers are distinct, this means that this successor node is either a \counting node or $u$ itself.
The probing loop of \CLL{} (Lines~\ref{line:cll:probing:start}--\ref{line:cll:probing:end} of
\Cref{alg:cll}) determines which of the two holds for each port. We call $u$
a \emph{local leader} if the successor node of every port of $u$ is $u$
itself.
Each iteration of the loop chooses an unclassified port~$i$ and sends two
pulses through it (Line~\ref{line:cll:probe}). We say that $u$
\emph{probes}~$i$, and we call these two pulses the \emph{probe pulses
of~$i$}. The iteration then waits until at least two pulses are waiting at
an unclassified port and consumes two pulses at the port~$j$ that the wait
selected
(Lines~\ref{line:cll:waituntil}--\ref{line:cll:prob-recv}). If $j=i$, it
classifies $i$ as \emph{counting}. Otherwise, it classifies $i$ and $j$ as
\emph{non-counting} and adds the arc $(i,j)$ to the set~$W$
(Line~\ref{line:CLL:addToW}). Hence $u$ probes each port at most once.
After the probing loop, the \emph{orienting loop}
(Lines~\ref{line:CLL:orient}--\ref{line:CLL:orient:end}) re-pairs the ports
of~$u$ on each circuit of $\pairing_\top$ whose only non-relay node is~$u$,
so that the circuit on the same edges that results follows the probe pulses
(defined before \Cref{lem:cll:local_orient_merge}); these circuits of
$\pairing_\top$ correspond to the cycles of the graph $\Gamma(\pairing,W)$
built at Line~\ref{line:CLL:Gamma} (see the proof of
\Cref{lem:cll:local_orient_merge}). The \emph{merging loop}
(Lines~\ref{line:CLL:mergeW:while}--\ref{line:CLL:mergeW:splice}) then
merges the resulting circuits into one. If some
port is classified \emph{counting}, $u$ then \emph{rebalances}: it executes
$\SendPort{i}{2-\rndsend_i}$ for every port~$i$
(Line~\ref{line:CLL:rebalance:send}), then $\RecvPort{i}{2-\rndrecv_i}$ for
every port~$i$ (Line~\ref{line:CLL:rebalance:recv}). In the same case, if
$\Gamma(\pairing,W)$, with $\pairing$ the current pairing of~$u$, still
contains a cycle~$Z$, it finally splices a port pair that is a
matching edge of~$Z$ with one that is not (Line~\ref{line:CLL:mergeLosing:splice}).
A relay trail stops at the first non-relay node it reaches, so it uses no
port pair of~$u$; hence the relay trails and successors are the same for
every tuple of pairings that agrees with $\pairing_\top$ at all nodes other
than~$u$.

While an iteration of the probing loop waits, every unclassified port of
$u$ other than the probed port and its successor has at most one pulse
waiting (\Cref{lem:cll-unprobed}). Hence the wait selects the probed port or
its successor; \Cref{lem:cll-classify} shows that the wait succeeds and that
the iteration classifies the probed port \emph{counting} exactly when its
successor node is \counting.

\begin{lemma}\label{lem:cll-unprobed}
    Before the probing loop of $u$ ends, the following hold. If a port $p$
    of $u$ whose successor node is \counting has not been probed, at most one
    pulse has been delivered at~$p$. If a port $i$ of $u$ has a port $j$ of $u$
    as its successor and $j$ has not been probed, no pulse has been delivered
    at~$i$.
\end{lemma}

\begin{proof}
    Until then, $u$ sends only probe pulses, at most two through each port,
    and each port of a \counting node sends at most two pulses
    (\Cref{alg:counting}). By
    \Cref{lem:relay-trail-simulation}(a), for every relay trail with an endpoint
    at~$u$, every pulse delivered at one endpoint was therefore sent through
    the other,
    and no pulse has been sent through a port of $u$ that $u$ has not probed. This
    gives the second claim. For the first, no pulse has been delivered at the
    successor $q$ of $p$, so the branch of $q$ in \Cref{alg:counting} has
    consumed nothing and has not reached its second send
    (Line~\ref{line:counting:sendB}).
\end{proof}

\begin{lemma}\label{lem:cll-classify}
    The probing loop
    (Lines~\ref{line:cll:probing:start}--\ref{line:cll:probing:end} of
    \Cref{alg:cll}) of~$u$ eventually ends. It classifies a port of $u$ as
    \emph{counting} if and only if the successor node of the port is
    \counting, and it does so in the iteration that probes the port. Every
    other port $i$ has a port $j$ of $u$ as its successor; the loop probes
    exactly one of $i$ and $j$. For any two ports of $u$ that are each
    other's successors, $W$ contains one arc, from the probed one to the
    unprobed one, and $W$ contains no other arc.
\end{lemma}

\begin{proof}
    We show by induction over the iterations that each iteration ends,
    classifies the probed port as \emph{counting} if its successor node is
    \counting, and otherwise classifies the probed port and its successor as
    \emph{non-counting} and adds the arc from the probed port to its
    successor to $W$. Since successors are mutual, a port whose successor
    node is \counting is then classified only when it is probed; as each
    iteration classifies at least one port and $W$ is initially empty
    (Line~\ref{line:CLL:initW}), the lemma follows.

    Consider an iteration, and assume that the earlier ones behaved as
    described. Until its wait succeeds, $u$ consumes no pulse at an
    unclassified port, and no unclassified port other than the probed one
    has been probed. So every unclassified port $k$ other than the probed
    port and its successor has at most one pulse waiting: if the successor
    node of port $k$ is \counting, by \Cref{lem:cll-unprobed}; otherwise, the
    successor of port $k$ is a port of $u$ other than the probed port, since
    successors are mutual, and $u$ has not probed it, since that would have
    classified $k$; so \Cref{lem:cll-unprobed} shows that no pulse has been
    delivered at $k$.
    Hence the wait selects the probed port or its successor. It does not
    wait forever: otherwise $u$ sends nothing more, so every port of $u$ and
    of a \counting node sends at most two pulses in total. Then every relay
    trail with an endpoint at~$u$ acts as an edge
    (\Cref{lem:relay-trail-simulation}(b)), so the pulses described below are
    delivered, and the wait succeeds.

    If the successor of the probed port $p$ is a port $q$ of a \counting
    node, both probe pulses of $p$, and no other pulse, are delivered at $q$.
    The branch of $q$ in \Cref{alg:counting} consumes the first of them
    (Line~\ref{line:counting:recvA}) and sends its second pulse
    (Line~\ref{line:counting:sendB}), and both pulses that it sends are
    delivered at $p$.
    Since $q$ is not a port of $u$, the wait of
    Line~\ref{line:cll:waituntil} selects
    $p$, and the
    iteration consumes both pulses at $p$ and classifies $p$ as
    \emph{counting}.

    Otherwise, the successor of the probed port $i$ is a port $j$ of $u$.
    It is unclassified, since an earlier iteration that classified $j$ would
    have classified $i$ as well; so $u$ has not probed $j$, and no pulse has
    been delivered at $i$ (\Cref{lem:cll-unprobed}). Both probe pulses of $i$ are delivered at $j$,
    so the wait selects $j$, and the iteration consumes them, classifies $i$
    and $j$ as \emph{non-counting}, and adds $(i,j)$ to $W$
    (Line~\ref{line:CLL:addToW}).
\end{proof}

\begin{lemma}\label{lem:cll-rly-cnt}
    Let $p$ be a port of $u$ whose successor is a port $q$ of a \counting     node.
    During the round, $p$ sends exactly its two probe pulses, and the relay
    trail from $p$ to $q$ acts as an edge. The branch of $q$ in
    \Cref{alg:counting} consumes both probe pulses of $p$ and completes, so
    $q$ sends exactly two pulses, and these are the only pulses delivered
    at~$p$.
\end{lemma}

\begin{proof}
    By \Cref{lem:cll-classify}, the iteration that probes $p$ classifies it
    as \emph{counting}, after sending two pulses through $p$ and consuming
    two at $p$; later iterations perform no operation on~$p$. Since $p$ is
    classified \emph{counting}, \CLL{} cannot return success
    (Line~\ref{line:CLL:success}), so $u$
    does not call \CGL{} in this round, and rebalancing performs no operation
    at $p$, since $2-\rndsend_p=2-\rndrecv_p=0$; so $p$
    sends exactly its two probe pulses. As $q$ sends at most two pulses
    (\Cref{alg:counting}), the trail acts as an edge and every pulse
    delivered at either endpoint was sent through the other
    (\Cref{lem:relay-trail-simulation}). So exactly the two probe pulses are
    delivered at $q$; the branch of $q$ consumes them and completes, having
    sent exactly two pulses, which are the pulses delivered at $p$.
\end{proof}

Consider a tuple of port pairings that agrees with $\pairing_\top$ at every
node other than $u$, and let $C$ be one of its circuits whose only
non-relay node is $u$. Since this tuple agrees with $\pairing_\top$ at every
\relay node, cutting $C$ at the port pairs of $u$ yields relay trails; each
of them joins two ports of $u$, exactly one of which $u$ probes
(\Cref{lem:cll-classify}). An orientation of $C$ \emph{follows the probe
pulses} if it traverses each of these trails from its probed
endpoint to its unprobed one. We say that $C$ follows the probe pulses if
one of its orientations does, and we then orient $C$ that way. Write $\pairing'$ for the tuple of port pairings that
agrees with $\pairing_\top$ at every node other than $u$ and with the
pairing of $u$ after the merging loop of \Cref{alg:cll}.

\begin{lemma}\label{lem:cll:local_orient_merge}
    After the orienting and merging loops of \Cref{alg:cll}
    (Lines~\ref{line:CLL:orient}--\ref{line:CLL:mergeW:splice}), at most one
    circuit of $\pairing'$ has $u$ as its only non-relay node; if such a
    circuit exists, it follows the probe pulses, and every port pair of $u$
    on it is (incoming CW port, outgoing CW port). Every
    other circuit of $\pairing'$ is a circuit of $\pairing_\top$. Moreover,
    $\Gamma(\pairing,W)$, with $\pairing$ the current pairing of~$u$, then
    has a cycle if and only if such a circuit exists, and the matching edges of that cycle are the port pairs of $u$
    on that circuit.
\end{lemma}
\begin{proof}
    By \Cref{lem:cll-classify}, the arcs of $W$ join exactly the ports whose
    successor is a port of $u$, each pointing from the probed port to the
    unprobed one. In the underlying multigraph of $\Gamma(\pairing,W)$
    (Line~\ref{line:CLL:Gamma}), every port has one matching edge, and an
    arc exactly when it is classified \emph{non-counting}. Hence the
    components of $\Gamma(\pairing,W)$ are paths, whose two ends are ports
    classified \emph{counting}, and cycles that alternate between matching
    edges and arcs. Before the orienting loop, the pairing of $u$ is still~$\pairing[u]_\top$, so the cycles correspond exactly to the circuits of $\pairing_\top$ whose only
    non-relay node is $u$, and the matching edges of a cycle are the port
    pairs of $u$ on that circuit.

    Consider such a cycle with arcs $(i_1,i_2),(i_3,i_4),\ldots,(i_{k-1},i_k)$,
    listed in any order. Replacing its matching edges by
    $(i_2,i_3),(i_4,i_5),\ldots,(i_k,i_1)$ turns the relay trails joining
    $i_1$ and~$i_2$, \dots, $i_{k-1}$ and~$i_k$ into one circuit that follows
    the probe pulses, and each new pair is stored as (incoming CW port,
    outgoing CW port). The merging loop then
    repeatedly splices port pairs $(i,\partner{i})$ and $(j,\partner{j})$
    of two such circuits. Since $\partner{i}$ and $\partner{j}$ are outgoing
    CW ports, by \Cref{lem:merge_invariant} each splice merges the two
    circuits into one that follows the probe pulses, stores the two pairs it
    creates, $(i,\partner{j})$ and $(j,\partner{i})$, again as (incoming CW
    port, outgoing CW port), and turns their two cycles of $\Gamma(\pairing,W)$ into
    one. So the loop ends with at most one cycle. Path components are never
    modified, and the port pairs of $u$ on a circuit with a \counting node
    are matching edges of path components, so no such circuit changes.
\end{proof}

\subsection{Rounds without a Local Leader}\label{sec:llfree}

A round has \emph{no local leader} if its \cll node $u$ is not a local
leader, that is, some port of $u$ has a \counting node as its successor node
(\emph{Case~1}), or if the round has no \cll node (\emph{Case~2}).
In Case~1, besides circuits of $\pairing_\top$ through $u$ that contain a
\counting node, $u$ may lie on circuits of $\pairing_\top$ whose only
non-relay node is~$u$.
If it does, its \CLL{}
merges them into a single circuit and then merges that circuit with a
circuit that contains a \counting node (Line~\ref{line:CLL:mergeLosing:splice}).
If, instead, every circuit of $\pairing_\top$ through $u$ has $u$ as its only
non-relay node, then
$u$ is a local leader, even if some other node is \counting; that case is
treated in \Cref{sec:ll_not_gl}.

\begin{lemma}\label{lem:rly:no-local-leader}
    If round $r$ has no local leader, then every relay pair forwards exactly
    four pulses, two in each direction, and then returns \outnw{} in
    Line~\ref{line:relay:OrProtocol} of \Cref{alg:relay}. Hence every \relay
    node $v$ completes round~$r$ with $\pairing[v]_\bot=\pairing[v]_\top$ and
    $\result[v]_\bot=\emptyset$.
\end{lemma}
\begin{proof}
    Fix a relay pair, and let $p$ and $q$ be the endpoints of the relay
    trail on which this pair lies.
    By \Cref{lem:relay-trail-simulation}(b), it suffices to show that
    each of $p$ and $q$ sends exactly two pulses into the trail. If both are
    ports of \counting nodes, this is \Cref{lem:cnt-rly-cnt}; in Case~2, this
    covers every trail.
    Otherwise, we are in Case~1, and an endpoint, say $p$, is a port of $u$.
    If $q$ is a port of a \counting node, \Cref{lem:cll-rly-cnt} applies. If
    $q$ is a port of $u$ as well, $u$ probes exactly one of $p$ and $q$
    (\Cref{lem:cll-classify}); during the probing loop, the probed port sends
    its two probe pulses and the unprobed one sends none. Since $u$ is not a local leader, some port is
    classified \emph{counting}, so $u$ rebalances and sends two pulses through
    the unprobed one of $p$ and $q$ and none through the probed one
    (Line~\ref{line:CLL:rebalance:send}); as its \CLL{} fails, $u$ does not
    call \CGL{}. At the join of \Cref{alg:relay}, no pair has returned
    \outw, so no splice is performed, and \SyncRelay{} returns ``no
    termination detected'' (Line~\ref{line:relay:noterm}).
\end{proof}

\begin{lemma}\label{lem:llfree:round}
    If round $r$ has no local leader, then every node completes $\LL^r$ and
    the output is a valid round-$(r+1)$ configuration.
\end{lemma}
\begin{proof}
    Every \relay node completes the round by \Cref{lem:rly:no-local-leader}.
    In Case~2, every relay trail joins two ports of \counting nodes, so every branch
    of \Cref{alg:counting} completes by \Cref{lem:cnt-rly-cnt}.

    In Case~1, the probing loop of $u$ ends with some port classified
    \emph{counting} (\Cref{lem:cll-classify}). So $u$ rebalances, and once
    rebalancing ends,
    its
    \CLL{}
    returns
    failure (Line~\ref{line:CLL:fail}); $u$ does not call \CGL{}.
    Rebalancing performs no operation at a port classified \emph{counting},
    which has already sent and consumed two pulses (\Cref{lem:cll-classify};
    Lines~\ref{line:cll:probe}--\ref{line:cll:prob-recv}).
    On a relay trail joining two ports of $u$, rebalancing sends two pulses through the
    endpoint at which the probe pulses were consumed. The trail acts as an edge
    (\Cref{lem:relay-trail-simulation}(b)), so these pulses are
    delivered at the probed endpoint, where the call of
    Line~\ref{line:CLL:rebalance:recv} returns.
    Every branch of \Cref{alg:counting} completes, by \Cref{lem:cll-rly-cnt}
    if its port's successor is a port of $u$, and by \Cref{lem:cnt-rly-cnt}
    otherwise. Hence every node completes the round. No node sets its $\result$:
    \counting nodes never do, $u$ does not since its \CLL{} fails, and
    \relay nodes do not by \Cref{lem:rly:no-local-leader}.

    It remains to show that every circuit of $\pairing_\bot$ contains a node
    that is \counting in round $r$, hence non-relay in round $r+1$, as its
    identifier is at least $r$.
    Only a \cll node can change its pairing, since \counting nodes never do
    and \relay nodes do not by \Cref{lem:rly:no-local-leader}. So every
    circuit of $\pairing_\bot$ that avoids the \cll node is a circuit of
    $\pairing_\top$ (in Case~2, where there is no \cll node, this is every
    circuit of $\pairing_\bot$); by validity of~$I$, such a circuit contains a non-relay node,
    which is \counting since it is not a \cll node.
    In Case~1,
    by \Cref{lem:cll:local_orient_merge}, after the merging loop at
    most one circuit $C$ of $\pairing'$ has $u$ as its only non-relay node,
    and every other circuit of $\pairing'$ through $u$ is a circuit of
    $\pairing_\top$ with a \counting node. If $C$ exists, the splice of
    Line~\ref{line:CLL:mergeLosing:splice} splices a port pair on $C$ with a
    port pair of $u$ not on $C$ (\Cref{lem:cll:local_orient_merge}); that
    pair lies on a circuit with a \counting node, so by
    \Cref{lem:merge_invariant} the splice merges the two circuits and changes
    no other.
\end{proof}

\subsection{Rounds with a Local Leader}\label{sec:ll}

In this subsection, the \cll node is a local leader; we denote it by
$\ell$. Thus every relay trail from a port of~$\ell$ ends at a port of~$\ell$, that is,
$\ell$ is the only non-relay node on any circuit of $\pairing_\top$ that
contains~$\ell$. We show that, in this case, \CLL{}
(\Cref{alg:cll}) succeeds at~$\ell$ and merges all circuits of
$\pairing_\top$ through $\ell$ into one circuit $C_\ell$, which follows the
probe pulses (Lines~\ref{line:CLL:orient}--\ref{line:CLL:mergeW:splice}).
Next,
\CGL{} (\Cref{alg:cgl}) runs an OR instance at each port pair of~$\ell$,
exactly one of them the OR initiator; with the instances of the relay pairs
on~$C_\ell$ (the $\ell$-pairs defined below), they form the OR algorithm on
this circuit. If some node is
\counting in this round, some \relay node on $C_\ell$ merges $C_\ell$ with a
circuit that contains a \counting node
(\Cref{sec:ll_not_gl});
otherwise $\ell$ is elected as the leader (\Cref{sec:ll_gl}) and every
node executes \KwTerminate.

\begin{observation}\label{obs:ll:dichotomy}
    If $\ell$ is a local leader, then every circuit of $\pairing_\top$ that
    passes through $\ell$ has $\ell$ as its only non-relay node, and every
    circuit of $\pairing_\top$ that avoids $\ell$, if any, contains a
    \counting node. Hence every relay trail
    in~$G$ joins either two ports of $\ell$ or two ports of \counting nodes.
\end{observation}
\begin{proof}
    Let $C$ be a circuit of $\pairing_\top$ through $\ell$. Since $\ell$ is a
    local leader, the relay trail from each port of $\ell$ on $C$ ends at a
    port of $\ell$, and the next trail of $C$ starts at the partner of that
    port, again at $\ell$; so $C$ meets no other non-relay node.
    Every circuit of $\pairing_\top$ that avoids $\ell$ contains a non-relay
    node by validity of~$I$ (\Cref{def:valid}), and this node is \counting, since $\ell$ is the only
    \cll node (the unique node with identifier $r-1$). So the relay trails of
    such a circuit join two ports of \counting nodes.
\end{proof}

We call relay pairs on trails joining two ports of $\ell$
\emph{$\ell$-pairs},
and relay pairs on trails joining two ports of \counting nodes \emph{outer pairs}. This division refers
to $\pairing_\top$, not to the classifications that \SyncRelay{} makes during
the execution fixed in \Cref{subsec:splices}.
\begin{lemma}[Local probing]\label{lem:ll:cll-phase}
    \CLL{} succeeds at $\ell$ and merges all circuits of $\pairing_\top$
    through $\ell$ into one circuit $C_\ell$, which follows the probe pulses
    and is oriented accordingly.
    When \CGL{} starts, every $\ell$-pair has forwarded two probe
    pulses in the CW direction of $C_\ell$ and is classified
    \emph{non-counting}, and every probe pulse has been consumed.
\end{lemma}
\begin{proof}
    No pulse enters a relay trail joining two ports of $\ell$ before $\ell$ probes
    one of its endpoints. The two probe pulses then cross every relay pair on
    the trail in the same direction
    (\Cref{lem:relay-trail-simulation}(a)), even if they first queue at \relay
    nodes that have not woken up, and are delivered and consumed at the other
    endpoint (\Cref{lem:cll-classify}). Each pair designates the port through
    which it forwarded both pulses as its outgoing CW port
    (Line~\ref{line:relay:set_i_star_noncounting}) and is classified
    \emph{non-counting}. A relay pair is classified
    (Lines~\ref{line:relay:case-counting}--\ref{line:relay:set_i_star_noncounting}
    of \Cref{alg:relay}) immediately after it forwards its second pulse, with no
    wait or consumption in between; as local computation takes no time, every
    $\ell$-pair on the trail is classified before the second probe pulse it
    forwarded is consumed at $\ell$, hence before \CGL{} starts.
    By \Cref{lem:cll-classify}, every port of $\ell$ is
    classified \emph{non-counting}, so rebalancing and the splice of
    Line~\ref{line:CLL:mergeLosing:splice} are skipped, and \CLL{}
    succeeds (Line~\ref{line:CLL:success}). As $\pairing'$ agrees with
    $\pairing_\top$ at every \relay node and every relay trail from a port
    of $\ell$ ends at a port of $\ell$, every circuit of $\pairing'$ through $\ell$ has $\ell$
    as its only non-relay node, and $\ell$, having a port, lies on one. By
    \Cref{lem:cll:local_orient_merge}, this circuit $C_\ell$ is unique, and
    every other circuit of $\pairing'$ is a circuit of $\pairing_\top$ and
    avoids $\ell$; so $C_\ell$ consists of the edges of all circuits of
    $\pairing_\top$ through $\ell$ (\Cref{obs:ll:dichotomy}). Its orientation
    follows the probe pulses, so it agrees with the outgoing CW ports
    designated by the $\ell$-pairs.
\end{proof}

We now apply the OR algorithm on oriented circuits (\Cref{cor:or-circuit})
to~$C_\ell$. The port pairs on $C_\ell$ are the port pairs of~$\ell$ and the
$\ell$-pairs. For a \relay node $v$ on $C_\ell$, let $c(v)=1$ if $v$ has an
outer pair, and $c(v)=0$ otherwise. We assign every port pair on $C_\ell$ a
\emph{logical input}: an $\ell$-pair of a \relay node~$v$ has logical input
$c(v)$, and every port pair of~$\ell$ has logical input~$0$. The input~$b$
that \Cref{alg:relay} passes to the OR instance of an $\ell$-pair can differ
from its logical input, but only when the instance does not use its input.
We call the pulses sent by the OR instances at the port pairs on $C_\ell$
\emph{OR pulses}.

\begin{lemma}[OR on $C_\ell$]\label{lem:ll:or-conditions}
    Suppose that $\ell$ is a local leader. Then $\ell$ calls \CGL{}, and from
    then on the OR instances at the port pairs of $\ell$ and at the
    $\ell$-pairs perform the operations of the OR algorithm on the oriented
    circuit $C_\ell$ with the logical inputs, where the pair
    $(\partner{i_\cw},i_\cw)$ of~$\ell$ chosen in \Cref{alg:cgl} is the OR
    initiator. Consequently, by \Cref{cor:or-circuit},
    \begin{enumerate}[label=(\alph*),itemsep=0pt]
        \item every such instance returns, after consuming every OR pulse
        sent to its ports, and the OR initiator returns last;
        \item the output bit of every such instance is the OR of the logical
        inputs; and
        \item if this OR is~$1$, exactly one such instance returns \outw,
        namely the first one with logical input~$1$ in CW order starting at
        the OR initiator.
    \end{enumerate}
\end{lemma}
\begin{proof}
By \Cref{lem:ll:cll-phase}, \CLL{} succeeds, so $\ell$ calls \CGL{}
(Line~\ref{main:call-cgl} of \Cref{alg:main}). Let $t_0$ be the time at which
\CGL{} starts. We show that every port pair on $C_\ell$ runs an OR
program with its logical input, and then verify conditions
\ref{item:r2c:clean}--\ref{item:r2c:progress} of
\Cref{lem:ring-to-circuit}, with $t_0$ as the invocation.
The claims (a)--(c) are then those of \Cref{cor:or-circuit}.

\begingroup\emergencystretch=3em\relax
We start with the OR programs and their inputs.
At time $t_0$, the concurrent loop of \CGL{} starts an OR instance at every
port pair of~$\ell$, without a preceding wait
(Line~\ref{line:CGL:OrWitness} of \Cref{alg:cgl}): the pair
$(\partner{i_\cw},i_\cw)$ runs \OrProtocolL{} and every other pair runs
\OrProtocol{}, all with input~$0$
(Lines~\ref{line:CGL:OrWitness:act-leader}--\ref{line:CGL:OrWitness:act-nonleader}).
So every port pair of~$\ell$ runs an OR program with its logical input~$0$.
\par\endgroup

Now consider an $\ell$-pair of a \relay node~$v$. By \Cref{lem:ll:cll-phase},
at time $t_0$ its branch in \Cref{alg:relay} has forwarded the two probe
pulses of its trail and has classified the pair \emph{non-counting}. No
other pulse has entered the trail, so the branch is blocked at the wait of
Line~\ref{line:relay:wait}, which consumes no pulse. Once a pulse is
waiting at a port of the pair, the branch sets~$b$ and calls \OrProtocol{}
(Lines~\ref{line:relay:CW}--\ref{line:relay:OrProtocol}), whose initial wait
(Line~\ref{line:ornl:wait} of \Cref{alg:or-witness-nl}) selects the same
port, since no delivery occurs in between. We claim that, from $t_0$ on,
the branch performs the operations of \Cref{alg:or-witness-nl}
with input $c(v)$ and returns the same value. From $t_0$ on, $v$ has a pair
that is unclassified or classified \emph{counting} exactly when $c(v)=1$:
its $\ell$-pairs are classified \emph{non-counting}
(\Cref{lem:ll:cll-phase}), whereas each of its outer pairs lies on a relay
trail joining two ports of \counting nodes and is therefore unclassified or
classified \emph{counting} (\Cref{lem:cnt-rly-cnt}). Hence, if the first
pulse waiting at the pair is CW, Line~\ref{line:relay:CW} computes
$b=c(v)$. If it is CCW, the branch sets $b=0$
(Line~\ref{line:relay:twoEvents:CCW}); but then \Cref{alg:or-witness-nl}
takes its forwarding case whatever its input
(Line~\ref{line:ornl:forwarding-case}), and its return value in this case
does not depend on the input either. This proves the claim. The
branch tests the queues of the pair twice where \Cref{alg:or-witness-nl} tests them once,
but both tests give the same result, so this does not affect the
argument.

Every one of these OR instances designates as outgoing CW port its outgoing CW
port on~$C_\ell$: the port pairs of $\ell$ are stored as (incoming CW port,
outgoing CW port) by \Cref{lem:cll:local_orient_merge}, and each $\ell$-pair
designates the port through which it forwarded the probe pulses, which
$C_\ell$ follows (\Cref{lem:ll:cll-phase}). Exactly one of them, at $\ell$, is
the OR initiator.

For condition~\ref{item:r2c:clean}, note that before $t_0$, no OR instance has performed an operation: those at $\ell$ start at
$t_0$, and those at the $\ell$-pairs are blocked at their initial wait.
Until $t_0$, $\ell$ has sent only probe pulses, the relay pairs on the trails
joining two ports of $\ell$ have only forwarded them
(\Cref{lem:relay-trail-simulation}(a)), and every probe pulse has been
consumed (\Cref{lem:ll:cll-phase}). The ports on $C_\ell$ are the ports of
$\ell$ and of the $\ell$-pairs, so at time $t_0$ no pulse is queued at a port
on $C_\ell$ or in transit to one.

For condition~\ref{item:r2c:isolation}, each OR instance runs in its own concurrent branch, with its own variables
(\Cref{sec:overview}) and on its own port pair; distinct port pairs on
$C_\ell$ share no port. From $t_0$ on, $\ell$ performs no operation outside
its OR instances, since \CGL{} only joins them and returns
(Lines~\ref{line:CGL:join}--\ref{line:CGL:fail} of \Cref{alg:cgl}). A \relay
node operates on the ports of an $\ell$-pair only in the branch of that
pair. Outer traffic stays off~$C_\ell$: every relay trail that does not
join two ports of~$\ell$ joins two ports of \counting nodes
(\Cref{obs:ll:dichotomy}) and acts as an edge (\Cref{lem:cnt-rly-cnt}), so
its pulses are sent, forwarded, and consumed only at ports on that trail,
none of which is on~$C_\ell$. Finally, $\ell$ does not change its pairing
after \CLL{}, and a \relay node changes its pairing only after its join
(Lines~\ref{line:relay:join}--\ref{line:relay:splice} of \Cref{alg:relay}),
when all its branches have completed, and it performs no operation
afterwards. So a splice neither changes the ports that an OR instance uses nor
directs a pulse onto~$C_\ell$.

For condition~\ref{item:r2c:progress}, the OR instances at $\ell$ run from $t_0$ on. The first operation of the OR instance at an $\ell$-pair stops being blocked
when a pulse is waiting at a port of the pair. As shown
above, this waiting pulse suffices for the instance to proceed: its node is awake, and the
branch resumes, sets~$b$, and calls \OrProtocol{} without needing another
wake-up or delivery. Afterwards, every OR instance is blocked only by the waits
and consumptions of its own OR program. Each node also waits for its
OR instances to finish: the joins in \CGL{} and \SyncRelay{}
(Lines~\ref{line:CGL:join} and~\ref{line:relay:join}) prevent $\ell$ and
each \relay node from completing the round before all their OR instances
have returned.
\end{proof}

\subsubsection{A Local Leader and No \counting Node}\label{sec:ll_gl}

\begin{corollary}\label{cor:ll-gl:round}
    Suppose that the \cll node $\ell$ is a local leader and no node is
    \counting. Then every node completes $\LL^r$, the output is a successful
    configuration whose leader is $\ell$, and $\ell$ completes the round
    after every other node. Moreover, every virtual node of the OR algorithm
    on $C_\ell$ returns~$0$.
\end{corollary}
\begin{proof}
    Every circuit of $\pairing_\top$ contains a non-relay node by validity
    of~$I$, and $\ell$ is the only one, so every such circuit passes
    through $\ell$ and every relay pair is an $\ell$-pair. So no \relay node
    has an outer pair, and all logical inputs are~$0$. By
    \Cref{lem:ll:or-conditions}, every virtual node returns~$0$.
    Hence \CGL{} succeeds (Line~\ref{line:CGL:success} of \Cref{alg:cgl}), and $\ell$ sets
    $\result\gets\leader$ and executes \KwTerminate
    (Lines~\ref{line:main:leader}--\ref{line:chk:end} of \Cref{alg:main}). Every \relay node joins its branches
    (Line~\ref{line:relay:join}), performs no splice, since no pair returned
    \outw, detects termination (Line~\ref{line:relay:term}), and sets
    $\result\gets\nonleader$ and executes \KwTerminate
    (Lines~\ref{line:main:nonleader}--\ref{line:relay:end} of \Cref{alg:main}).

    The OR initiator at $\ell$ returns after every other participant
    (\Cref{lem:ll:or-conditions}), hence
    after every pair of every \relay node has returned. So every \relay node
    executes \KwTerminate before $\ell$ does, and every node completes the
    round.
\end{proof}

\subsubsection{A Local Leader and a \counting Node}\label{sec:ll_not_gl}

Now suppose that the \cll node $\ell$ is a local leader and some node is
\counting. Then $C_\ell$ contains no \counting node. We show that the OR
algorithm finds a \relay node on $C_\ell$ that also has an outer pair, and
that this \relay node merges $C_\ell$ with a circuit containing a \counting node,
so that the output is a valid round-$(r+1)$ configuration.

\begin{lemma}\label{lem:ll:witness}
    Suppose that $\ell$ is a local leader and some node is \counting.
    Every OR instance on $C_\ell$ returns with output bit~$1$, after consuming
    every OR pulse sent to its ports. Exactly one $\ell$-pair returns \outw;
    call it the \emph{witness pair}.
    Every \relay node completes its chunk, \CGL{} returns failure at $\ell$,
    and no node sets its $\result$.
    Once these chunks have completed, $C_\ell$ has merged with one circuit
    of $\pairing_\top$ containing a \counting node; all other circuits of
    $\pairing_\top$ that avoid $\ell$ are unchanged.
\end{lemma}
\begin{proof}
    Some \relay node $v$ on $C_\ell$ has an outer pair, that is, $c(v)=1$.
    Otherwise every port pair
    of every node on~$C_\ell$ would lie on~$C_\ell$, so no edge would join a
    node of $C_\ell$ to a node outside it; this contradicts connectivity,
    since some \counting node lies outside $C_\ell$. Hence some logical
    input is~$1$. By \Cref{lem:ll:or-conditions}, every OR instance on
    $C_\ell$ returns after
    consuming every OR pulse sent to its ports, every output bit is~$1$, and
    exactly one instance, the witness, returns \outw. The witness has
    logical input~$1$, so it is not a port pair of~$\ell$: it is an
    $\ell$-pair at a \relay node $v^\star$ with $c(v^\star)=1$, the
    witness pair.

    At $v^\star$, every port-pair branch of \SyncRelay{} completes: the branch of an
    $\ell$-pair because its OR instance returns, as just shown, and the
    branch of an outer pair by \Cref{lem:cnt-rly-cnt}.
    So $v^\star$ joins its branches. All its outer pairs are then classified
    \emph{counting}, so the pair $(j,\partner{j})$ classified \emph{counting}
    that Line~\ref{line:relay:splice} requires exists; as the $\ell$-pairs of $v^\star$ are \emph{non-counting}, it is an
    outer pair. No pulse of the round reaches a pair of $v^\star$ again, and
    any OR pulse still in transit has already left $v^\star$, so the splice
    affects no remaining pulse of the round. The witness pair lies on
    $C_\ell$, and the chosen outer pair lies on a circuit of $\pairing_\top$
    with a \counting node (\Cref{obs:ll:dichotomy}).

    Every outer pair returns \outnw{} in Line~\ref{line:relay:OrProtocol},
    since its OR instance has input $0$ and forwards one pulse in each
    direction, and every $\ell$-pair has output bit $1$. Hence every \relay node
    joins its branches (Line~\ref{line:relay:join}),
    only $v^\star$ splices, and no \relay node detects termination
    (Line~\ref{line:relay:noterm}).
    When $v^\star$ splices, $\ell$ has completed \CLL{}, since OR pulses
    are sent only after \CGL{} starts, and no other node has changed its
    pairing; so the circuits at that moment are $C_\ell$ and the circuits
    of $\pairing_\top$ that avoid $\ell$
    (\Cref{lem:cll:local_orient_merge,lem:ll:cll-phase}), and the circuit
    of the chosen outer pair is one of the latter, as $C_\ell$ contains no
    \counting node. By \Cref{lem:merge_invariant}, the splice merges
    $C_\ell$ with this circuit and leaves all other circuits unchanged.
    No pairing changes afterwards, since \counting nodes never change
    theirs and $\ell$ changes its own only in \CLL{}; this gives the
    claim about the circuits.
    So no node sets its $\result$: \counting nodes never do, \CGL{} returns
    failure at $\ell$ (Line~\ref{line:CGL:fail}), and no \relay node detects
    termination, so neither Line~\ref{line:main:leader} nor
    Line~\ref{line:main:nonleader} of \Cref{alg:main} is executed.
\end{proof}

\begin{lemma}\label{lem:ll-not-gl:round}
    Suppose that the \cll node $\ell$ is a local leader and some node is
    \counting. Then every node completes $\LL^r$ and the output is a valid
    round-$(r+1)$ configuration.
\end{lemma}
\begin{proof}
    Every node completes the round: \CLL{} and \CGL{} return at~$\ell$ by \Cref{lem:ll:cll-phase,lem:ll:witness}, every \relay node
    completes its chunk by \Cref{lem:ll:witness}, and at every \counting node,
    each port's branch consumes its two pulses by
    \Cref{obs:ll:dichotomy,lem:cnt-rly-cnt}, so all branches complete and
    the node joins its branches in \Cref{alg:counting}.

    By \Cref{lem:ll:witness}, no node sets its $\result$, and the circuits of
    $\pairing_\bot$ are the circuits of $\pairing_\top$ that avoid $\ell$,
    except that one of them is merged with $C_\ell$. By
    \Cref{obs:ll:dichotomy}, each circuit of $\pairing_\top$ that avoids
    $\ell$ contains a \counting node in round $r$, hence non-relay in
    round $r+1$; every circuit of $\pairing_\bot$ contains the edges of such
    a circuit, and hence such a node. So the output is a valid round-$(r+1)$ configuration.
\end{proof}

\subsection{Completing the Proof}\label{subsec:main-proof}

\begin{proof}[Proof of \Cref{thm:vc:composable}]
    Fix a valid round-$r$ configuration with $1\leq r\leq\maxID+1$.

    If no node is \counting, the unique \cll node is the only non-relay
    node (\Cref{subsec:rounds}), so the successor node of each of its ports is
    itself. It is thus a local leader, $\ell$ in the notation of
    \Cref{sec:ll}, and \Cref{cor:ll-gl:round} shows that every node completes
    the round and the output is a successful configuration. If some node is
    \counting, the round has either no local leader or a local leader and a
    \counting node; then \Cref{lem:llfree:round} or \Cref{lem:ll-not-gl:round},
    respectively, shows that every node completes the round and the output is
    a valid round-$(r+1)$ configuration. Hence $\LL^r$ terminates on valid
    round-$r$ configurations, and \Cref{cor:chunk-composable} gives
    composability and four pulse interactions at every port.
\end{proof}

\subsection{Order of Termination}\label{subsec:termination-order}

The proof of \Cref{thm:upper} also needs the order in which the nodes of
\Cref{alg:main} execute \KwTerminate, which concerns the whole execution
rather than a single round.

\begin{lemma}\label{lem:leader-last}
    In every standalone execution of \Cref{alg:main} on an Eulerian network, the
    elected leader executes \KwTerminate after every other node.
\end{lemma}
\begin{proof}
    Fix a standalone execution of \Cref{alg:main}.
    By \Cref{lem:key:chunking,cor:key:chunking}, \Cref{alg:main} is
    equivalent to the composition $(\LL^0,\dots,\LL^{\maxID+1})$, the elected
    leader is the \cll node of round $\maxID+1$, and this round starts on a
    valid round-$(\maxID+1)$ configuration, which we take as the
    configuration~$I$ of this section, with $r=\maxID+1$. In this round no node is
    \counting, so every other node is a \relay node. Validity therefore puts
    the sole non-relay node, the \cll node, on every circuit of $\pairing_\top$. As in the
    proof of \Cref{thm:vc:composable}, it is a local leader~$\ell$, and its
    \CLL{} merges all these circuits into the circuit $C_\ell$ of
    \Cref{sec:ll} (\Cref{lem:ll:cll-phase}). In a
    standalone execution of $\LL^{\maxID+1}$, every virtual node of the OR algorithm
    on $C_\ell$ returns~$0$ (\Cref{cor:ll-gl:round}), and the OR initiator
    returns after every other participant (\Cref{lem:ll:or-conditions}). The
    instances perform the operations of the OR algorithm with all inputs~$0$
    (Case~1 in the proof of \Cref{thm:or-correct}). So the
    last operation of $\ell$ is the consumption of the second CW pulse at the
    incoming CW port of the OR initiator (\Cref{alg:or-witness-l}), and the
    last operation of every participant on $C_\ell$ other than the OR
    initiator, at $\ell$ or at a
    \relay node, is the send that forwards this pulse.
    In the fixed execution of \Cref{alg:main}, the chunks $\PP^s_{\ID u}$
    that different nodes execute for different~$s$ may overlap in time, but,
    by the equivalence above, every node performs the operations of a standalone execution of $\LL^{\maxID+1}$, in
    the same order (\Cref{lem:key:decrease-and-conquer} with
    $\AA=\LL^{\leq\maxID}$ and $\BB=\LL^{\maxID+1}$, which preserves each
    node's operations in each phase, in order), and these are its last operations.

    Let $x_0$ be the OR initiator and $x_1,\dots,x_k$ the other participants
    on $C_\ell$ in CW order, and let $p_h$ and $o_h$ be the incoming and the
    outgoing CW port of $x_h$; the edge at $p_h$ joins it to $o_{h-1}$
    (indices modulo $k+1$). \Cref{alg:main} terminates quiescently
    (\Cref{cor:key:chunking,obs:comp-qt}), so over the whole execution the
    number of consumptions at $p_h$ equals the number $N_h$ of sends through
    $o_{h-1}$. When the last, $N_h$-th, consumption at $p_h$ takes place,
    $N_h$ pulses have been delivered at $p_h$, so all $N_h$ sends through
    $o_{h-1}$, including the last one, have happened. For $h=0$, the last
    send of $x_k$ therefore precedes the last consumption of $\ell$. For
    $1\le h\le k$, the last send of $x_h$ follows its last consumption, at
    $p_h$, which follows the last send of $x_{h-1}$. Hence the last operation
    of every participant $x_1,\dots,x_k$ precedes the last consumption
    of~$\ell$. A \relay node joins its branches and executes \KwTerminate right
    after its last operation, with no branch blocked in between, whereas
    $\ell$ executes \KwTerminate only after its last consumption. Hence every
    \relay node executes \KwTerminate before the leader does.
\end{proof}

\section{The OR Algorithm on Oriented Rings and Circuits}
\label{app:OR-RING}

This appendix gives the OR algorithm that \Cref{sec:overview} uses as a black box.
We first state and analyze it on oriented rings (\Cref{thm:or-correct}).
Our leader-election algorithm runs it on an oriented circuit rather than on a ring; from the perspective of the virtual nodes, such a circuit looks like a ring, even though several virtual nodes may belong to the same (real) node.
\Cref{lem:ring-to-circuit} makes this precise for any algorithm on oriented rings, and \Cref{cor:or-circuit} applies it to the OR algorithm.

An \emph{oriented ring} is a connected network of $n$ nodes of degree two together with one of its two traversal directions, the CW direction.
Every node of an oriented ring has an incoming CW port and an outgoing CW port, which form its only port pair.

The OR algorithm consists of two programs.
One designated node, the \emph{OR initiator}, executes \Cref{alg:or-witness-l}, and every other node executes \Cref{alg:or-witness-nl}.
Every node, including the OR initiator, holds an input bit~$b$, and it calls its program with this bit, with its incoming CW port as~$i$ and with its outgoing CW port as~$j$.
The \emph{output} of a node is the value that its program returns, namely $0$, \outw, or \outnw; its \emph{output bit} is $0$ in the first case and $1$ in the other two.

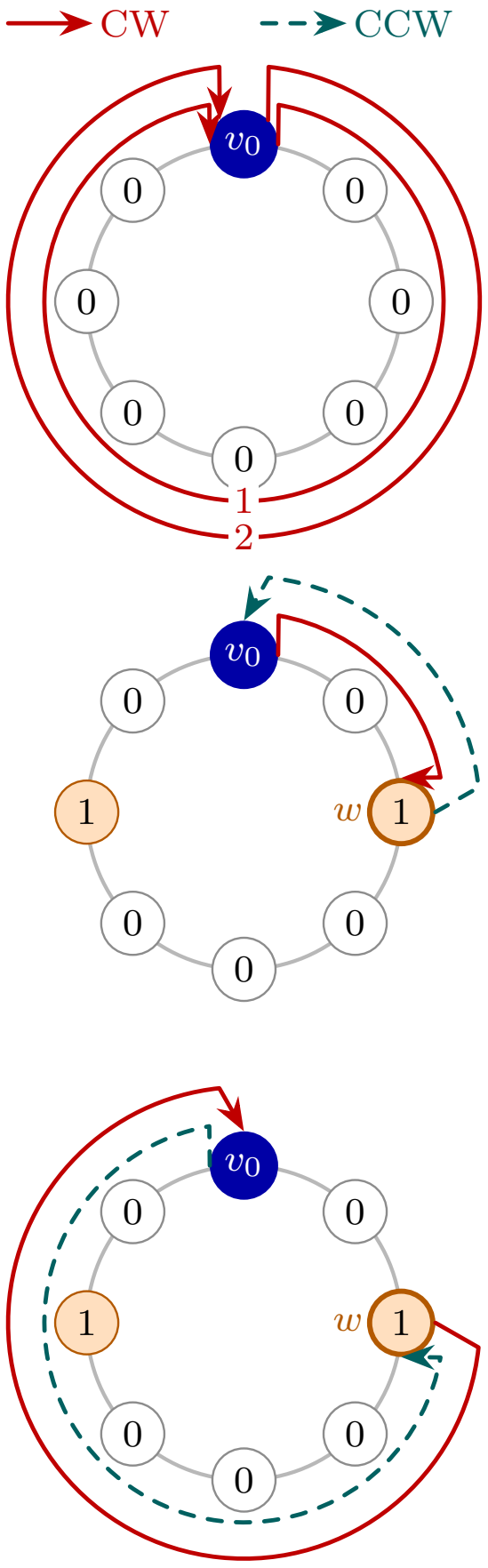
\begin{figure}[!ht]
\centering
\begin{tikzpicture}[
  x=0.9cm, y=0.9cm,
  >=Stealth,
  line cap=round, line join=round,
  ring/.style={draw=black!28, line width=0.8pt},
  vn/.style={circle, minimum size=4.7mm, inner sep=0pt,
    font=\scriptsize, draw=black!45, line width=0.45pt},
  zero/.style={vn, fill=white},
  one/.style={vn, fill=orange!25, draw=orange!70!black},
  witness/.style={one, line width=1.1pt},
  initiator/.style={vn, draw=blue!65!black, line width=1.1pt,
    fill=blue!65!black, text=white},
  cw/.style={->, draw=red!75!black, line width=0.9pt},
  ccw/.style={->, draw=teal!75!black, line width=0.9pt, dashed},
  desc/.style={anchor=north west, text width=9cm, align=left,
    font=\small, inner sep=0pt},
  note/.style={font=\scriptsize, text=black!65, inner sep=1pt}
]
  \newcommand{\ORring}[4]{%
    \draw[ring] (0,0) circle[radius=1.3];
    \node[initiator] (init) at (90:1.3) {$v_0$};
    \node[zero] at (45:1.3) {$0$};
    \node[#1] (right) at (0:1.3) {$#3$};
    \node[zero] at (-45:1.3) {$0$};
    \node[zero] at (-90:1.3) {$0$};
    \node[zero] at (-135:1.3) {$0$};
    \node[#2] at (180:1.3) {$#4$};
    \node[zero] at (135:1.3) {$0$};}

  \draw[cw] (-1.95,2.3) -- (-1.25,2.3)
    node[right, note, text=red!75!black] {CW};
  \draw[ccw] (0.15,2.3) -- (0.85,2.3)
    node[right, note, text=teal!75!black] {CCW};

  \begin{scope}
    \ORring{zero}{zero}{0}{0}
    \draw[cw] (init.east) -- (80:1.65)
      arc[start angle=80,end angle=-260,radius=1.65] -- (init.west);
    \draw[cw] (init.north east) -- (84:1.95)
      arc[start angle=84,end angle=-264,radius=1.95] -- (init.north west);
    \node[note, fill=white, text=red!75!black] at (-90:1.65) {$1$};
    \node[note, fill=white, text=red!75!black] at (-90:1.95) {$2$};
    \node[desc] at (2.55,1.3) {\textbf{(a)}~All inputs are~$0$. The first CW
      pulse of~$v_0$ goes once around the ring and returns to~$v_0$, which
      sends a second one, the termination pulse. Every other node forwards it
      and outputs~$0$; $v_0$ outputs~$0$ last.};
  \end{scope}

  \begin{scope}[yshift=-3.8cm]
    \ORring{witness}{one}{1}{1}
    \node[note, text=orange!70!black] at (0.86,0) {$w$};
    \draw[cw] (init.east) -- (80:1.65)
      arc[start angle=80,end angle=10,radius=1.65] -- (right.north);
    \draw[ccw] (right.east) -- (6:1.95)
      arc[start angle=6,end angle=84,radius=1.95] -- (init.north);
    \node[desc] at (2.55,1.3) {\textbf{(b)}~Some input is~$1$. The witness~$w$,
      the first node with input~$1$ in CW order from~$v_0$, reflects the first
      CW pulse back to~$v_0$. The nodes that this pulse passed output
      \outnw.};
  \end{scope}

  \begin{scope}[yshift=-7.6cm]
    \ORring{witness}{one}{1}{1}
    \node[note, text=orange!70!black] at (0.86,0) {$w$};
    \draw[ccw] (init.west) -- (100:1.65)
      arc[start angle=100,end angle=350,radius=1.65] -- (right.south);
    \draw[cw] (right.east) -- (-6:1.95)
      arc[start angle=-6,end angle=-264,radius=1.95] -- (init.north);
    \node[desc] at (2.55,1.3) {\textbf{(c)}~$v_0$ then sends a CCW pulse the
      other way round, which $w$ reflects. The nodes on this side forward it
      whatever their input and output \outnw; $w$ outputs \outw, and $v_0$
      outputs \outnw last.};
  \end{scope}
\end{tikzpicture}
\caption{The OR algorithm on an oriented ring of eight nodes with OR
initiator~$v_0$. The other nodes show their inputs: white for~$0$, orange
for~$1$. Each arrow is one pulse.}
\label{fig:or-protocol}
\end{figure}

The OR algorithm circulates one pulse at a time along the ring, starting with a CW pulse of the OR initiator; see \Cref{fig:or-protocol}.
If all inputs are~0, the first pulse travels clockwise around the ring back to the initiator, which then sends a second CW pulse, the termination pulse. Every other node forwards this second CW pulse, outputs~$0$, and terminates (Figure~\ref{fig:or-protocol}(a)).
If some node holds an input~$1$, the first such node clockwise to the initiator is  the \emph{witness}; if the initiator holds the input~$1$ it becomes the witness.
The witness node reflects the first CW pulse back to the initiator; that pulse continues in the CCW direction until it reaches the witness from the other side.
The witness then reflects this CCW pulse, outputs~\outw and terminates.
Every other node outputs~\outnw and terminates either when the first CCW pulse arrives (after the first CW pulse; the solid red line in Figure~\ref{fig:or-protocol}(b)) or after the reflected CW pulse that follows a CCW first pulse (the dashed blue line in Figure~\ref{fig:or-protocol}(c)).
When the initiator holds the input~$1$, it starts by sending a CCW pulse (as if it is reflecting a non-existing  CW pulse) which circles the entire ring. Then, the initiator sends  a CW pulse all around the ring which causes all nodes to terminate in a similar manner to Figure~\ref{fig:or-protocol}(b).

A node other than the OR initiator uses its input only if the first pulse that it receives is CW (i.e., forwarding it if the node holds a 0 or reflecting it if the node holds a~1).
A node that consumes a CCW pulse knows that the OR output is~$1$; in particular, if this is the first pulse, then its input does not play any role in its actions.\footnote{As mentioned in \Cref{sec:overview}, we allow nodes to execute the OR algorithm on a not yet determined input. Such nodes can continue their OR program in all scenarios except for when the first pulse they receive is CW. In this case, they must wait until their input is settled and forward/reflect the pulse accordingly.}
A node other than the OR initiator with input~$0$ forwards the first two pulses that it consumes, whatever their directions.
On a ring, the second of them always has the direction described above; the leader-election algorithm also runs \Cref{alg:or-witness-nl} with input~$0$ at port pairs that take part in no OR algorithm, where it serves to forward two pulses (\Cref{obs:rly:or_relay_2}).
Every port makes exactly two pulse interactions, and the OR initiator terminates last, after every pulse has been consumed.

\begin{program}[H]\caption{\FuncSty{\ORNameL}($b \in \{0, 1\}$,  $i, j$ : ports with $\partner{i}=j$)}\label[program]{alg:or-witness-l}
    Execute this program using only the port pair $(i,j)$.\;
    Designate port $j$ as the outgoing CW port, so that $i$ is the incoming CW port; a pulse waiting at $i$ is CW, and one waiting at $j$ is CCW.\;
    \BlankLine
    \uIf{$b=1$}{
        \tcc{The OR initiator is the witness. Send a CCW pulse and then a CW pulse; each completes a full traversal.}
        \SendCCW{1}\label{line:orl:b1sendCCW}\;
        \BRecvCCW{1}\;
        \SendCW{1}\label{line:orl:b1sendCW}\;
        \BRecvCW{1}\label{line:orl:b1recvCW}\;
        \Return \outw\label{line:orl:b1return}\;
    }
    \BlankLine
    \Else(\tcp*[h]{$b=0$}){
        \SendCW{1} \tcp*{The first CW pulse.}
        \KwWaitUntil{a pulse is waiting at either port~$i$ or~$j$}\;\label{line:orl:wait}
        \BlankLine
        \uIf{the wait selected port $i$ (a CW pulse)}{%
            \tcc{The first CW pulse has returned after a full CW traversal, so all inputs are~$0$. Send a second CW pulse.}
            \BRecvCW{1}\;
            \SendCW{1}\label{line:orl:send2ndCW} \tcp*{The second CW pulse.}
            \BRecvCW{1} \tcp*{Consume the second CW pulse when it returns.}
            \Return $0$\label{line:orl:return0}\;
        }
        \BlankLine
        \Else{
            \tcc{Otherwise the first CW pulse was reflected by a participant with input~$1$, the witness. Forward the CCW pulse; the witness reflects it again.}
            \BRecvCCW{1}\;
            \SendCCW{1}\label{line:orl:forwardCCW}\;
            \BRecvCW{1}\label{line:or_witness_terminating:1} \tcp*{Consume the CW pulse reflected by the witness.}
            \Return \outnw\label{line:orl:returnnw}\;
        }
    }
\end{program}

\begin{program}[H]\caption{\FuncSty{\ORName}($b \in \{0, 1\}$,  $i, j$ : ports with $\partner{i}=j$)}\label[program]{alg:or-witness-nl}
    Execute this program using only the port pair $(i,j)$.\;
    Designate port $j$ as the outgoing CW port, so that $i$ is the incoming CW port; a pulse waiting at $i$ is CW, and one waiting at $j$ is CCW.\;
    \BlankLine
    \KwWaitUntil{a pulse is waiting at port~$i$ or~$j$}\;\label{line:ornl:wait}
        \BlankLine
    \uIf(\tcp*[h]{forwarding case}){the wait selected port $j$ (a CCW pulse) or $b = 0$\label{line:ornl:forwarding-case}}{
        Forward two pulses.\label{line:or_witness_nl:relay}\; %
        \uIf{the two pulses are CW}{\Return 0\label{line:ornl:return0}}
        \uElse{\Return \outnw\label{line:ornl:returnnw}}
    }
    \BlankLine
    \Else(\tcp*[h]{reflecting case: CW pulse and $b = 1$}){
        \BRecvCW{1}; \SendCCW{1}\label{line:orwitness:reflect}\;
        \BRecvCCW{1}; \SendCW{1}\label{line:orwitness:reflect2}\tcp*{Reflect the second pulse.}
        \Return \outw\label{line:ornl:returnw}\;
    }
\end{program}

\subsection{Analysis of the OR Algorithm on Rings}
\label{subsec:or-ring-analysis}
We now analyze the OR algorithm on oriented rings.
For analysis purposes only, we label the nodes \(v_0, v_1, \ldots, v_{n-1}\) in clockwise order,
where \(v_0\) is the OR initiator; indices are taken modulo~\(n\),
so \(v_0\)'s CW neighbor is \(v_1\) and its CCW neighbor is
\(v_{n-1}\).
We write \(b_h \in \{0,1\}\) for the input bit of~\(v_h\).

Let us begin by defining the notion of witness: this is the first node that holds the input~$1$.
\begin{definition}[Witness]
\label{def:witness}
If \(b_0\vee\dots\vee b_{n-1} = 1\), the \emph{witness} is the first node~$w$ with input
 \(b_w = 1\) encountered when traversing the ring clockwise starting
from \(v_0\) (including \(v_0\) itself).
\end{definition}

The following theorem states the properties of the OR algorithm.

\begin{theorem}[OR with witness finding on oriented rings]
\label{thm:or-correct}
Let $\mathcal I_{\mathrm{OR}}$ be the class of inputs that consist of an oriented ring of $n\geq1$ nodes, exactly one of which is designated as the OR initiator, and one input bit for every node.
On every input in~$\mathcal I_{\mathrm{OR}}$, the OR algorithm of \Cref{alg:or-witness-l,alg:or-witness-nl} satisfies the following.
\begin{enumerate}[label=\normalfont(\roman*)]
  \item\label{item:output}
    \textbf{Output.}  Every node learns the OR of all inputs: its output bit is \(b_0\vee\dots\vee b_{n-1}\).
  \item\label{item:witness}
    \textbf{Witness.}  If \(b_0\vee\dots\vee b_{n-1} = 1\), the witness of \Cref{def:witness}, that is, the first node with input~$1$ in clockwise order starting at the OR initiator, outputs \outw, and every other node outputs \outnw.
  \item\label{item:termination}
    \textbf{Termination.}
    The OR algorithm terminates quiescently, and the OR initiator is the last node to complete it.
  \item\label{item:or-composable}
    \textbf{Composability.}
    The OR algorithm satisfies the conditions of \Cref{thm:local-conditions} with $d=2$. Hence it is composable on~$\mathcal I_{\mathrm{OR}}$.
  \item\label{item:or-cost}
    \textbf{Cost.}
    Every node sends exactly two pulses and consumes exactly two, and every port makes exactly two pulse interactions. Hence the OR algorithm communicates exactly $2n$ pulses.
\end{enumerate}
\end{theorem}

\begin{proof}
Fix an input in~$\mathcal I_{\mathrm{OR}}$.
We first verify the conditions of \Cref{thm:local-conditions} on the two programs, and then follow a standalone execution.

\medskip
For the local conditions, consider a node that executes one of the two programs on its port pair $(i,j)$, under an arbitrary pattern of pulse deliveries to its two ports.
The pseudocode gives the following pulse interactions, in order.
\begin{itemize}[itemsep=1pt,topsep=3pt]
    \item The OR initiator with $b=1$ sends through~$i$, consumes at~$j$, sends through~$j$, and consumes at~$i$.
    \item The OR initiator with $b=0$ sends through~$j$ and waits. If the wait selects~$i$, it consumes at~$i$, sends through~$j$, and consumes at~$i$. Otherwise, it consumes at~$j$, sends through~$i$, and consumes at~$i$.
    \item A node other than the OR initiator waits. In the forwarding case, it forwards two pulses; each of them makes one interaction at each of the two ports. In the reflecting case, it consumes at~$i$, sends through~$i$, consumes at~$j$, and sends through~$j$.
\end{itemize}
In every case, a program that completes has sent two pulses and consumed two, which is condition~(1).
It has then made exactly two interactions at each of its two ports.
No program makes more than two interactions at a port, and its second interaction at a port is its last operation on that port. Indeed, the waits, which inspect the queues of both ports, precede the second interaction at either port. The consumption that starts the forwarding of a second pulse also inspects both queues; it is the second interaction at the port where it consumes, and it precedes the second interaction at the other port.
So a port that has made two interactions has terminated.
Conversely, a port that has made fewer than two interactions has not terminated: each wait and each consumption of the two programs needs only a pulse waiting at a port of the pair, so under suitable later deliveries the program completes, and the port then makes another interaction.
This is condition~(2) with $d=2$.
For condition~(3), the only successful queue tests are those of the waits (Line~\ref{line:orl:wait} of \Cref{alg:or-witness-l} and Line~\ref{line:ornl:wait} of \Cref{alg:or-witness-nl}).
Such a wait observes the first pulse queued at the port that it selects, and the program consumes this pulse next, either directly or by forwarding it.

\medskip
Now fix a standalone execution.
The OR initiator alternates sends and consumptions, starting with a send, and every other node alternates consumptions and sends, starting with a consumption.
Since the execution starts with empty queues and no pulse in transit, at most one pulse is queued or in transit at any time; we follow it.
Each time it is sent to a node, it is eventually delivered and the node eventually wakes up; the cases below name the operation that consumes it.

\smallskip\noindent\emph{Case 1: all inputs are~$0$.}
The OR initiator~$v_0$ sends its first CW pulse.
The nodes $v_1,\dots,v_{n-1}$ have input~$0$ and forward this pulse in turn (Line~\ref{line:or_witness_nl:relay} of \Cref{alg:or-witness-nl}).
The wait of~$v_0$ then selects its incoming CW port; $v_0$ consumes the pulse and sends a second CW pulse (Line~\ref{line:orl:send2ndCW} of \Cref{alg:or-witness-l}).
The nodes $v_1,\dots,v_{n-1}$ forward it in turn, and each then outputs~$0$, since both pulses that it forwarded are CW.
Finally, $v_0$ consumes the second pulse and outputs~$0$.
If $n=1$, both pulses traverse the self-loop at~$v_0$.

\smallskip\noindent\emph{Case 2: $b_0=1$, so the witness is~$v_0$.}
The OR initiator sends a CCW pulse (Line~\ref{line:orl:b1sendCCW} of \Cref{alg:or-witness-l}).
The nodes $v_{n-1},\dots,v_1$ forward it in turn: each receives it as its first pulse and takes the forwarding case whatever its input (Line~\ref{line:ornl:forwarding-case} of \Cref{alg:or-witness-nl}).
Then $v_0$ consumes it and sends a CW pulse (Line~\ref{line:orl:b1sendCW}), which $v_1,\dots,v_{n-1}$ forward in turn, each then outputting \outnw.
Finally, $v_0$ consumes this pulse and outputs \outw (Lines~\ref{line:orl:b1recvCW}--\ref{line:orl:b1return}).

\smallskip\noindent\emph{Case 3: $b_0=0$ and some input is~$1$.}
Let $v_m$ be the witness, so $m\geq1$ is least with $b_m=1$.
The first CW pulse of~$v_0$ is forwarded by $v_1,\dots,v_{m-1}$, whose inputs are~$0$.
The witness~$v_m$ receives it as its first pulse and reflects it (Line~\ref{line:orwitness:reflect} of \Cref{alg:or-witness-nl}).
The resulting CCW pulse is forwarded by $v_{m-1},\dots,v_1$, each then outputting \outnw.
The wait of~$v_0$ selects its outgoing CW port; $v_0$ consumes the pulse and sends a CCW pulse (Line~\ref{line:orl:forwardCCW} of \Cref{alg:or-witness-l}).
This pulse is forwarded by $v_{n-1},\dots,v_{m+1}$, each of which receives it as its first pulse and takes the forwarding case whatever its input.
Then $v_m$ reflects it and outputs \outw (Lines~\ref{line:orwitness:reflect2}--\ref{line:ornl:returnw}).
The resulting CW pulse is forwarded by $v_{m+1},\dots,v_{n-1}$, each then outputting \outnw.
Finally, $v_0$ consumes it and outputs \outnw (Lines~\ref{line:or_witness_terminating:1}--\ref{line:orl:returnnw}).

\medskip
In all three cases, every node completes its program with the output claimed in \ref{item:output} and~\ref{item:witness}.
Every node other than~$v_0$ completes right after its second send, and $v_0$ completes after its last consumption, which follows every send of every other node; so $v_0$ is the last node to complete.
Hence the OR algorithm terminates on~$\mathcal I_{\mathrm{OR}}$, and with the local conditions verified above, \Cref{thm:local-conditions} shows that it is composable on~$\mathcal I_{\mathrm{OR}}$, which is~\ref{item:or-composable}.
It then terminates quiescently by \Cref{obs:comp-qt}, which completes~\ref{item:termination}.
Finally, every node completes its program, so by the local conditions it has sent two pulses, consumed two, and made two interactions at each port.
The $n$ nodes thus send $2n$ pulses in total, which is~\ref{item:or-cost}.
\end{proof}

\subsection{The OR Algorithm on Oriented Circuits}
\label{subsec:ring-to-circuit}
We now transfer \Cref{thm:or-correct} from rings to circuits.
The argument does not depend on the OR algorithm, so we state it for an arbitrary \emph{ring algorithm}. This is an algorithm~$\AA$ on oriented rings with a class~$\mathcal I$ of inputs, each of which consists of an oriented ring and the inputs of its nodes. The input of a node includes which of its two ports is its outgoing CW port.

Let $C$ be an oriented circuit of some network.
Recall from \Cref{sec:prelim} that viewing each port pair on~$C$ as a separate virtual node turns~$C$ into a ring.
A node that $C$ visits several times is thereby split into one virtual node for each visit.
We write $R_C$ for this ring and orient it like~$C$.
Its nodes are the port pairs on~$C$, its edges are the edges of~$C$, and it has $|E(C)|$ nodes, since $C$ passes through one port pair after each of its edges.

Suppose that, in an execution of some algorithm on the network, every port pair~$x$ on~$C$ runs, on its two ports, the program that $\AA$ assigns to a ring node with some input~$I_x$.
We attribute the operations, the local state, and the output of this program to~$x$.

\begin{lemma}[Ring algorithms on oriented circuits]\label{lem:ring-to-circuit}
Let $\AA$ be a ring algorithm that terminates on its input class~$\mathcal I$, and let $C$ be an oriented circuit.
Consider an execution in which every port pair~$x$ on~$C$ runs the program of~$\AA$ with input~$I_x$, and a time~$t_0$ of this execution, the \emph{invocation}, such that the following hold.
\begin{enumerate}[label=\normalfont(\roman*),itemsep=0pt]
    \item\label{item:r2c:inputs}
    The tuple $(I_x)_x$ of the inputs of the virtual nodes is an input in~$\mathcal I$ on the ring~$R_C$.
    \item\label{item:r2c:clean}
    At time~$t_0$, no port pair on~$C$ has performed an operation, the queue of every port on~$C$ is empty, and no earlier pulse is in transit to a port on~$C$.
    \item\label{item:r2c:isolation}
    Every port pair on~$C$ has its own local state. From~$t_0$ until all of them have completed, the only operations on the two ports of a port pair on~$C$ are those of its program.
    \item\label{item:r2c:progress}
    From~$t_0$ until it completes, every port pair on~$C$ performs the next operation of its program, including the first one, as soon as this operation is not blocked.
\end{enumerate}
Then, from~$t_0$ on, the port pairs on~$C$ perform exactly the operations that they perform, as the nodes of~$R_C$, in a standalone execution of~$\AA$ on the input $(I_x)_x$, in the same order.
In particular, every port pair on~$C$ completes, with its output in that execution.
\end{lemma}
\begin{proof}
Both ports of every edge of~$C$ are ports on~$C$, so by~\ref{item:r2c:isolation} every pulse sent through a port on~$C$ after~$t_0$ is sent by a port pair on~$C$ and delivered at a port on~$C$.
Consider a scheduler on~$R_C$ that wakes up every node at time~$t_0$ and, until every port pair on~$C$ has completed in the given execution, delivers each pulse when the given execution delivers the corresponding pulse.
By~\ref{item:r2c:inputs}, it defines a standalone execution of~$\AA$ on an input in~$\mathcal I$, which we call the ring execution.

We show by induction over the events and operations from~$t_0$ on that every port pair on~$C$ has the same local state in the given execution as in the ring execution, the same queues at its two ports, and has performed the same operations.
At~$t_0$, this holds by~\ref{item:r2c:clean}: in both executions, every port pair on~$C$ is in its initial state, all its queues are empty, and no pulse is in transit.
Afterwards, by~\ref{item:r2c:isolation}, in the given execution the state of a port pair on~$C$ and the queues at its ports change only through its own operations and through deliveries of pulses that port pairs on~$C$ sent, which the two executions share.
In the ring execution, a node performs its next operation as soon as this operation is not blocked, which depends only on its local state and its two queues; by~\ref{item:r2c:progress}, it performs the same operation at the same time in the given execution.
So the two executions agree as long as some port pair on~$C$ has not completed.
Since $\AA$ terminates on~$\mathcal I$, every node of~$R_C$ completes in the ring execution; hence it also completes in the given execution, with the same output.
\end{proof}

A statement about the standalone executions of a ring algorithm thus holds for the port pairs on an oriented circuit that run it, with $n=|E(C)|$.
For the OR algorithm, we obtain the following.

\begin{corollary}[OR with witness finding on oriented circuits]\label{cor:or-circuit}
Let $C$ be an oriented circuit and let $n=|E(C)|$.
Consider an execution in which every port pair on~$C$ runs an OR program with an input bit, its incoming CW port on~$C$ as~$i$, and its outgoing CW port on~$C$ as~$j$: one designated pair, the OR initiator, runs \Cref{alg:or-witness-l}, and every other pair runs \Cref{alg:or-witness-nl}.
Suppose that conditions \ref{item:r2c:clean}--\ref{item:r2c:progress} of \Cref{lem:ring-to-circuit} hold for some time~$t_0$.
Then the following hold.
\begin{enumerate}[label=\normalfont(\alph*),itemsep=0pt]
    \item every port pair on~$C$ returns, and its output bit is the OR of the $n$ input bits;
    \item if this OR is~$1$, the first port pair with input~$1$ in CW order starting at the OR initiator returns \outw, and every other pair returns \outnw;
    \item every port pair on~$C$ returns only after consuming every pulse sent to its two ports, and the OR initiator returns last;
    \item every port on~$C$ makes exactly two pulse interactions, and the port pairs on~$C$ send exactly $2n$ pulses.
\end{enumerate}
\end{corollary}
\begin{proof}
The ring~$R_C$ has $n$ nodes, exactly one of them the OR initiator, and every node holds one bit and designates its outgoing CW port on~$C$.
So the inputs of the port pairs on~$C$ form an input in~$\mathcal I_{\mathrm{OR}}$ on~$R_C$, which is condition~\ref{item:r2c:inputs}.
By \Cref{lem:ring-to-circuit}, the port pairs on~$C$ perform the operations of a standalone execution of the OR algorithm on this input, and \Cref{thm:or-correct} gives the four claims.
\end{proof}

\end{document}